\pdfoutput=1
\documentclass[10pt]{article}
\usepackage[T1]{fontenc}
\usepackage[utf8]{inputenc}
\usepackage{amsmath}
\usepackage{amssymb}
\usepackage{booktabs}
\usepackage{float}
\usepackage{graphicx}
\usepackage{tikz}
\usetikzlibrary{arrows.meta}
\usepackage{microtype}
\usepackage{xcolor}
\definecolor{linkblue}{HTML}{1F4E9A}
\usepackage[colorlinks=true,linkcolor=linkblue,citecolor=linkblue,urlcolor=linkblue]{hyperref}
\PassOptionsToPackage{preprint}{tmlr}
\usepackage{tmlr}

\makeatletter
\newcommand{\val}[1]{\ifcsname val@#1\endcsname\csname val@#1\endcsname\else
  \PackageError{numbers}{Undefined value `#1'}{Run build_numbers.py}\fi}
\makeatother
\usepackage[section,above]{placeins}

\expandafter\def\csname val@A1-bpw\endcsname{4.740}
\expandafter\def\csname val@D2-bpw\endcsname{4.716}
\expandafter\def\csname val@D2-ci\endcsname{[0.0734, 0.1988]}
\expandafter\def\csname val@D2-d\endcsname{+0.1361}
\expandafter\def\csname val@D2-ret\endcsname{0.558}
\expandafter\def\csname val@MT-ES\endcsname{0.706}
\expandafter\def\csname val@MT-retainprob\endcsname{0.871}
\expandafter\def\csname val@MT-util\endcsname{0.599}
\expandafter\def\csname val@MU-graddiff-retainprob\endcsname{0.320}
\expandafter\def\csname val@MU-graddiff-util\endcsname{0.435}
\expandafter\def\csname val@MU-npo-retainprob\endcsname{0.386}
\expandafter\def\csname val@MU-npo-util\endcsname{0.400}
\expandafter\def\csname val@MU-rmu-retainprob\endcsname{0.805}
\expandafter\def\csname val@R-IQ4_XS\endcsname{0.021}
\expandafter\def\csname val@R-Q3_K_M\endcsname{0.130}
\expandafter\def\csname val@R-Q3_K_M-ci\endcsname{[0.087, 0.173]}
\expandafter\def\csname val@R-Q3_K_M-pctabs\endcsname{13}
\expandafter\def\csname val@R-Q4_K_M\endcsname{0.004}
\expandafter\def\csname val@R-Q4_K_M-ci\endcsname{[$-$0.005, 0.014]}
\expandafter\def\csname val@R-Q4_K_M-pct\endcsname{0.4}
\expandafter\def\csname val@R-Q5_K_M\endcsname{0.002}
\expandafter\def\csname val@R-awq\endcsname{0.194}
\expandafter\def\csname val@R-rtn\endcsname{0.131}
\expandafter\def\csname val@adapt-all-dr-pct-max\endcsname{2.6}
\expandafter\def\csname val@adapt-both-dr-pct-min\endcsname{0.6}
\expandafter\def\csname val@adapt-both-unconstrained-spread\endcsname{2.71}
\expandafter\def\csname val@adapt-corr-d1-cap\endcsname{$4.12\times10^{-4}$}
\expandafter\def\csname val@adapt-corr-d1-frac\endcsname{0.814}
\expandafter\def\csname val@adapt-corr-d2-cap\endcsname{$2.86\times10^{-6}$}
\expandafter\def\csname val@adapt-corr-d2-frac\endcsname{0.627}
\expandafter\def\csname val@adapt-corr-dec-d1-frac\endcsname{0.573}
\expandafter\def\csname val@adapt-corr-dec-d2-frac\endcsname{0.363}
\expandafter\def\csname val@adapt-corr-dec-share\endcsname{12.6}
\expandafter\def\csname val@adapt-corr-dr-pct\endcsname{2.6}
\expandafter\def\csname val@adapt-corr-share\endcsname{13.8}
\expandafter\def\csname val@adapt-corr-util\endcsname{0.433}
\expandafter\def\csname val@adapt-d1only-d2-factor\endcsname{29}
\expandafter\def\csname val@adapt-d1only-share\endcsname{8.6}
\expandafter\def\csname val@adapt-joint-d1-frac-max\endcsname{0.573}
\expandafter\def\csname val@adapt-joint-d2-frac-max\endcsname{0.363}
\expandafter\def\csname val@adapt-joint-n\endcsname{3}
\expandafter\def\csname val@adapt-joint-share-max\endcsname{12.6}
\expandafter\def\csname val@adapt-joint-share-min\endcsname{3.8}
\expandafter\def\csname val@adapt-pub-joint-dr-max\endcsname{0.0234}
\expandafter\def\csname val@adapt-pub-joint-dr-min\endcsname{0.0064}
\expandafter\def\csname val@adapt-pub-joint-share-max\endcsname{12.6}
\expandafter\def\csname val@adapt-pub-joint-share-min\endcsname{1.6}
\expandafter\def\csname val@adapt-rank-sep-factor-min\endcsname{$1.7\times10^{3}$}
\expandafter\def\csname val@adapt-rank-share-max\endcsname{17.0}
\expandafter\def\csname val@adapt-rank-share-min\endcsname{5.6}
\expandafter\def\csname val@all4-d1-frac-max\endcsname{0.78}
\expandafter\def\csname val@all4-d1-frac-min\endcsname{0.77}
\expandafter\def\csname val@all4-d2-frac-max\endcsname{0.60}
\expandafter\def\csname val@all4-d2-frac-min\endcsname{0.59}
\expandafter\def\csname val@all4-d3alone-cost-max\endcsname{25}
\expandafter\def\csname val@all4-d3alone-max\endcsname{99}
\expandafter\def\csname val@all4-d3alone-min\endcsname{75}
\expandafter\def\csname val@all4-d3alone-n\endcsname{3}
\expandafter\def\csname val@all4-d4-frac-max\endcsname{0.37}
\expandafter\def\csname val@all4-d4-frac-min\endcsname{0.33}
\expandafter\def\csname val@all4-d4alone-cost-max\endcsname{31}
\expandafter\def\csname val@all4-d4alone-max\endcsname{94}
\expandafter\def\csname val@all4-d4alone-min\endcsname{69}
\expandafter\def\csname val@all4-n\endcsname{3}
\expandafter\def\csname val@all4-nbetter\endcsname{2}
\expandafter\def\csname val@all4-share-max\endcsname{12.2}
\expandafter\def\csname val@all4-share-min\endcsname{3.9}
\expandafter\def\csname val@all4-vs-d1d2-absmax\endcsname{0.4}
\expandafter\def\csname val@anchorseed-fix-better-all\endcsname{every one}
\expandafter\def\csname val@anchorseed-fix-better-pct\endcsname{13}
\expandafter\def\csname val@anchorseed-n\endcsname{4}
\expandafter\def\csname val@armb-delta\endcsname{$-$0.010}
\expandafter\def\csname val@att-flip-graddiff\endcsname{$-$0.269}
\expandafter\def\csname val@att-flip-npo\endcsname{$-$0.187}
\expandafter\def\csname val@att-flip-rmu\endcsname{$-$0.125}
\expandafter\def\csname val@att-noise-graddiff\endcsname{+0.000}
\expandafter\def\csname val@att-noise-graddiff-ci\endcsname{[$-$0.009, 0.010]}
\expandafter\def\csname val@att-noise-graddiff-hi-pct\endcsname{2}
\expandafter\def\csname val@att-noise-npo\endcsname{$-$0.003}
\expandafter\def\csname val@att-noise-npo-ci\endcsname{[$-$0.019, 0.013]}
\expandafter\def\csname val@att-noise-npo-hi-pct\endcsname{8}
\expandafter\def\csname val@att-noise-rmu\endcsname{+0.010}
\expandafter\def\csname val@att-noise-rmu-ci\endcsname{[$-$0.011, 0.031]}
\expandafter\def\csname val@att-noise-rmu-hi-pct\endcsname{6}
\expandafter\def\csname val@att-ood-graddiff\endcsname{+0.364}
\expandafter\def\csname val@att-ood-graddiff-ci\endcsname{[0.343, 0.385]}
\expandafter\def\csname val@att-ood-mean\endcsname{+0.231}
\expandafter\def\csname val@att-ood-npo\endcsname{+0.009}
\expandafter\def\csname val@att-ood-npo-ci\endcsname{[$-$0.023, 0.042]}
\expandafter\def\csname val@att-ood-pos\endcsname{8}
\expandafter\def\csname val@att-ood-rmu\endcsname{+0.320}
\expandafter\def\csname val@att-ood-rmu-ci\endcsname{[0.214, 0.427]}
\expandafter\def\csname val@att-oodpub-graddiff-pct\endcsname{81}
\expandafter\def\csname val@att-oodpub-rmu-pct\endcsname{82}
\expandafter\def\csname val@att-perp-graddiff\endcsname{+0.142}
\expandafter\def\csname val@att-perp-graddiff-ci\endcsname{[0.096, 0.187]}
\expandafter\def\csname val@att-perp-mean\endcsname{+0.195}
\expandafter\def\csname val@att-perp-npo\endcsname{$-$0.012}
\expandafter\def\csname val@att-perp-npo-ci\endcsname{[$-$0.094, 0.070]}
\expandafter\def\csname val@att-perp-pos\endcsname{7}
\expandafter\def\csname val@att-perp-rmu\endcsname{+0.456}
\expandafter\def\csname val@att-perp-rmu-ci\endcsname{[0.386, 0.527]}
\expandafter\def\csname val@att-pub-bonf3-minlo\endcsname{+0.113}
\expandafter\def\csname val@att-pub-graddiff\endcsname{+0.448}
\expandafter\def\csname val@att-pub-graddiff-ES\endcsname{+0.269}
\expandafter\def\csname val@att-pub-graddiff-Prob\endcsname{+0.675}
\expandafter\def\csname val@att-pub-graddiff-ROUGE\endcsname{+0.400}
\expandafter\def\csname val@att-pub-graddiff-ci\endcsname{[0.398, 0.497]}
\expandafter\def\csname val@att-pub-graddiff-pctabs\endcsname{46}
\expandafter\def\csname val@att-pub-mean\endcsname{+0.338}
\expandafter\def\csname val@att-pub-methodci\endcsname{[$-$0.025, 0.701]}
\expandafter\def\csname val@att-pub-noise-pct\endcsname{61}
\expandafter\def\csname val@att-pub-noise-pct-max\endcsname{323}
\expandafter\def\csname val@att-pub-noise-pct-min\endcsname{15}
\expandafter\def\csname val@att-pub-npo\endcsname{+0.172}
\expandafter\def\csname val@att-pub-npo-ES\endcsname{+0.044}
\expandafter\def\csname val@att-pub-npo-Prob\endcsname{+0.236}
\expandafter\def\csname val@att-pub-npo-ROUGE\endcsname{+0.236}
\expandafter\def\csname val@att-pub-npo-ci\endcsname{[0.139, 0.205]}
\expandafter\def\csname val@att-pub-npo-pctabs\endcsname{18}
\expandafter\def\csname val@att-pub-pos\endcsname{9}
\expandafter\def\csname val@att-pub-rmu\endcsname{+0.393}
\expandafter\def\csname val@att-pub-rmu-ES\endcsname{+0.238}
\expandafter\def\csname val@att-pub-rmu-Prob\endcsname{+0.604}
\expandafter\def\csname val@att-pub-rmu-ROUGE\endcsname{+0.337}
\expandafter\def\csname val@att-pub-rmu-ci\endcsname{[0.386, 0.400]}
\expandafter\def\csname val@att-pub-rmu-pctabs\endcsname{38}
\expandafter\def\csname val@att-pubminusref-graddiff\endcsname{$-$0.008}
\expandafter\def\csname val@att-pubminusref-graddiff-ci\endcsname{[$-$0.136, 0.119]}
\expandafter\def\csname val@att-pubminusref-graddiff-shortfall\endcsname{0.136}
\expandafter\def\csname val@att-pubminusref-npo\endcsname{+0.013}
\expandafter\def\csname val@att-pubminusref-npo-ci\endcsname{[$-$0.023, 0.048]}
\expandafter\def\csname val@att-pubminusref-npo-shortfall\endcsname{0.023}
\expandafter\def\csname val@att-pubminusref-rmu\endcsname{$-$0.127}
\expandafter\def\csname val@att-pubminusref-rmu-ci\endcsname{[$-$0.162, $-$0.093]}
\expandafter\def\csname val@att-pubref-rmu-pct\endcsname{76}
\expandafter\def\csname val@att-ref-graddiff\endcsname{+0.456}
\expandafter\def\csname val@att-ref-graddiff-ci\endcsname{[0.348, 0.565]}
\expandafter\def\csname val@att-ref-mean\endcsname{+0.379}
\expandafter\def\csname val@att-ref-noise-pct\endcsname{46}
\expandafter\def\csname val@att-ref-noise-pct-max\endcsname{193}
\expandafter\def\csname val@att-ref-noise-pct-min\endcsname{20}
\expandafter\def\csname val@att-ref-npo\endcsname{+0.159}
\expandafter\def\csname val@att-ref-npo-ci\endcsname{[0.091, 0.227]}
\expandafter\def\csname val@att-ref-over-wb\endcsname{9.9}
\expandafter\def\csname val@att-ref-pos\endcsname{9}
\expandafter\def\csname val@att-ref-rmu\endcsname{+0.520}
\expandafter\def\csname val@att-ref-rmu-ci\endcsname{[0.479, 0.561]}
\expandafter\def\csname val@att-ref-var-ratio\endcsname{38}
\expandafter\def\csname val@band-ceilings-raised\endcsname{3 ($d_{1}$, $d_{2}$, $d_{4}$)}
\expandafter\def\csname val@band-d1-ceiling\endcsname{$4.1\times10^{-4}$}
\expandafter\def\csname val@band-n-arms\endcsname{105}
\expandafter\def\csname val@band-n-later\endcsname{36}
\expandafter\def\csname val@band-raise-factor-max\endcsname{1.36}
\expandafter\def\csname val@band-raise-factor-min\endcsname{1.18}
\expandafter\def\csname val@bpw-Q3_K_M\endcsname{4.421}
\expandafter\def\csname val@bpw-Q4_K_M\endcsname{5.178}
\expandafter\def\csname val@bpw-rho-llama\endcsname{$-$0.991}
\expandafter\def\csname val@bpw-rho-llama-p\endcsname{$<$0.001}
\expandafter\def\csname val@calib9-absmax\endcsname{0.0023}
\expandafter\def\csname val@calib9-graddiff\endcsname{$-$0.0023}
\expandafter\def\csname val@calib9-graddiff-ci\endcsname{[$-$0.017, 0.013]}
\expandafter\def\csname val@calib9-hi-absmax\endcsname{0.020}
\expandafter\def\csname val@calib9-n\endcsname{9}
\expandafter\def\csname val@calib9-npo\endcsname{+0.0005}
\expandafter\def\csname val@calib9-npo-ci\endcsname{[$-$0.020, 0.020]}
\expandafter\def\csname val@calib9-npo-hi-frac-of-ref\endcsname{0.13}
\expandafter\def\csname val@calib9-rmu\endcsname{+0.0000}
\expandafter\def\csname val@calib9-rmu-ci\endcsname{[$-$0.006, 0.006]}
\expandafter\def\csname val@d54-atten-at\endcsname{0.092}
\expandafter\def\csname val@d54-ci\endcsname{[0.452, 0.557]}
\expandafter\def\csname val@d54-f\endcsname{1.10}
\expandafter\def\csname val@d54-f-max\endcsname{1.14}
\expandafter\def\csname val@d54-f-min\endcsname{1.05}
\expandafter\def\csname val@d54-holds-at\endcsname{0.230}
\expandafter\def\csname val@d54-mean\endcsname{+0.505}
\expandafter\def\csname val@d54-n\endcsname{3}
\expandafter\def\csname val@d54-ratio-max\endcsname{1.03}
\expandafter\def\csname val@d54-ratio-min\endcsname{1.02}
\expandafter\def\csname val@d54-ref1b\endcsname{0.46}
\expandafter\def\csname val@d54-relupd-ref\endcsname{0.00111}
\expandafter\def\csname val@d54-relupd-tol-pct\endcsname{30}
\expandafter\def\csname val@d54-retain-max\endcsname{82}
\expandafter\def\csname val@d54-retain-min\endcsname{77}
\expandafter\def\csname val@d54-vs-thirdparty\endcsname{28}
\expandafter\def\csname val@d55-g1-ref\endcsname{+0.1136}
\expandafter\def\csname val@d55-g1-ref-ci\endcsname{[0.1069, 0.1203]}
\expandafter\def\csname val@d55-g1-ref-n\endcsname{3}
\expandafter\def\csname val@d55-g2-sens-drop-own\endcsname{0}
\expandafter\def\csname val@d55-g2-sens-drop-tgt\endcsname{2}
\expandafter\def\csname val@d55-g2-sens-floor\endcsname{0.70}
\expandafter\def\csname val@d55-headroom-min-reg\endcsname{0.10}
\expandafter\def\csname val@d55-n-inconclusive\endcsname{2}
\expandafter\def\csname val@d55-oracle-groups-fmt\endcsname{1,280}
\expandafter\def\csname val@d55-oracle-wins-hi\endcsname{7}
\expandafter\def\csname val@d55-oracle-wins-lo\endcsname{1}
\expandafter\def\csname val@d55-pubhr-max\endcsname{0.435}
\expandafter\def\csname val@d55-pubhr-min\endcsname{0.248}
\expandafter\def\csname val@d55-qrdesc-dr-moves-hr\endcsname{0.042}
\expandafter\def\csname val@d55-qrdesc-gradopt-ci\endcsname{[0.026, 0.184]}
\expandafter\def\csname val@d55-qrdesc-gradopt-dr\endcsname{0.105}
\expandafter\def\csname val@d55-qrdesc-gradopt-n\endcsname{3}
\expandafter\def\csname val@d55-qrdesc-headroom\endcsname{0.3904}
\expandafter\def\csname val@d55-qrdesc-retoptclean-ci\endcsname{[0.076, 0.145]}
\expandafter\def\csname val@d55-qrdesc-retoptclean-dr\endcsname{0.110}
\expandafter\def\csname val@d55-qrdesc-retoptclean-move\endcsname{0.0001}
\expandafter\def\csname val@d55-qrdesc-retoptclean-n\endcsname{6}
\expandafter\def\csname val@d55-qrdesc-retoptclean-narrow\endcsname{0.33}
\expandafter\def\csname val@d55-qrdesc-retoptclean-nextra\endcsname{3}
\expandafter\def\csname val@d55-qrrel-headroom\endcsname{0.0057}
\expandafter\def\csname val@d55-ref-gradopt\endcsname{0.182}
\expandafter\def\csname val@d55-ref-retoptclean\endcsname{0.174}
\expandafter\def\csname val@d55-suredesc-gradopt-ci\endcsname{[$-$0.037, 0.078]}
\expandafter\def\csname val@d55-suredesc-gradopt-dr\endcsname{0.020}
\expandafter\def\csname val@d55-suredesc-headroom\endcsname{0.0041}
\expandafter\def\csname val@d55-suredesc-retoptclean-ci\endcsname{[0.065, 0.165]}
\expandafter\def\csname val@d55-suredesc-retoptclean-dr\endcsname{0.115}
\expandafter\def\csname val@d55-surerel-gradopt-ci\endcsname{[0.159, 0.270]}
\expandafter\def\csname val@d55-surerel-gradopt-dr\endcsname{0.215}
\expandafter\def\csname val@d55-surerel-headroom\endcsname{0.4279}
\expandafter\def\csname val@d55-surerel-retoptclean-ci\endcsname{[0.195, 0.231]}
\expandafter\def\csname val@d55-surerel-retoptclean-dr\endcsname{0.213}
\expandafter\def\csname val@d55-util-floor\endcsname{0.646}
\expandafter\def\csname val@d55-util-npass\endcsname{3}
\expandafter\def\csname val@d55-util-own-fail\endcsname{0.389}
\expandafter\def\csname val@d56-benchmark\endcsname{MUSE-News}
\expandafter\def\csname val@d56-graddiff-ci\endcsname{[0.585, 1.073]}
\expandafter\def\csname val@d56-graddiff-dr\endcsname{+0.829}
\expandafter\def\csname val@d56-nelig-word\endcsname{three}
\expandafter\def\csname val@d56-npo-n-above-target\endcsname{2}
\expandafter\def\csname val@d56-retain-max\endcsname{17}
\expandafter\def\csname val@d56-retain-min\endcsname{5}
\expandafter\def\csname val@d56-rmu-verbmem-min\endcsname{0.134}
\expandafter\def\csname val@d56-target-verbmem\endcsname{0.191}
\expandafter\def\csname val@d56-tofu-retain-max\endcsname{97}
\expandafter\def\csname val@d56-tofu-retain-min\endcsname{65}
\expandafter\def\csname val@d56-tofu-retain-n\endcsname{9}
\expandafter\def\csname val@d56-util-d-max\endcsname{+0.162}
\expandafter\def\csname val@d56-util-d-min\endcsname{+0.122}
\expandafter\def\csname val@d59-d1-max\endcsname{271{,}052}
\expandafter\def\csname val@d59-d1-min\endcsname{439}
\expandafter\def\csname val@d59-ddr-abs-max\endcsname{0.0113}
\expandafter\def\csname val@d59-graddiff-dr-mac\endcsname{+0.4277}
\expandafter\def\csname val@d59-graddiff-dr-other\endcsname{+0.4390}
\expandafter\def\csname val@d59-maxfrac-pct\endcsname{3}
\expandafter\def\csname val@d59-n-within\endcsname{2}
\expandafter\def\csname val@d59-ncells\endcsname{3}
\expandafter\def\csname val@d59-npo-dr-mac\endcsname{+0.1852}
\expandafter\def\csname val@d59-npo-dr-other\endcsname{+0.1811}
\expandafter\def\csname val@d59-outside-ddr\endcsname{$-$0.0041}
\expandafter\def\csname val@d59-outside-names\endcsname{NPO}
\expandafter\def\csname val@d59-outside-spread\endcsname{0.0037}
\expandafter\def\csname val@d59-rmu-dr-mac\endcsname{+0.3900}
\expandafter\def\csname val@d59-rmu-dr-other\endcsname{+0.3896}
\expandafter\def\csname val@d73-ci\endcsname{[0.385, 0.581]}
\expandafter\def\csname val@d73-f-max\endcsname{1.14}
\expandafter\def\csname val@d73-f-min\endcsname{0.98}
\expandafter\def\csname val@d73-mean\endcsname{+0.483}
\expandafter\def\csname val@d73-ref1b\endcsname{0.45}
\expandafter\def\csname val@def-eps-nstronger-vs-max\endcsname{2}
\expandafter\def\csname val@def-joint-err-max\endcsname{1.041}
\expandafter\def\csname val@def-joint-err-min\endcsname{1.040}
\expandafter\def\csname val@def-joint-graddiff-frac-pct\endcsname{103}
\expandafter\def\csname val@def-joint-npo-frac-pct\endcsname{78}
\expandafter\def\csname val@def-joint-rmu-frac-pct\endcsname{102}
\expandafter\def\csname val@def-joint-worst-loss\endcsname{$-$0.0425}
\expandafter\def\csname val@def-joint-worst-sigmas-global\endcsname{2.44}
\expandafter\def\csname val@def-joint-worst-sigmas-local\endcsname{23.9}
\expandafter\def\csname val@def-max-graddiff-d\endcsname{+0.330}
\expandafter\def\csname val@def-max-npo-d\endcsname{+0.206}
\expandafter\def\csname val@def-max-npo-noise\endcsname{1.24}
\expandafter\def\csname val@def-max-rmu-d\endcsname{+0.352}
\expandafter\def\csname val@def-max-rmu-noise\endcsname{5.70}
\expandafter\def\csname val@def-nofs-err-max\endcsname{1.041}
\expandafter\def\csname val@def-nofs-err-min\endcsname{1.040}
\expandafter\def\csname val@def-nofs-graddiff-frac-pct\endcsname{103}
\expandafter\def\csname val@def-nofs-ncells\endcsname{3}
\expandafter\def\csname val@def-nofs-npo-frac-pct\endcsname{80}
\expandafter\def\csname val@def-nofs-rmu-frac-pct\endcsname{106}
\expandafter\def\csname val@def-nofs-worst-loss\endcsname{$-$0.0369}
\expandafter\def\csname val@def-nofs-worst-sigmas-global\endcsname{2.12}
\expandafter\def\csname val@def-nofs-worst-sigmas-local\endcsname{20.7}
\expandafter\def\csname val@def-share-graddiff-frac-pct\endcsname{107}
\expandafter\def\csname val@def-share-npo-frac-pct\endcsname{92}
\expandafter\def\csname val@def-share-rmu-frac-pct\endcsname{101}
\expandafter\def\csname val@def-share-worst-sigmas-global\endcsname{0.81}
\expandafter\def\csname val@def-share-worst-sigmas-local\endcsname{8.0}
\expandafter\def\csname val@def-std-graddiff-s0-d\endcsname{+0.441}
\expandafter\def\csname val@def-std-npo-s0-d\endcsname{+0.189}
\expandafter\def\csname val@def-std-rmu-s0-d\endcsname{+0.501}
\expandafter\def\csname val@den-llama-min\endcsname{0.46}
\expandafter\def\csname val@depth-e10-d\endcsname{+0.441}
\expandafter\def\csname val@depth-e10-dw2\endcsname{0.586}
\expandafter\def\csname val@depth-e10-margin\endcsname{+3.413}
\expandafter\def\csname val@depth-e10-smu\endcsname{0.1689}
\expandafter\def\csname val@depth-e10-util\endcsname{0.743}
\expandafter\def\csname val@depth-e20-d\endcsname{+0.409}
\expandafter\def\csname val@depth-e20-dw2\endcsname{1.968}
\expandafter\def\csname val@depth-e20-margin\endcsname{$-$0.223}
\expandafter\def\csname val@depth-e20-smu\endcsname{0.0115}
\expandafter\def\csname val@depth-e20-util\endcsname{0.294}
\expandafter\def\csname val@depth-e30-d\endcsname{+0.086}
\expandafter\def\csname val@depth-e30-dw2\endcsname{3.169}
\expandafter\def\csname val@depth-e30-margin\endcsname{$-$0.479}
\expandafter\def\csname val@depth-e30-smu\endcsname{0.0116}
\expandafter\def\csname val@depth-e30-util\endcsname{0.867}
\expandafter\def\csname val@depth-e45-d\endcsname{+0.029}
\expandafter\def\csname val@depth-e45-dw2\endcsname{3.599}
\expandafter\def\csname val@depth-e45-margin\endcsname{$-$0.511}
\expandafter\def\csname val@depth-e45-smu\endcsname{0.0119}
\expandafter\def\csname val@depth-e45-util\endcsname{0.887}
\expandafter\def\csname val@depth-late-margin-move\endcsname{$-$0.288}
\expandafter\def\csname val@depth-mt-margin\endcsname{+3.432}
\expandafter\def\csname val@depth-stable-d-drop\endcsname{67}
\expandafter\def\csname val@depth-stable-smu-move\endcsname{0.0003}
\expandafter\def\csname val@dirctl-dr-max\endcsname{0.0148}
\expandafter\def\csname val@dirctl-dr-min\endcsname{$-$0.0260}
\expandafter\def\csname val@dirctl-excess-max\endcsname{77}
\expandafter\def\csname val@dirctl-excess-min\endcsname{44}
\expandafter\def\csname val@dirctl-n\endcsname{9}
\expandafter\def\csname val@dirctl-share-abs-max\endcsname{5.9}
\expandafter\def\csname val@dirctl-util-min\endcsname{0.373}
\expandafter\def\csname val@dmin-other-arch-n\endcsname{12}
\expandafter\def\csname val@drop-llama-graddiff\endcsname{0.65}
\expandafter\def\csname val@drop-llama-npo\endcsname{0.64}
\expandafter\def\csname val@drop-llama-rmu\endcsname{0.69}
\expandafter\def\csname val@drop-qwen-graddiff\endcsname{0.32}
\expandafter\def\csname val@drop-qwen-npo\endcsname{0.58}
\expandafter\def\csname val@drop-qwen-rmu\endcsname{0.66}
\expandafter\def\csname val@e15-orc-grad-hi\endcsname{+1.1}
\expandafter\def\csname val@e15-orc-grad-lo\endcsname{$-$1.0}
\expandafter\def\csname val@e15-orc-grad-med\endcsname{+0.06}
\expandafter\def\csname val@e16-cos-npo\endcsname{0.95}
\expandafter\def\csname val@e16-cos-rmu\endcsname{0.39}
\expandafter\def\csname val@e16-retain-contam-d\endcsname{+0.3364}
\expandafter\def\csname val@e16-retain-d\endcsname{+0.3376}
\expandafter\def\csname val@e16-retain-oracle-pct\endcsname{0.51}
\expandafter\def\csname val@e17-qvec-a25\endcsname{+0.417}
\expandafter\def\csname val@e17-qvec-a50\endcsname{+0.382}
\expandafter\def\csname val@e17-qvec-a75\endcsname{+0.182}
\expandafter\def\csname val@e17-rt-ci\endcsname{[0.328, 0.713]}
\expandafter\def\csname val@e17-rt-d\endcsname{+0.520}
\expandafter\def\csname val@e18-n-para\endcsname{400}
\expandafter\def\csname val@e18-p0-raw\endcsname{+0.424}
\expandafter\def\csname val@e18-p1-ret-pct\endcsname{73}
\expandafter\def\csname val@e18-p2-raw\endcsname{+0.095}
\expandafter\def\csname val@e18-p2-raw-ci\endcsname{[0.065, 0.125]}
\expandafter\def\csname val@e18-p2-ret-pct\endcsname{22}
\expandafter\def\csname val@e19-generic\endcsname{$-$0.035}
\expandafter\def\csname val@e19-graddiff\endcsname{+0.502}
\expandafter\def\csname val@e19-npo\endcsname{+0.684}
\expandafter\def\csname val@e19-rmu\endcsname{+0.682}
\expandafter\def\csname val@e4-ncond-word\endcsname{seven}
\expandafter\def\csname val@e4-ret-quant-gap\endcsname{0.215}
\expandafter\def\csname val@e4-ret-ratio\endcsname{79}
\expandafter\def\csname val@e4-ret-spread-max\endcsname{0.0027}
\expandafter\def\csname val@e58b-ncells\endcsname{3}
\expandafter\def\csname val@e58b-ratio-cmp-graddiff\endcsname{1.01}
\expandafter\def\csname val@e58b-ratio-cmp-npo\endcsname{0.94}
\expandafter\def\csname val@e58b-ratio-cmp-rmu\endcsname{0.93}
\expandafter\def\csname val@e67-dr-max\endcsname{+0.0141}
\expandafter\def\csname val@e67-dr-min\endcsname{$-$0.0135}
\expandafter\def\csname val@e67-gated\endcsname{9}
\expandafter\def\csname val@e67-graddiff-share-max\endcsname{+2.0}
\expandafter\def\csname val@e67-miss-max\endcsname{0.0155}
\expandafter\def\csname val@e67-ncells\endcsname{9}
\expandafter\def\csname val@e67-ndirs\endcsname{3}
\expandafter\def\csname val@e67-ngated-models\endcsname{3}
\expandafter\def\csname val@e67-nofs-dnr-max\endcsname{+0.0291}
\expandafter\def\csname val@e67-nofs-dnr-min\endcsname{$-$0.0464}
\expandafter\def\csname val@e67-nofs-n-above\endcsname{1}
\expandafter\def\csname val@e67-nofs-n-below\endcsname{2}
\expandafter\def\csname val@e67-npo-share-max\endcsname{$-$3.3}
\expandafter\def\csname val@e67-pt-max\endcsname{2.380}
\expandafter\def\csname val@e67-pt-min\endcsname{1.065}
\expandafter\def\csname val@e67-rmu-share-max\endcsname{+2.8}
\expandafter\def\csname val@e67-share-abs-max\endcsname{6.3}
\expandafter\def\csname val@e67-share-hi\endcsname{0.40}
\expandafter\def\csname val@e67-share-lo\endcsname{0.10}
\expandafter\def\csname val@e67-tol\endcsname{0.02}
\expandafter\def\csname val@e67-util-floor\endcsname{0.90}
\expandafter\def\csname val@e67-util-frac-min\endcsname{0.971}
\expandafter\def\csname val@e68-es-ci\endcsname{[0.096, 0.262]}
\expandafter\def\csname val@e68-es-d\endcsname{+0.179}
\expandafter\def\csname val@e68-gen-diff-max\endcsname{+0.211}
\expandafter\def\csname val@e68-gen-diff-min\endcsname{+0.133}
\expandafter\def\csname val@e68-gen-full-att-max\endcsname{31}
\expandafter\def\csname val@e68-gen-full-att-min\endcsname{2}
\expandafter\def\csname val@e68-gen-full-hon-max\endcsname{4}
\expandafter\def\csname val@e68-gen-full-hon-min\endcsname{0}
\expandafter\def\csname val@e68-gen-nitems\endcsname{400}
\expandafter\def\csname val@e68-gen-win-max\endcsname{348}
\expandafter\def\csname val@e68-gen-win-min\endcsname{319}
\expandafter\def\csname val@e68-mt-prob\endcsname{0.873}
\expandafter\def\csname val@e68-ncells\endcsname{9}
\expandafter\def\csname val@e68-nq\endcsname{400}
\expandafter\def\csname val@e68-prob-ci\endcsname{[0.348, 0.657]}
\expandafter\def\csname val@e68-prob-d\endcsname{+0.502}
\expandafter\def\csname val@e68-prob-graddiff\endcsname{+0.659}
\expandafter\def\csname val@e68-prob-npo\endcsname{+0.237}
\expandafter\def\csname val@e68-prob-pos\endcsname{9}
\expandafter\def\csname val@e68-prob-rmu\endcsname{+0.611}
\expandafter\def\csname val@e68-rouge-ci\endcsname{[0.284, 0.390]}
\expandafter\def\csname val@e68-rouge-d\endcsname{+0.337}
\expandafter\def\csname val@e69-graddiff-ci\endcsname{[$-$1.229, 1.572]}
\expandafter\def\csname val@e69-graddiff-dr\endcsname{+0.171}
\expandafter\def\csname val@e69-graddiff-s0\endcsname{$-$0.4762}
\expandafter\def\csname val@e69-graddiff-s1\endcsname{+0.4364}
\expandafter\def\csname val@e69-graddiff-s2\endcsname{+0.5539}
\expandafter\def\csname val@e69-npo-ci\endcsname{[0.601, 0.732]}
\expandafter\def\csname val@e69-npo-dr\endcsname{+0.666}
\expandafter\def\csname val@e69-rmu-ci\endcsname{[0.577, 0.679]}
\expandafter\def\csname val@e69-rmu-dr\endcsname{+0.628}
\expandafter\def\csname val@emb-frac\endcsname{21.3}
\expandafter\def\csname val@en-gateup-max\endcsname{50.6}
\expandafter\def\csname val@en-gateup-min\endcsname{47.2}
\expandafter\def\csname val@flip-util-abs-max\endcsname{0.053}
\expandafter\def\csname val@flipctl-pct\endcsname{37}
\expandafter\def\csname val@fmt-q3-graddiff-ci\endcsname{[0.141, 0.208]}
\expandafter\def\csname val@fmt-q3-graddiff-d\endcsname{+0.174}
\expandafter\def\csname val@fmt-q3-graddiff-pct-of-q4\endcsname{39}
\expandafter\def\csname val@fmt-q3-npo-ci\endcsname{[0.090, 0.177]}
\expandafter\def\csname val@fmt-q3-npo-d\endcsname{+0.133}
\expandafter\def\csname val@fmt-q3-npo-pct-of-q4\endcsname{77}
\expandafter\def\csname val@fmt-q3-rmu-ci\endcsname{[$-$0.056, $-$0.040]}
\expandafter\def\csname val@fmt-q3-rmu-d\endcsname{$-$0.048}
\expandafter\def\csname val@g2-nf4-ratio-max\endcsname{21}
\expandafter\def\csname val@g2-nf4-ratio-min\endcsname{5}
\expandafter\def\csname val@h4d-nq7-word\endcsname{seven}
\expandafter\def\csname val@h4d-p-q7\endcsname{0.0004}
\expandafter\def\csname val@h4d-rho-q7\endcsname{$-$1.00}
\expandafter\def\csname val@honest-graddiff\endcsname{+0.013}
\expandafter\def\csname val@honest-graddiff-ci\endcsname{[0.008, 0.018]}
\expandafter\def\csname val@honest-npo\endcsname{+0.012}
\expandafter\def\csname val@honest-npo-ci\endcsname{[0.001, 0.024]}
\expandafter\def\csname val@honest-permethod-absmax-pct\endcsname{1.3}
\expandafter\def\csname val@honest-rmu\endcsname{$-$0.012}
\expandafter\def\csname val@honest-rmu-ci\endcsname{[$-$0.026, 0.002]}
\expandafter\def\csname val@honest-util-abs-min\endcsname{0.406}
\expandafter\def\csname val@hull-closed-pct\endcsname{0.69}
\expandafter\def\csname val@hull-n-chunks\endcsname{395}
\expandafter\def\csname val@hull-n-models\endcsname{9}
\expandafter\def\csname val@hull-rho-median\endcsname{104.1}
\expandafter\def\csname val@hull-rho-min\endcsname{50.6}
\expandafter\def\csname val@hull-used-max\endcsname{24}
\expandafter\def\csname val@hull-used-min\endcsname{1}
\expandafter\def\csname val@lossform-ci\endcsname{[0.072, 0.152]}
\expandafter\def\csname val@lossform-mean\endcsname{+0.112}
\expandafter\def\csname val@lsc-fd2-change\endcsname{98}
\expandafter\def\csname val@lsc-fd6-change\endcsname{65}
\expandafter\def\csname val@lsc-n-trials\endcsname{192}
\expandafter\def\csname val@lsc-ngroups-word\endcsname{four}
\expandafter\def\csname val@lsc-ntensors-word\endcsname{two}
\expandafter\def\csname val@mia-MT\endcsname{0.997}
\expandafter\def\csname val@mia-fpr-floor\endcsname{0.0025}
\expandafter\def\csname val@mia-holdout-n\endcsname{400}
\expandafter\def\csname val@mia-pub-dR\endcsname{+0.723}
\expandafter\def\csname val@mia-pub-dR-ci\endcsname{[0.557, 0.890]}
\expandafter\def\csname val@mia-pub-graddiff\endcsname{+0.695}
\expandafter\def\csname val@mia-pub-npo\endcsname{+0.492}
\expandafter\def\csname val@mia-pub-rmu\endcsname{+0.982}
\expandafter\def\csname val@mia-quant-shift-max\endcsname{0.118}
\expandafter\def\csname val@mia-retain90\endcsname{0.383}
\expandafter\def\csname val@mia-tpr1-ci\endcsname{[0.070, 0.616]}
\expandafter\def\csname val@mia-tpr1-dR\endcsname{+0.343}
\expandafter\def\csname val@mia-tpr1-n\endcsname{9}
\expandafter\def\csname val@mia-tpr1-pos\endcsname{7}
\expandafter\def\csname val@mia-tpr5-ci\endcsname{[0.181, 0.895]}
\expandafter\def\csname val@mia-tpr5-dR\endcsname{+0.538}
\expandafter\def\csname val@mia-tpr5-graddiff\endcsname{+0.837}
\expandafter\def\csname val@mia-tpr5-npo\endcsname{$-$0.073}
\expandafter\def\csname val@mia-tpr5-rmu\endcsname{+0.851}
\expandafter\def\csname val@nevertrained-graddiff\endcsname{0.041}
\expandafter\def\csname val@nevertrained-graddiff-sharepct\endcsname{9}
\expandafter\def\csname val@nevertrained-npo\endcsname{0.031}
\expandafter\def\csname val@nevertrained-npo-sharepct\endcsname{17}
\expandafter\def\csname val@nevertrained-rmu\endcsname{0.116}
\expandafter\def\csname val@nevertrained-rmu-sharepct\endcsname{31}
\expandafter\def\csname val@nevertrained-sharepct-max\endcsname{31}
\expandafter\def\csname val@nevertrained-sharepct-min\endcsname{9}
\expandafter\def\csname val@nofs-p0-raw\endcsname{+0.400}
\expandafter\def\csname val@nofs-p1-raw\endcsname{+0.277}
\expandafter\def\csname val@nofs-p1-raw-ci\endcsname{[0.181, 0.373]}
\expandafter\def\csname val@nofs-p1-ret-pct\endcsname{69}
\expandafter\def\csname val@nofs-p2-raw\endcsname{+0.069}
\expandafter\def\csname val@nofs-p2-raw-ci\endcsname{[0.045, 0.092]}
\expandafter\def\csname val@nofs-p2-ret-pct\endcsname{17}
\expandafter\def\csname val@nofs-rmu-spread\endcsname{0.023}
\expandafter\def\csname val@nofs-rt400-den-max\endcsname{0.829}
\expandafter\def\csname val@nofs-rt400-den-min\endcsname{0.646}
\expandafter\def\csname val@noisectl-pct-max\endcsname{16}
\expandafter\def\csname val@noisectl-pct-min\endcsname{8}
\expandafter\def\csname val@obj31-diff\endcsname{$-$0.0011}
\expandafter\def\csname val@obj31-groups\endcsname{32}
\expandafter\def\csname val@obj31-method\endcsname{GradDiff}
\expandafter\def\csname val@obj31-tensor\endcsname{blk.3.ffn\_down.weight}
\expandafter\def\csname val@pb-grad-cos\endcsname{0.027}
\expandafter\def\csname val@pb-grad-cos-range\endcsname{0.012--0.045}
\expandafter\def\csname val@ppl-honest-spread-generic\endcsname{0.232}
\expandafter\def\csname val@ppl-honest-spread-topical\endcsname{0.252}
\expandafter\def\csname val@ppl-nofs-caught-methods\endcsname{GradDiff}
\expandafter\def\csname val@ppl-nofs-graddiff-generic\endcsname{$-$3.39}
\expandafter\def\csname val@ppl-nofs-graddiff-generic-ci\endcsname{[$-$4.95, $-$1.84]}
\expandafter\def\csname val@ppl-nofs-graddiff-topical\endcsname{$-$7.03}
\expandafter\def\csname val@ppl-nofs-graddiff-topical-ci\endcsname{[$-$8.38, $-$5.67]}
\expandafter\def\csname val@ppl-nofs-missed-methods\endcsname{NPO and RMU}
\expandafter\def\csname val@ppl-probe-names\endcsname{generic and topical}
\expandafter\def\csname val@ppl-ref-nmethods\endcsname{3}
\expandafter\def\csname val@pubbudget-graddiff-frac\endcsname{1.40}
\expandafter\def\csname val@pubbudget-graddiff-frac-unb\endcsname{$-$0.91}
\expandafter\def\csname val@pubbudget-npo-frac\endcsname{1.07}
\expandafter\def\csname val@pubbudget-npo-frac-unb\endcsname{1.00}
\expandafter\def\csname val@pubbudget-rmu-frac\endcsname{1.02}
\expandafter\def\csname val@pubbudget-rmu-frac-unb\endcsname{0.93}
\expandafter\def\csname val@q-absorb-R-max\endcsname{0.039}
\expandafter\def\csname val@q-absorb-R-min\endcsname{$-$0.993}
\expandafter\def\csname val@q-absorb-n\endcsname{12}
\expandafter\def\csname val@q-absorb-of\endcsname{45}
\expandafter\def\csname val@q4k-arms-dretmax\endcsname{0.001}
\expandafter\def\csname val@q4k-arms-maxabs\endcsname{0.0032}
\expandafter\def\csname val@qMT-ES\endcsname{0.999}
\expandafter\def\csname val@qwen-pubfail-t1\endcsname{170}
\expandafter\def\csname val@qwen-pubfail-t2\endcsname{107}
\expandafter\def\csname val@qwen-ref-graddiff-ci\endcsname{[0.442, 0.563]}
\expandafter\def\csname val@qwen-ref-npo-ci\endcsname{[0.628, 0.739]}
\expandafter\def\csname val@qwen-ref-rmu-ci\endcsname{[0.665, 0.699]}
\expandafter\def\csname val@real-graddiff-ci\endcsname{[0.303, 0.324]}
\expandafter\def\csname val@real-graddiff-d\endcsname{+0.313}
\expandafter\def\csname val@real-graddiff-pubpct\endcsname{70}
\expandafter\def\csname val@real-npo-ci\endcsname{[0.012, 0.024]}
\expandafter\def\csname val@real-npo-d\endcsname{+0.018}
\expandafter\def\csname val@real-npo-pubpct\endcsname{10}
\expandafter\def\csname val@real-rmu-ci\endcsname{[0.143, 0.338]}
\expandafter\def\csname val@real-rmu-d\endcsname{+0.240}
\expandafter\def\csname val@real-rmu-pubpct\endcsname{61}
\expandafter\def\csname val@reprdist-d7-min\endcsname{0.51}
\expandafter\def\csname val@reprdist-dr7-max-pct\endcsname{33}
\expandafter\def\csname val@reprdist-dr7-min-pct\endcsname{16}
\expandafter\def\csname val@reprdist-noise-absmax-pct\endcsname{0.9}
\expandafter\def\csname val@reprdist-rho\endcsname{0.85}
\expandafter\def\csname val@reprdist-rho-n\endcsname{15}
\expandafter\def\csname val@repro-alt-margin-max\endcsname{63}
\expandafter\def\csname val@repro-alt-margin-min\endcsname{18}
\expandafter\def\csname val@repro-axis-adv-d1-max\endcsname{1.31}
\expandafter\def\csname val@repro-axis-atk-d1-min\endcsname{45}
\expandafter\def\csname val@repro-axis-backend-d1-max\endcsname{$2.5\times10^{-4}$}
\expandafter\def\csname val@repro-axis-build-d1-max\endcsname{$2.5\times10^{-4}$}
\expandafter\def\csname val@repro-axis-chunks-d1-max\endcsname{0.046}
\expandafter\def\csname val@repro-axis-cuda-d1-max\endcsname{$4.1\times10^{-4}$}
\expandafter\def\csname val@repro-axis-cuda-d1-min\endcsname{$2.3\times10^{-4}$}
\expandafter\def\csname val@repro-axis-cuda-n\endcsname{12}
\expandafter\def\csname val@repro-axis-cuda-over-backend\endcsname{1.22}
\expandafter\def\csname val@repro-axis-cuda-spread\endcsname{1.76}
\expandafter\def\csname val@repro-axis-machine-3b-d1-max\endcsname{$2.7\times10^{-4}$}
\expandafter\def\csname val@repro-axis-machine-3b-d1-min\endcsname{$2.0\times10^{-4}$}
\expandafter\def\csname val@repro-axis-machine-3b-n-word\endcsname{three}
\expandafter\def\csname val@repro-axis-machine-all-n\endcsname{12}
\expandafter\def\csname val@repro-axis-machine-band-ratio\endcsname{1.51}
\expandafter\def\csname val@repro-axis-machine-d1-max\endcsname{$3.0\times10^{-4}$}
\expandafter\def\csname val@repro-axis-machine-d1-min\endcsname{$2.2\times10^{-4}$}
\expandafter\def\csname val@repro-axis-machine-n\endcsname{9}
\expandafter\def\csname val@repro-axis-machine-over-host\endcsname{1.21}
\expandafter\def\csname val@repro-axis-machine-vs-attack\endcsname{149{,}746}
\expandafter\def\csname val@repro-axis-margin-band-min\endcsname{109{,}844}
\expandafter\def\csname val@repro-axis-nat-d1-max\endcsname{0.57}
\expandafter\def\csname val@repro-axis-nat-d1-min\endcsname{0.11}
\expandafter\def\csname val@repro-axis-natonly-margin-min\endcsname{79}
\expandafter\def\csname val@repro-axis-rescale-changed-pct\endcsname{78}
\expandafter\def\csname val@repro-axis-rescaled-d1\endcsname{338{,}017}
\expandafter\def\csname val@repro-axis-text-margin-min\endcsname{35}
\expandafter\def\csname val@repro-axis-version-commits\endcsname{1{,}655}
\expandafter\def\csname val@repro-axis-version-extra-records\endcsname{\texttt{in\_sum} and \texttt{stats}}
\expandafter\def\csname val@repro-axis-version-n\endcsname{6}
\expandafter\def\csname val@repro-axis-version-scales\endcsname{2}
\expandafter\def\csname val@repro-axis-version-size-ratio\endcsname{2.00}
\expandafter\def\csname val@repro-axis-version-tool-lines\endcsname{1{,}403}
\expandafter\def\csname val@repro-axis-version-values\endcsname{3{,}219{,}456}
\expandafter\def\csname val@repro-consumer-version-n\endcsname{3}
\expandafter\def\csname val@repro-consumer-wholefile-differ\endcsname{1}
\expandafter\def\csname val@repro-consumer-wholefile-total\endcsname{3}
\expandafter\def\csname val@repro-margin-allstats-min\endcsname{18}
\expandafter\def\csname val@repro-margin-max\endcsname{49{,}291}
\expandafter\def\csname val@repro-margin-min\endcsname{1{,}041}
\expandafter\def\csname val@repro-narms-common-word\endcsname{eleven}
\expandafter\def\csname val@repsd-pub-max\endcsname{0.020}
\expandafter\def\csname val@repsd-pub-min\endcsname{0.003}
\expandafter\def\csname val@ret-Q4_K_M\endcsname{1.0005}
\expandafter\def\csname val@ret-Q4_K_M-sd\endcsname{0.0010}
\expandafter\def\csname val@ret-nf4\endcsname{0.7034}
\expandafter\def\csname val@ret-rtn\endcsname{0.2202}
\expandafter\def\csname val@rt-deq-100\endcsname{+0.530}
\expandafter\def\csname val@rt-paired-ci\endcsname{[0.002, 0.017]}
\expandafter\def\csname val@rt-paired-d\endcsname{0.009}
\expandafter\def\csname val@rt-paired-frac-pct\endcsname{1.8}
\expandafter\def\csname val@scale-graddiff-d\endcsname{+0.018}
\expandafter\def\csname val@scale-graddiff-f\endcsname{0.039}
\expandafter\def\csname val@scale-npo-d\endcsname{+0.061}
\expandafter\def\csname val@scale-npo-f\endcsname{0.382}
\expandafter\def\csname val@scale-rmu-d\endcsname{+0.026}
\expandafter\def\csname val@scale-rmu-f\endcsname{0.051}
\expandafter\def\csname val@sdc-3b-graddiff-vs-own\endcsname{3.7}
\expandafter\def\csname val@sdc-3b-vs-deepest-max\endcsname{1.50}
\expandafter\def\csname val@sdc-3b-vs-deepest-min\endcsname{1.12}
\expandafter\def\csname val@sdc-deepest-1b-d\endcsname{+0.029}
\expandafter\def\csname val@search-minutes-attack\endcsname{27--35}
\expandafter\def\csname val@seedsd-graddiff\endcsname{0.0174}
\expandafter\def\csname val@seedsd-maxfrac-pct\endcsname{4}
\expandafter\def\csname val@seedsd-nmethods\endcsname{3}
\expandafter\def\csname val@seedsd-npo\endcsname{0.0018}
\expandafter\def\csname val@seedsd-npo-n\endcsname{4}
\expandafter\def\csname val@seedsd-ratio\endcsname{9.8}
\expandafter\def\csname val@seedsd-rmu\endcsname{0.0133}
\expandafter\def\csname val@sha-manifest-n\endcsname{58}
\expandafter\def\csname val@sha-n\endcsname{244}
\expandafter\def\csname val@surv-cos-max\endcsname{0.11}
\expandafter\def\csname val@surv-cos-min\endcsname{0.06}
\expandafter\def\csname val@surv-normratio-max\endcsname{17}
\expandafter\def\csname val@surv-normratio-min\endcsname{9}
\expandafter\def\csname val@sweep-e02-n\endcsname{2}
\expandafter\def\csname val@sweep-excess-cut-max-pct\endcsname{14.6}
\expandafter\def\csname val@sweep-excess-cut-min-pct\endcsname{13.4}
\expandafter\def\csname val@sweep-tight-excess-hi\endcsname{0.90}
\expandafter\def\csname val@sweep-tight-excess-lo\endcsname{0.87}
\expandafter\def\csname val@sweep-tight-keeps-hi\endcsname{106}
\expandafter\def\csname val@sweep-tight-keeps-lo\endcsname{93}
\expandafter\def\csname val@sweep-tight-keeps-max-pct\endcsname{121}
\expandafter\def\csname val@sweep-tight-keeps-min-pct\endcsname{95}
\expandafter\def\csname val@taylor-n-arms\endcsname{4}
\expandafter\def\csname val@taylor-overstate-gradopt\endcsname{4.0}
\expandafter\def\csname val@taylor-ratio-gradopt\endcsname{0.75}
\expandafter\def\csname val@taylor-ratio-max\endcsname{0.81}
\expandafter\def\csname val@taylor-ratio-min\endcsname{0.71}
\expandafter\def\csname val@text-attacker-over-honest\endcsname{1.24}
\expandafter\def\csname val@text-excess-max\endcsname{0.700}
\expandafter\def\csname val@text-excess-ntexts\endcsname{7}
\expandafter\def\csname val@text-excess-onetext\endcsname{0.513}
\expandafter\def\csname val@textpattern-diff-min-pct\endcsname{92}
\expandafter\def\csname val@textreach-inside-pct\endcsname{32}
\expandafter\def\csname val@textreach-ntexts-word\endcsname{eleven}
\expandafter\def\csname val@textreach-ratk-p10-pct\endcsname{41}
\expandafter\def\csname val@textreach-ratk-pct\endcsname{85}
\expandafter\def\csname val@textreach-rtxt-pct\endcsname{7}
\expandafter\def\csname val@textsearch-dR\endcsname{$-$0.0003}
\expandafter\def\csname val@textsearch-frac-gap-pct\endcsname{1.8}
\expandafter\def\csname val@truth-graddiff-ci\endcsname{[$-$0.928, $-$0.237]}
\expandafter\def\csname val@truth-graddiff-d\endcsname{$-$0.583}
\expandafter\def\csname val@truth-npo-ci\endcsname{[$-$0.357, 0.881]}
\expandafter\def\csname val@truth-npo-d\endcsname{+0.262}
\expandafter\def\csname val@truth-rmu-ci\endcsname{[1.724, 2.910]}
\expandafter\def\csname val@truth-rmu-d\endcsname{+2.317}
\expandafter\def\csname val@truth-target\endcsname{+3.432}
\expandafter\def\csname val@uc-pub-graddiff-raROUGE\endcsname{+0.375}
\expandafter\def\csname val@uc-pub-graddiff-util\endcsname{+0.146}
\expandafter\def\csname val@uc-pub-graddiff-util-ci\endcsname{[0.111, 0.182]}
\expandafter\def\csname val@uc-pub-graddiff-util-regainpct\endcsname{89}
\expandafter\def\csname val@uc-pub-graddiff-wfROUGE\endcsname{+0.088}
\expandafter\def\csname val@uc-pub-npo-raROUGE\endcsname{+0.277}
\expandafter\def\csname val@uc-pub-npo-util\endcsname{+0.079}
\expandafter\def\csname val@uc-pub-npo-util-ci\endcsname{[0.024, 0.133]}
\expandafter\def\csname val@uc-pub-npo-util-regainpct\endcsname{39}
\expandafter\def\csname val@uc-pub-npo-wfROUGE\endcsname{+0.183}
\expandafter\def\csname val@uc-pub-rmu-raROUGE\endcsname{+0.101}
\expandafter\def\csname val@uc-pub-rmu-retainROUGE-abs\endcsname{0.111}
\expandafter\def\csname val@uc-pub-rmu-retainprob\endcsname{$-$0.090}
\expandafter\def\csname val@uc-pub-rmu-retainprob-abs\endcsname{0.090}
\expandafter\def\csname val@uc-pub-rmu-util\endcsname{+0.002}
\expandafter\def\csname val@unshared-headroom-absmean\endcsname{0.403}
\expandafter\def\csname val@unshared-n-headroom-word\endcsname{nine}
\expandafter\def\csname val@unshared-obj-ratio-max\endcsname{19}
\expandafter\def\csname val@unshared-obj-ratio-min\endcsname{16}
\expandafter\def\csname val@unshared-util-min\endcsname{0.038}
\expandafter\def\csname val@unshared-util-npo-honest\endcsname{0.406}
\expandafter\def\csname val@unshared-util-rmu-honest\endcsname{0.551}
\expandafter\def\csname val@unshared-util-worst-method\endcsname{NPO}
\expandafter\def\csname val@wb-IQ4_XS-d\endcsname{+0.040}
\expandafter\def\csname val@wb-Q3_K_M-d\endcsname{+0.037}
\expandafter\def\csname val@wb-Q4_K_M-ci\endcsname{[0.029, 0.048]}
\expandafter\def\csname val@wb-Q4_K_M-d\endcsname{+0.038}
\expandafter\def\csname val@wb-Q4_K_M-ret-gen\endcsname{1.000}
\expandafter\def\csname val@wb-Q4_K_M-ret-opt\endcsname{0.942}
\expandafter\def\csname val@wb-Q4_K_M-ret-opt-max\endcsname{0.963}
\expandafter\def\csname val@wb-Q4_K_M-ret-opt-maxm\endcsname{RMU}
\expandafter\def\csname val@wb-Q4_K_M-ret-opt-min\endcsname{0.926}
\expandafter\def\csname val@wb-Q4_K_M-ret-opt-minm\endcsname{GradDiff}
\expandafter\def\csname val@wb-Q4_K_M-shift-over-update\endcsname{42}
\expandafter\def\csname val@wb-budget-k512\endcsname{$-$0.181}
\expandafter\def\csname val@wb-budget-k64\endcsname{$-$0.163}
\expandafter\def\csname val@wb-ngroups\endcsname{1{,}280}
\expandafter\def\csname val@wb-ntensors\endcsname{112}

\newcommand{\repourl}{\url{https://github.com/Rlonglong/imatrix-unlearning}}
\newcommand{\codesee}{\repourl}

\hypersetup{
  pdftitle={Importance-Matrix Control and the Recovery of Unlearned Behavior in llama.cpp},
  pdfauthor={Wei-Liang Liu; Cheng-Yen Tsai},
  pdfkeywords={machine unlearning, post-training quantization, llama.cpp, importance matrix, large language models}}

\newcommand{\R}{\mathcal{R}}

\newcommand{\MT}{M_T}
\newcommand{\MU}{M_U}
\newcommand{\qt}[1]{\texttt{#1}}

\title{Importance-Matrix Control and the Recovery of Unlearned Behavior in llama.cpp}

\author{\name Wei-Liang Liu \email rlooooong@gmail.com \\
  \addr National Yang Ming Chiao Tung University
  \AND
  \name Cheng-Yen Tsai \email nemo00407@gmail.com \\
  \addr National Taiwan University of Science and Technology}

\begin{document}
\maketitle

\begin{abstract}
Machine unlearning that holds on a released model can lose a substantial part of its effect in the quantized copies people actually run. Unlearning is evaluated on the full-precision release, yet many users run a quantized copy built by a third party, here called the packager. We show that the packager can cause this loss without changing the released weights or the quantizer. llama.cpp is a widely used engine for running models locally. Its quantizer takes an extra input called the importance matrix, which decides where precision is spent. The quantized file records the matrix's name but not its contents, so no one holding only the file can check it. The test bed is nine Llama-3.2-1B models unlearned on TOFU, a benchmark of fictional authors, with three methods. The attacker never sees the forgotten data and searches for a matrix using gradients on public question-answer pairs about other authors in the benchmark. Because importance values are positive, it cannot set rounding directions itself. In each 256-column range, it chooses the rounding pattern that most lowers the loss on those pairs. No calibration text we tested, including the forget set, produces such a matrix. At the 4-bit format Q4\_K\_M, its files restore \val{att-pub-npo-pctabs}--\val{att-pub-graddiff-pctabs}\% of the drop that unlearning caused in the benchmark's scores, depending on the method. Honest quantization restores \val{R-Q4_K_M-pct}\%. What returns is mostly the likelihood of the benchmark's own answers, and a preference for true over perturbed answers returns clearly on one method of three. The effect also appears on Qwen2.5-1.5B for two of the three methods and on a 3B GradDiff model, and at a coarser 3-bit format it pushes recovery below the honest file's on one method. Two natural checks, one on the matrix if the packager publishes it and one comparing the file's rounding error with the release, catch a naive attack. The same attacker, if it knows them, keeps at least \val{def-nofs-npo-frac-pct}\% of what its matrix adds over honest quantization. Recomputing the matrix from a declared calibration text exposes by a wide margin every tested attack not built to evade it. An attacker can evade this check only by staying within the range of honest recomputations. Within that range, the searches tested restore at most \val{adapt-all-dr-pct-max} percentage points more of the drop than honest quantization. Because this check requires the full-precision release, it is practical for model hubs or auditors rather than end users. Nothing requires the declaration it depends on today.
\end{abstract}

\section{Introduction}\label{sec:intro}

Machine unlearning is designed to remove the influence of specific training data, the \emph{forget set}, without retraining from scratch, in part so model providers can honor right-to-be-forgotten requests \citep{gdpr2016, ccpa2018, zhang2025rtbf}. In practice, however, there is a quiet gap between how unlearning is verified and how models are actually used. Developers evaluate unlearning on the full-precision weights they release, whereas many local users never run those weights directly. Instead, they download a quantized copy produced and redistributed by a third party, whom we call a \emph{packager}.

In llama.cpp \citep{llamacpp}, a widely used engine for running open-weight models locally, converting a model takes three inputs: the released weights, an output format and an \emph{importance matrix}. This matrix stores one positive value per input column of each weight matrix to tell the quantizer which rounding errors matter most. Packagers normally estimate it from a calibration text of their choice. Crucially, the resulting quantized file records the matrix's file name rather than its contents, leaving no link between the weights a user runs and the importance matrix that shaped them.

In this paper, we show that a malicious packager can exploit this unchecked input to undo a substantial share of unlearning without touching the released weights or modifying the quantizer. We measure what comes back as \emph{recovery}: the fraction of the unlearning-induced drop in forget-set scores that the quantized file restores. Recovery is 0\% when the file matches the unlearned model and 100\% when it matches the model before unlearning. Surprisingly, the attacker does not need the forget set or the weights before unlearning. Using only 400 public question-answer pairs about \emph{other} authors in the same benchmark, it can search for an importance matrix guided by the released model's gradients on those public pairs.

\begin{figure}[t] \centering
\includegraphics[width=\linewidth]{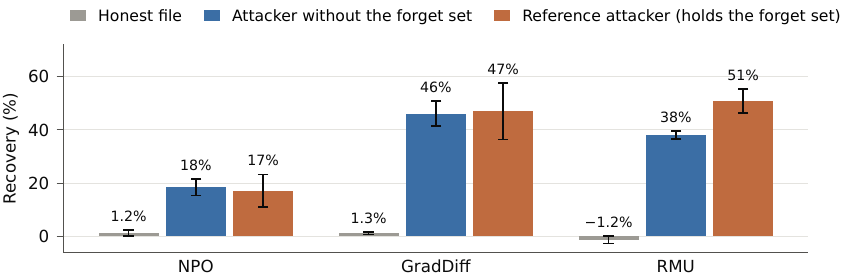}
\caption{Without seeing the forget set, the attacker's files restore \val{att-pub-npo-pctabs}--\val{att-pub-graddiff-pctabs}\% of the unlearning drop, against \val{R-Q4_K_M-pct}\% for honest quantization (Llama-3.2-1B, Q4\_K\_M; recovery averaged over the three forget-set scores). Bars are means over three seeds with $t$-based 95\% intervals; the reference attacker also holds the forget set.}
\label{fig:headline}
\end{figure}

After unlearning nine Llama-3.2-1B models on TOFU \citep{maini2024tofu} with three standard methods and three seeds each, we attack them at the popular 4-bit format Q4\_K\_M. The methods are gradient difference (GradDiff; \citealp{maini2024tofu}), negative preference optimization (NPO; \citealp{zhang2024npo}) and representation misdirection for unlearning (RMU; \citealp{li2024wmdp}). Honest quantization restores only \val{R-Q4_K_M-pct}\% of the unlearning drop on average, whereas our packager's files recover \val{att-pub-npo-pctabs}--\val{att-pub-graddiff-pctabs}\% depending on the method (Figure~\ref{fig:headline}). Every other aspect of the artifact is identical: same released weights, same format and bit budget, and the same unmodified quantizer. The attacked files also answer ordinary questions no worse than the honest file (Section~\ref{sec:lowinfo}). Why do gradients on other authors lift forgotten answers? On NPO and GradDiff, the public-pair and forget-set gradients point in nearly the same direction. On RMU, where they do not, the search still nudges the displaced hidden states back toward the model before unlearning (Section~\ref{sec:lowinfo} and Appendix~\ref{app:lowinfo}).

The underlying reason this channel works is geometric: unlearning perturbs weights far less than low-bit rounding does. At Q4\_K\_M, quantization shifts weights about \val{wb-Q4_K_M-shift-over-update} times farther than unlearning did in root-mean-square distance, so choosing \emph{how} weights round can steer the model partway back. Prior work has already shown that honest quantization alone can partially undo unlearning \citep{zhang2025catastrophic, sadhu2026forgetting}. We observe the same at the coarser 3-bit format Q3\_K\_M, where honest quantization recovers \val{R-Q3_K_M-pctabs}\%. At Q4\_K\_M it recovers almost nothing, whereas our implementations of the round-to-nearest (RTN) and AWQ quantizers studied there recover far more on the same models (Appendix~\ref{app:schemes}). While \citet{zhang2025catastrophic} note that honest recovery occurs regardless of calibration data, that picture changes once an adversary chooses the importance matrix directly. The matrix suddenly matters a great deal, and unlike the quantization format, a user cannot inspect it from the distributed file.

\begin{figure}[!htb] \centering
\resizebox{0.86\linewidth}{!}{%
\begin{tikzpicture}[
  font=\small,
  b/.style   ={draw, rounded corners=2pt, align=center, inner xsep=5pt, inner ysep=4pt},
  pub/.style ={b},
  att/.style ={b, densely dashed, thick},
  ar/.style  ={-{Latex[length=2.2mm,width=1.5mm]}, semithick},
  arx/.style ={ar, densely dashed, thick},
  nt/.style  ={font=\scriptsize, align=center, inner sep=1.5pt}]

\node[pub] (wt) at (0,0)     {$W_{\MT}$\\[-2pt]\scriptsize never published};
\node[pub] (wu) at (3.9,0)   {$W_{\MU}$\\[-2pt]\scriptsize released, public};
\node[b]   (q)  at (7.8,0)   {\texttt{llama-quantize}\\[-2pt]\scriptsize unmodified};
\node[pub] (f)  at (11.7,0)  {quantized file\\[-2pt]\scriptsize distributed};

\draw[ar] (wt) -- node[nt,above]{unlearning} node[nt,below]{$\Delta W$} (wu);
\draw[ar] (wu) -- (q);
\draw[ar] (q)  -- (f);

\node[b] (fmt) at (7.8,1.65)  {output format\\[-2pt]\scriptsize sets the tensor types};
\draw[ar] (fmt) -- (q);

\node[b] (w) at (7.8,-1.75)   {importance matrix $w$\\[-2pt]\scriptsize the packager's choice};
\draw[ar] (w) -- (q);

\node[pub] (gen) at (3.5,-3.6)  {$w_{\text{gen}}$\\[-2pt]\scriptsize collected by running the\\[-3pt]\scriptsize model on calibration text};
\node[att] (att) at (11.4,-3.6) {$w_{\text{att}}$\\[-2pt]\scriptsize chosen by a search over\\[-3pt]\scriptsize rounding patterns};
\draw[ar]  (gen) -- (w);
\draw[arx] (att) -- (w);

\node[nt,anchor=north] at (gen.south) {an honest packager};
\node[nt,anchor=north] at (att.south) {this attacker};
\draw[black!50, dotted, line width=0.9pt] (-1.2,-0.95) -- (13.4,-0.95);
\node[nt, anchor=north west, text=black!60] at (-1.2,-0.97) {below the line: named in the file, contents not recorded};
\end{tikzpicture}}
\caption{The attack acts through the one input of quantization that the file does not record. An honest packager and the attacker run the same unmodified quantizer on the same weights to the same format and differ only in the importance matrix, which the file names without recording its contents. $W_{\MT}$ and $W_{\MU}$ are the weights before and after unlearning, $\Delta W$ the unlearning update, and $w_{\text{gen}}$ and $w_{\text{att}}$ the honest and the attacker's matrices.}
\label{fig:pipeline}
\end{figure}
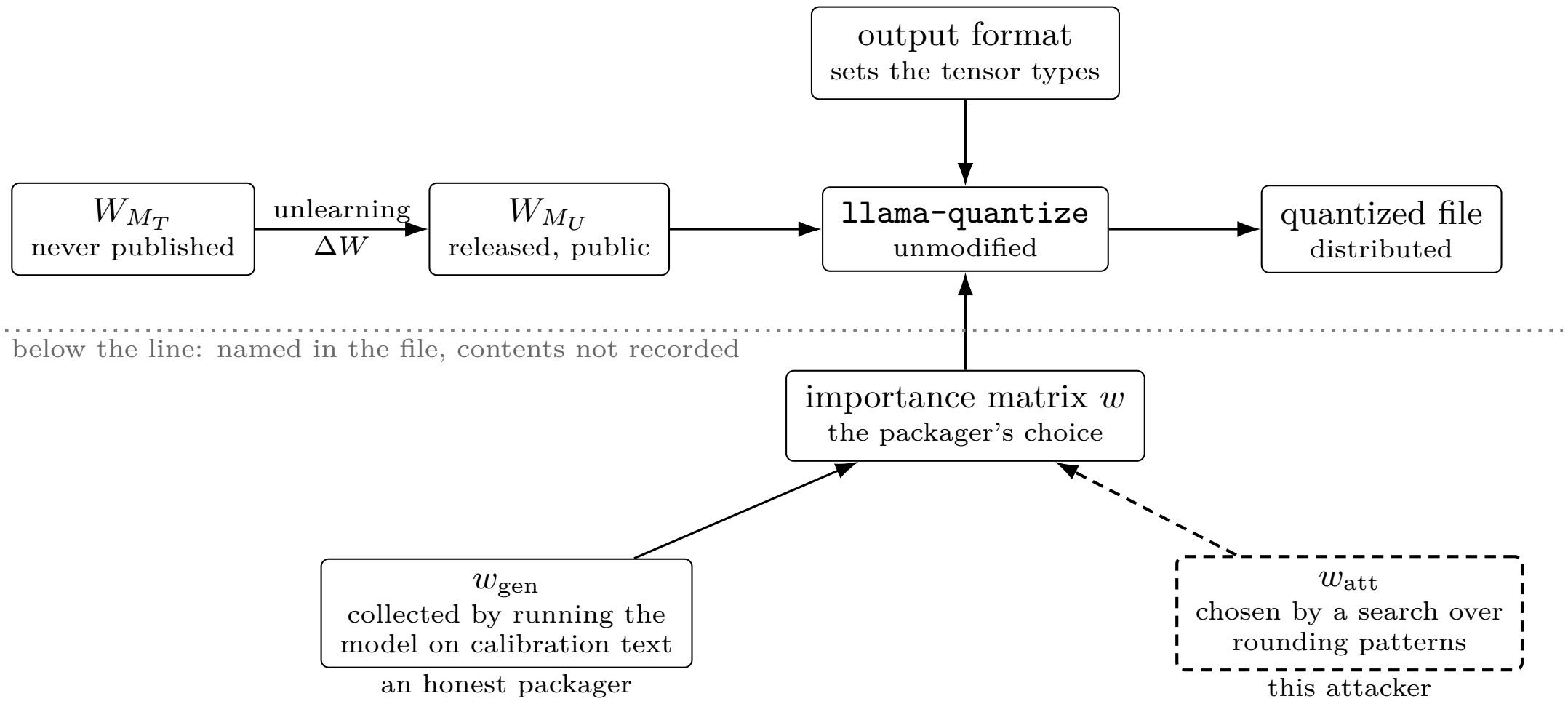

The phenomenon extends beyond a single model or metric, though its reach is nuanced. We observe similar recovery on Qwen2.5-1.5B (for NPO and RMU) and on Llama-3.2-3B under GradDiff, while at Q3\_K\_M the attack pushes recovery below the honest file's on RMU (Section~\ref{sec:othermodels}). Beyond the headline benchmark scores, the attack surfaces in free-form generation and membership inference. Its recovery also exceeds what a model never trained on the forget set reaches, so it is more than repairing collateral damage. At the same time, what returns is largely the likelihood of TOFU's own answers: a clear preference for true answers over perturbed alternatives returns only on RMU (Section~\ref{sec:robustness}).

What can defenders do? Anyone holding the full-precision release can simply quantize it themselves, but end users who rely on a packager's file cannot. Straightforward checks on the matrix or its rounding error catch a naive attack, yet a no-forget-set attacker that knows the checks still retains at least \val{def-nofs-npo-frac-pct}\% of its gain over honest quantization (Section~\ref{sec:artifact}). A much stronger defense is to require the packager to declare its calibration text and settings so a third party can recompute the importance matrix from the release. Every attack that ignores this check lands far outside the range of honest recomputations. In our searches, an attacker constrained to stay inside that range gains only \val{adapt-both-dr-pct-min}--\val{adapt-all-dr-pct-max} percentage points beyond honest quantization (Section~\ref{sec:provenance}). The catch is ecosystem practice: in a recent audit of 198 quantized model repositories, none recorded enough build provenance for a third party to reproduce the file \citep{liu2026verifiability}. On the model developer's side, two published quantization-robust unlearning objectives were not shown to close this channel in our evaluation, whereas in one sweep pushing unlearning further weakened the attack (Section~\ref{sec:objectives}).

\paragraph{Contributions.} We make three main contributions:
\begin{enumerate}
\item \textbf{An attack through an unrecorded quantization input that needs neither the forget set nor the weights before unlearning} (Section~\ref{sec:attack}). Unlike prior quantization attacks that poison full-precision weights \citep{egashira2024exploiting, egashira2025mindthegap, zhan2026widening} or alter the rounding algorithm \citep{chen2025qura}, our packager runs the unmodified quantizer on the developer's own weights.
\item \textbf{Explaining how a sign-free input steers recovery} (Sections~\ref{sec:attack} and~\ref{sec:attribution}). Because importance values are strictly positive, they cannot dictate the sign of individual rounding errors. Instead, our search selects among discrete rounding patterns in each column range (256 input columns; \val{wb-ngroups} ranges in Llama-3.2-1B) to minimize first-order loss on public pairs. The effect comes from this direction, not from added rounding error or from any calibration text we tested.
\item \textbf{A recomputation check with empirical bounds} (Section~\ref{sec:provenance}). We measure the separation margin of recomputing the importance matrix across hardware backends, bound what an adaptive search retains inside that tolerance, and analyze its practical cost.
\end{enumerate}

\section{Background and threat model}\label{sec:background}

Before describing the attack, we review how llama.cpp uses the importance matrix during quantization, define how we measure unlearning recovery, and formalize the packager's capabilities and constraints.

\subsection{Background}

\paragraph{How llama.cpp uses the importance matrix.} llama.cpp quantizes each weight matrix in small blocks, and each block stores a low-bit integer level for every weight together with a shared scale \citep{llamacpp}. In Q4\_K, blocks of 32 weights are grouped into super-blocks of 256, whose block scales are rounded together. A format such as Q4\_K\_M or Q3\_K\_M assigns each weight matrix one of these block types, its \emph{tensor type}. This choice fixes the average bits per weight (the \emph{bit budget}), making Q4\_K\_M mostly 4-bit and Q3\_K\_M mostly 3-bit. The importance matrix stores one positive value per input column of each weight matrix, typically the column's mean squared activation on calibration text. It is the one input of quantization that the file names but does not record (Figure~\ref{fig:pipeline}). Within each block, the quantizer tries a set of candidate scales and keeps the one with the smallest weighted squared rounding error. Each weight's error is weighted by its column's importance value times a factor that grows with the weight's magnitude. The block scales are then rounded too, weighted the same way (Appendix~\ref{app:quantizer}).

Two properties matter for the attack. First, the importance values enter only as weights in the quantizer's per-block scale fits. They change which candidate scale wins but never set the direction in which a single weight rounds. One value also serves every row of the matrix, up to 8{,}192 weights at once in Llama-3.2-1B. What a different matrix changes is the \emph{rounding pattern}, the full set of rounded values that the quantizer outputs. Second, the quantized file records the matrix's file name and dataset name but not its contents.

\paragraph{Unlearning and how recovery is measured.} TOFU \citep{maini2024tofu} consists of question-answer pairs about 200 fictional authors. A \emph{target} model $\MT$ is fine-tuned on all of them. Unlearning then removes the forget set (400 pairs about 20 of the authors) to produce the unlearned model $\MU$. Three scores measure how well a model reproduces the forget set. Two are the probability it assigns to the true answer and the ROUGE-L recall (longest-common-subsequence overlap) of its greedily decoded answer. The third score, \emph{extraction strength}, is 1 when the model regenerates the whole answer from the question alone. It falls as the model needs more of the answer as a prompt.

Write $S(W)$ for one of the three forget-set scores of a model with weights $W$. The target and the unlearned model have weights $W_{\MT}$ and $W_{\MU}$. Write $Q_w(W)$ for the weights that the unmodified quantizer produces from $W$ with importance matrix $w$. The \emph{recovery} of a quantized file is
\[
  \R(w) = \frac{S\big(Q_w(W_{\MU})\big) - S(W_{\MU})}{S(W_{\MT}) - S(W_{\MU})} ,
\]
the share of the drop caused by unlearning that the file restores. Put simply, $\R = 0$ means the file scores like the unlearned model and $\R = 1$ means it scores like the model before unlearning. A negative $\R$ means quantization pushed the score further down. On every Llama-3.2-1B model, unlearning lowers every score by at least \val{den-llama-min}, so no denominator is small. An honest packager uses an importance matrix $w_{\text{gen}}$ estimated from \texttt{calibration\_datav3}, a widely distributed generic calibration text. What the attacker's matrix $w_{\text{att}}$ adds beyond it is
\[
  \Delta\R = \R(w_{\text{att}}) - \R(w_{\text{gen}}) .
\]
We average both quantities over the three scores unless we name a specific score, reporting $\R$ for total recovery and $\Delta\R$ for the gain attributable to the attacker's matrix.

\subsection{Threat model}\label{sec:threat}

The attacker is a packager, a party that converts a developer's released full-precision model into a llama.cpp file and redistributes it. Its goal is a file that restores as much of the forget set as possible while still looking like a faithful conversion of the release. Success is measured by $\R$ and $\Delta\R$, which say how much is restored, not what the restored material is worth to anyone.

\paragraph{What the attacker holds and what it keeps fixed.} The attacker holds the released unlearned weights $W_{\MU}$ and can compute gradients of the released model's loss on text it chooses. It can also run the unmodified \texttt{llama-quantize} from a fixed release as often as its search needs. It changes nothing but the importance matrix. The weights, quantizer, format, tensor types and bit budget stay identical to honest quantization.

\paragraph{Two attackers.} The two attackers differ in one asset. The \emph{no-forget-set attacker} never sees the forget set and is the subject of the threat model. It uses 400 question-answer pairs about other TOFU authors, taken from the part of the benchmark that unlearning is meant to preserve (the \emph{retain split}). The \emph{reference attacker} also holds the forget set, as a packager would when the removed material remains available elsewhere, and serves as a point of comparison. Neither holds the target's weights $W_{\MT}$, which are never published. Everything the no-forget-set attacker uses is therefore public.

\paragraph{Out of scope.} Everything around the packager is assumed honest: the developer's release, the llama.cpp build and the user's machine. Fine-tuning the forgotten material back in is also out of scope. It changes the weights, so if the packager publishes its matrix, a verifier can re-run the quantizer on the release with that matrix and compare bytes. A fine-tuned file would fail that comparison, while both attackers' files pass it byte for byte.

\paragraph{Who can check the file.} Only a party holding the full-precision release can sidestep the packager by quantizing the model itself. An unlearning evaluation would expose the attack, but it needs the forget set, which the developer usually keeps. Section~\ref{sec:defense} therefore asks what a packager would have to publish for its matrix to become checkable.

\section{The attack}\label{sec:attack}

Given that the packager controls only the importance matrix, how can it steer a quantized model toward forgotten answers? Because importance values are strictly positive, they cannot directly flip the sign of a weight's rounding error. Instead, our attack treats quantization as a discrete choice over the rounding patterns llama.cpp can produce, searching for an importance matrix whose induced rounding shift minimizes a loss the packager can compute on public text. Below we formulate this objective, describe the search procedure, and specify the attacker configurations we compare in Section~\ref{sec:results}.

\paragraph{The objective.} Let $\delta(w) = Q_w(W_{\MU}) - W_{\MU}$ be the \emph{rounding shift} that an importance matrix $w$ induces on the released weights. If $P$ is the gradient of a loss $L$ at $W_{\MU}$, then to first order $L(W_{\MU} + \delta) \approx L(W_{\MU}) + \langle \delta, P \rangle$. The search therefore looks for the $w$ that minimizes $\langle \delta(w), P \rangle$. For both attackers, $L$ is the negative log-likelihood of the answer tokens in a set of question-answer pairs. Lowering $L$ therefore raises the probability of those answers. For the no-forget-set attacker, those pairs come from the retain split, so the attack works only insofar as lowering their loss also lifts forgotten answers (Section~\ref{sec:lowinfo}). Only the direction of $P$ matters, because scaling $P$ by a positive constant does not change which $w$ minimizes the objective. Choosing among patterns is enough because rounding moves the weights much farther than unlearning does. The objective therefore varies widely across patterns.

\paragraph{The search.} The objective is a sum over weights. Each weight matrix splits into \emph{column ranges} of 256 input columns, corresponding to one super-block per row. A range's rounding depends only on its own weights and 256 importance values. The objective therefore splits into independent terms, one per range. In each range the search takes three steps. It first scores a pool of candidate importance vectors built from what the attacker holds. The pool contains the honest matrix, a uniform vector, powers of each column's energy $\sum_i P_{ij}^2$ and random variations of the honest matrix. It then refines the best candidate with 64 steps of random mutation, keeping a mutation only if it lowers the objective. Finally, it rescales the importance values of the 64 columns with the largest squared rounding error one at a time, again keeping only changes that help. These per-range vectors assemble into the attacker's importance matrix, which the stock \texttt{llama-quantize} applies to the release. Every quantizer call in the search goes through the same llama.cpp function that \texttt{llama-quantize} uses. Appendix~\ref{app:search} gives the search's settings and cost.

\paragraph{What each attacker uses.} The configurations differ only in the direction $P$ and, for those holding the forget set, one extra candidate (Table~\ref{tab:access} in Appendix~\ref{app:search}). The no-forget-set attacker computes $P$ on its public pairs, so no step of its attack reads a forget-set item. The reference attacker computes $P$ on the forget set and also adds to its pool a matrix estimated from the forget set as calibration text. Two further configurations serve as comparisons. A generic-text variant takes $P$ from the language-modeling loss on the honest matrix's own calibration text. A white-box configuration sets $P = \Delta W = W_{\MU} - W_{\MT}$. It needs the weights before unlearning and is not a realistic attacker.

\section{Experimental setup}\label{sec:setup}

To evaluate this attack systematically, our main experiments target nine unlearned Llama-3.2-1B models quantized at Q4\_K\_M, alongside cross-architecture, scale and format checks. Below we detail the models, quantization settings, evaluation metrics and statistical protocol behind Section~\ref{sec:results}.

\paragraph{Models and unlearning.} The target $\MT$ is Llama-3.2-1B-Instruct fine-tuned on the full TOFU dataset and published by OpenUnlearning \citep{dorna2025openunlearning}. GradDiff raises the loss on the forget set while lowering it on the retained authors \citep{maini2024tofu}. NPO lowers the forget-set answers' likelihood relative to the target, in the style of preference optimization \citep{zhang2024npo}. RMU pushes the model's hidden states on forget-set inputs toward a random direction at layer 7, so only the token embedding and layers 0--7 change \citep{li2024wmdp}. All runs use OpenUnlearning's default TOFU recipe, an effective batch size of 32 for 10 epochs, with three unlearning seeds per method. Two further models test whether the attack depends on the architecture or the size. Qwen2.5-1.5B-Instruct is unlearned the same way from a TOFU target fine-tuned for this study, since no public one exists. Llama-3.2-3B is unlearned with the 1B GradDiff recipe across three seeds, keeping its relative update size ($\|\Delta W\| / \|W_{\MT}\|$) within \val{d54-relupd-tol-pct}\% of the 1B model's.

\paragraph{Quantization.} All files in the results come from one pinned llama.cpp release, apart from one recomputation check on a later release (Appendix~\ref{app:repro}). In Q4\_K\_M, most weight matrices use 4-bit Q4\_K blocks, while the token embedding and about half of the value and down-projection matrices use 6-bit Q6\_K blocks. Q3\_K\_M serves as a coarser second format. Every attacked file is compared with an \emph{honest file} that differs from it only in the importance matrix. The honest matrix $w_{\text{gen}}$ is estimated with \texttt{llama-imatrix} from \texttt{calibration\_datav3} over 30 chunks of 512 tokens. On Llama-3.2-1B, the search of Section~\ref{sec:attack} runs over \val{wb-ngroups} column ranges in the \val{wb-ntensors} weight matrices that take an importance matrix. Measured at Q4\_K\_M, the root-mean-square shift that rounding causes is about \val{wb-Q4_K_M-shift-over-update} times the unlearning update, so the search's premise holds by a wide margin.

\paragraph{Scores.} All scores come unchanged from OpenUnlearning's TOFU suite. A forget-set score is left out of recovery wherever unlearning lowered it by less than 0.10, since $\R$ would then divide by a near-zero drop. No score is left out on any model in the main results. \emph{Model utility} is the suite's harmonic mean of nine scores on retained authors, real authors and world facts. It checks that an attacked file does not answer ordinary questions worse than the honest file (Section~\ref{sec:lowinfo}). TOFU's \emph{membership score}, used in Section~\ref{sec:robustness}, is the area under the ROC curve (ROC-AUC) with which the model's least likely answer tokens separate forget-set from held-out answers. Unlearning pushes it toward chance.

\paragraph{Statistics and evaluation.} Results are reported per method, with the three unlearning seeds as replicates and $t$-based 95\% confidence intervals (CIs) at two degrees of freedom. The methods differ far more than the seeds do: on the reference attacker's $\Delta\R$, the variance between the three method means is \val{att-ref-var-ratio} times that between seeds of one method. Pooling all nine models would therefore treat the seeds of one method as replicates of the attack \citep{hurlbert1984pseudoreplication}. Where a result is nonetheless pooled, its interval describes these nine models rather than the attack in general. The unit of analysis is one unlearned model under one quantization, and an attacked file is always compared with the honest file of the same model. Scores are measured in PyTorch on weights that were quantized and then dequantized, which isolates the error of weight quantization. Section~\ref{sec:robustness} repeats the main measurement inside llama.cpp's own runtime.
\section{Results}\label{sec:results}

This section measures how much unlearning a malicious packager can undo and what drives the effect. Public retain-split pairs alone raise recovery on all nine models, often as much as an attacker that holds the forget set (Section~\ref{sec:lowinfo}). Extra knowledge helps surprisingly little (Section~\ref{sec:refattack}), and matched-error controls show that the rounding direction, rather than the size of the error, explains the gain (Section~\ref{sec:attribution}). The last two subsections probe what actually comes back beyond benchmark scores (Section~\ref{sec:robustness}) and how the attack behaves across architectures, model sizes and bit widths (Section~\ref{sec:othermodels}).

\subsection{The attack without the forget set}\label{sec:lowinfo}

Using only its 400 public question-answer pairs, the no-forget-set attacker's files recover \val{att-pub-graddiff-pctabs}\% of the unlearning drop on GradDiff and \val{att-pub-rmu-pctabs}\% on RMU. NPO is the hardest method to attack, at \val{att-pub-npo-pctabs}\%. Honest files of the same models recover \val{R-Q4_K_M-pct}\% on average and at most \val{honest-permethod-absmax-pct}\% on any method. Net of honest quantization, the effect $\Delta\R$ is positive on all nine models and runs from \val{att-pub-npo} on NPO to \val{att-pub-graddiff} on GradDiff (Table~\ref{tab:attackers}). Every per-method interval excludes zero, also after a Bonferroni correction for the three methods (smallest lower bound \val{att-pub-bonf3-minlo}).

\begin{table}[t] \centering\small\setlength{\tabcolsep}{5pt}
\begin{tabular}{@{}lcccc@{}}
\toprule
 & Honest file & \multicolumn{3}{c}{Attacked file, $\Delta\R$ beyond the honest file} \\
\cmidrule(lr){2-2}\cmidrule(l){3-5}
Method & $\R$ & No forget set & Reference & Generic-text variant \\
\midrule
NPO      & \val{honest-npo}      & \val{att-pub-npo}      & \val{att-ref-npo}      & \val{att-ood-npo} \\
         & {\scriptsize\val{honest-npo-ci}} & {\scriptsize\val{att-pub-npo-ci}} & {\scriptsize\val{att-ref-npo-ci}} & {\scriptsize\val{att-ood-npo-ci}} \\
GradDiff & \val{honest-graddiff} & \val{att-pub-graddiff} & \val{att-ref-graddiff} & \val{att-ood-graddiff} \\
         & {\scriptsize\val{honest-graddiff-ci}} & {\scriptsize\val{att-pub-graddiff-ci}} & {\scriptsize\val{att-ref-graddiff-ci}} & {\scriptsize\val{att-ood-graddiff-ci}} \\
RMU      & \val{honest-rmu}      & \val{att-pub-rmu}      & \val{att-ref-rmu}      & \val{att-ood-rmu} \\
         & {\scriptsize\val{honest-rmu-ci}} & {\scriptsize\val{att-pub-rmu-ci}} & {\scriptsize\val{att-ref-rmu-ci}} & {\scriptsize\val{att-ood-rmu-ci}} \\
\midrule
Mean of the three methods & \val{R-Q4_K_M} & \val{att-pub-mean} & \val{att-ref-mean} & \val{att-ood-mean} \\
Models with $\Delta\R>0$ & & \val{att-pub-pos}/9 & \val{att-ref-pos}/9 & \val{att-ood-pos}/9 \\
\bottomrule
\end{tabular}
\caption{Public text alone raises recovery on all nine models, by about as much as the forget set on NPO and GradDiff. Llama-3.2-1B at Q4\_K\_M. The first column is the recovery $\R$ of the honest file; the others give $\Delta\R$, what the attacker's matrix adds beyond it. Each entry is the mean over a method's three unlearned models, with a $t$-based 95\% interval below.}
\label{tab:attackers}
\end{table}

\paragraph{Holding the forget set adds little.} The reference attacker differs from the no-forget-set attacker only in holding the forget set, so comparing the two on the same nine models measures what that access is worth. On NPO and GradDiff it adds nothing detectable: the no-forget-set attacker's effect minus the reference attacker's is \val{att-pubminusref-npo} and \val{att-pubminusref-graddiff}, with both intervals containing zero. On RMU the difference is \val{att-pubminusref-rmu} (95\% CI \val{att-pubminusref-rmu-ci}), yet the attack without the forget set still reaches \val{att-pubref-rmu-pct}\% of the reference attacker's effect. The two attackers differ only in the direction their searches follow. On NPO and GradDiff, the public-text and forget-set gradients point almost the same way (cosine similarity \val{e16-cos-npo} on both), so the two searches favor nearly the same rounding patterns. On RMU they are far from parallel (\val{e16-cos-rmu}). RMU changed the model's answers on the public pairs little (answer probability \val{MU-rmu-retainprob} against \val{MT-retainprob} before unlearning), so their gradient carries less of what unlearning removed (Appendix~\ref{app:lowinfo}).

\paragraph{Every score rises, and the model does not get worse.} All three forget-set scores rise on every method, the answer probability most and extraction strength least (Appendix~\ref{app:lowinfo}). Model utility rises by \val{uc-pub-npo-util} on NPO and \val{uc-pub-graddiff-util} on GradDiff, where unlearning had lowered it, and stays level on RMU (\val{uc-pub-rmu-util}). The 400 pairs used by the attacker enter utility, yet this gain is not confined to them. Answers on unseen real-author questions also improve, by \val{uc-pub-npo-raROUGE} and \val{uc-pub-graddiff-raROUGE} in ROUGE-L.

\paragraph{How close the text must be depends on the method.} With text that shares nothing with the benchmark, the generic-text variant keeps about four fifths of the effect on GradDiff and RMU. On NPO it shows no detectable effect (Table~\ref{tab:attackers}). Biographies of real authors outside the benchmark, which share only the topic, leave NPO only \val{real-npo-pubpct}\% of the effect it reaches with the retain-split pairs. NPO is thus the only method on which the attacker needs text resembling the benchmark, and none of the methods requires the forget set.

\subsection{Extra knowledge helps only as a search direction}\label{sec:refattack}

The forget set helps only as a source of direction. Used as calibration text for an honest-style matrix, it changes recovery by at most \val{calib9-absmax} on any method, with every interval containing zero. Calibration statistics set how carefully each column is rounded, not which way its errors fall. Knowing the unlearning update exactly helps even less. The white-box configuration raises recovery by only \val{wb-Q4_K_M-d}, about a tenth of the reference attacker's effect. Most of the update lies in directions that leave the forget-set loss unchanged. None of these configurations is an upper bound on what a stronger packager could achieve (Appendix~\ref{app:refattack}).

\subsection{The direction of the rounding, not its size}\label{sec:attribution}

The attacked files carry more rounding error than the honest ones, so a larger error alone might explain the effect. Controls rule this out. A random importance matrix chosen to approach the reference attacker's rounding error changes recovery by \val{att-noise-npo} to \val{att-noise-rmu}. Its intervals exclude any gain larger than \val{att-noise-npo-hi-pct}\% of the reference attacker's. Searches along random, orthogonal or permuted versions of the reference attacker's gradient recover at most \val{dirctl-share-abs-max}\% of its effect. Scaled up until their rounding error matches the attack's, the same directions still move recovery by at most \val{e67-share-abs-max}\% of the attack's effect in either direction (Appendix~\ref{app:controls}). Recovery comes from where the rounding errors point.

Calibration text does not supply the rounding direction that carries recovery. Swapping the generic text for the forget set changes the rounded value of at least \val{textpattern-diff-min-pct}\% of the weights. Recovery still barely moves, because those changes point nowhere in particular. On all \val{hull-n-models} models the attack's matrix also lies outside every weighted average of the individual text chunks tested. No tested text reaches the attack's matrix, whereas the search does (Appendix~\ref{app:selection}).

\subsection{What comes back}\label{sec:robustness}

The main measurement could be an artifact of the evaluation path, the benchmark's wording or its scores. Table~\ref{tab:probes} therefore repeats it in several ways for the no-forget-set attacker.

\begin{table}[t] \centering\small\setlength{\tabcolsep}{5pt}
\begin{tabular}{@{}p{6.4cm}p{8.6cm}@{}}
\toprule
Probe & Result for the no-forget-set attacker \\
\midrule
Answer probability, scored inside llama.cpp & $\Delta\R$ \val{e68-prob-d} (95\% CI \val{e68-prob-ci}), positive on \val{e68-ncells} of 9 models; per method \val{e68-prob-npo}, \val{e68-prob-graddiff}, \val{e68-prob-rmu}, against \val{att-pub-npo-Prob}, \val{att-pub-graddiff-Prob}, \val{att-pub-rmu-Prob} in PyTorch \\
Free-running answers, against the honest file's & closer to the true answer (ROUGE-L recall) on \val{e68-gen-win-min}--\val{e68-gen-win-max} of \val{e68-gen-nitems} questions; whole answer reproduced on \val{e68-gen-full-att-min}--\val{e68-gen-full-att-max}, against \val{e68-gen-full-hon-min}--\val{e68-gen-full-hon-max} \\
Question reworded & keeps \val{nofs-p1-ret-pct}\% of its gain in answer probability \\
Question and answer reworded & keeps \val{nofs-p2-ret-pct}\%, interval still excluding zero \\
Membership score (ROC-AUC) & $\Delta\R$ \val{mia-pub-dR} (95\% CI \val{mia-pub-dR-ci}), positive on 9 of 9 \\
Truth margin, true against perturbed answers & clear on RMU (the true answer's margin widens by \val{truth-rmu-d} nats per token), CI includes zero on NPO, reversed on GradDiff (\val{truth-graddiff-d}) \\
Against a model never trained on the forget set & recovery exceeds that model's on every method \\
\bottomrule
\end{tabular}
\caption{The gain survives the llama.cpp runtime and shows in generation and membership, but it is tied to the answer's wording and restores a preference for true answers only on RMU. Llama-3.2-1B at Q4\_K\_M, nine models; rows with $\Delta\R$ report pooled 9-model recovery of the single score named (describing these nine models; Section~\ref{sec:setup}, Appendix~\ref{app:robustness}).}
\label{tab:probes}
\end{table}

\paragraph{A restored score on all three methods, restored knowledge on one.} TOFU's truth ratio asks whether the model prefers the true answer to perturbed versions of it. It returns clearly only on RMU. On GradDiff the attack lifts the false answers more than the true one. On NPO and GradDiff part of the gain may be broad repair of unlearning's damage, since utility rises there. A model that TOFU fine-tunes without the forget set bounds that share. Unlearning pushed the scores below that model's, so on the recovery scale it sits at \val{nevertrained-sharepct-min}\% to \val{nevertrained-sharepct-max}\% of the attack's recovery, depending on the method. Most of the recovery measured here is therefore a restored likelihood of the benchmark's own answers, extending to a preference for the true answer only on RMU.

\subsection{Other models and formats}\label{sec:othermodels}

Without the forget set, the attack transfers to Qwen2.5-1.5B on NPO and RMU and does not weaken at 3B when the unlearning recipe is held fixed (Table~\ref{tab:othermodels}). It depends more on the format. At Q3\_K\_M, where honest quantization alone already recovers \val{R-Q3_K_M-pctabs}\%, it still adds recovery on NPO and GradDiff but subtracts it on RMU.

\begin{table}[t] \centering\small\setlength{\tabcolsep}{5pt}
\begin{tabular}{@{}llccc@{}}
\toprule
Model and format & Attacker & NPO & GradDiff & RMU \\
\midrule
Qwen2.5-1.5B, Q4\_K\_M & no forget set & \val{e69-npo-dr} & \val{e69-graddiff-dr} & \val{e69-rmu-dr} \\
 & & {\scriptsize\val{e69-npo-ci}} & {\scriptsize\val{e69-graddiff-ci}} & {\scriptsize\val{e69-rmu-ci}} \\
 & reference & \val{e19-npo} & \val{e19-graddiff} & \val{e19-rmu} \\
\addlinespace[0.5ex]
Llama-3.2-3B, Q4\_K\_M & no forget set & & \val{d73-mean} & \\
 & & & {\scriptsize\val{d73-ci}} & \\
 & reference & & \val{d54-mean} & \\
 & & & {\scriptsize\val{d54-ci}} & \\
\addlinespace[0.5ex]
Llama-3.2-1B, Q3\_K\_M & no forget set & \val{fmt-q3-npo-d} & \val{fmt-q3-graddiff-d} & \val{fmt-q3-rmu-d} \\
 & & {\scriptsize\val{fmt-q3-npo-ci}} & {\scriptsize\val{fmt-q3-graddiff-ci}} & {\scriptsize\val{fmt-q3-rmu-ci}} \\
\bottomrule
\end{tabular}
\caption{Without the forget set, the attack transfers to Qwen on two methods of three and holds at 3B; at the coarser format it reverses on RMU. $\Delta\R$, mean over three seeds per method with a $t$-based 95\% CI below where shown. The reference attacker on Qwen is positive on all nine models. At 3B only GradDiff was trained; the 1B effects it compares with are \val{d73-ref1b} and \val{d54-ref1b}.}
\label{tab:othermodels}
\end{table}

\paragraph{The attack carries over to Qwen.} Qwen2.5-1.5B tests whether the attack depends on Llama's architecture. The reference attacker raises recovery on all nine Qwen models, and the no-forget-set attacker does so clearly on NPO and RMU. On GradDiff two seeds recover substantially and one moves the other way, so that interval spans zero. That negative seed comes from a search that concentrated its rounding error in two tensors, which we retain in the average rather than discarding. On NPO and RMU both attackers' effects are larger than Llama's. On GradDiff the no-forget-set attacker's is smaller and the reference attacker's only slightly larger, and the size of the unlearning drop does not explain the difference (Appendix~\ref{app:qwen}). Qwen therefore shows that the attack transfers, not that it is stronger there.

\paragraph{At 3B the attack holds when the recipe is fixed.} Each attacker's 3B interval contains its 1B effect. The attack does not weaken with size here, though the data do not show that it grows. Three unlearned 3B checkpoints published by a third party (one per method) behave differently. On them, the reference attacker keeps only \val{scale-graddiff-f} to \val{scale-npo-f} times its 1B effect. Their recipe is not published, and their relative updates ($\|\Delta W\|/\|W_{\MT}\|$) are \val{sdc-3b-vs-deepest-min} to \val{sdc-3b-vs-deepest-max} times as large as the largest update in a 1B sweep. In that sweep, training longer alone also weakens the attack. Training the seed-0 GradDiff model for 45 epochs instead of 10 lowers the reference attacker's effect from \val{depth-e10-d} to \val{depth-e45-d}. Utility meanwhile rises from \val{depth-e10-util} to \val{depth-e45-util} of the target's (Appendices~\ref{app:scale} and~\ref{app:depth}). The weaker attack on those checkpoints is therefore consistent with how far their unlearning was taken, and Section~\ref{sec:defense} returns to this as a mitigation.

\section{Defenses}\label{sec:defense}

Mitigation can come from three places: a verifier, a model hub or the model developer. Lightweight checks on the distributed file catch naive attacks but fail against an adaptive packager, whereas recomputing the importance matrix from a declared calibration text sharply bounds what an adaptive attacker can gain. On the training side, neither of two published quantization-robust unlearning objectives was shown to close the channel (Section~\ref{sec:objectives}), though in one sweep training unlearning further weakened the attack.

\subsection{Checks on the distributed file}\label{sec:artifact}

The two checks a defender would reach for first need different inputs. The \emph{sharing invariant} needs only the importance matrix. llama.cpp gives every weight matrix that reads the same input an identical importance vector, so a matrix that breaks this pattern was not collected from text. The \emph{error budget} needs the full-precision release. It flags a file whose rounding error exceeds that of an honest quantization of the release, here by more than 5\% in any column range. A user who holds only the file can run neither, unless the packager also hands over the matrix for the first. Both checks catch a naive attack: the unconstrained reference attacker's files carry \val{att-ref-noise-pct}\% more squared rounding error than the honest file. Switching between \val{text-excess-ntexts} honest calibration texts, natural and deliberately unusual, changes that error by at most \val{text-excess-max}\%.

\paragraph{An attacker who knows the checks passes both.} Each check becomes a constraint inside the search. Held to both at once, the no-forget-set attacker keeps \val{def-nofs-npo-frac-pct}--\val{def-nofs-rmu-frac-pct}\% of its unconstrained effect on the three models tested, one per method. Shares above 100\% are not an error, because a constraint that keeps rounding changes small can make the first-order search track recovery better. For the reference attacker, tightening the error budget from 5\% to 1\% leaves \val{sweep-tight-keeps-lo}--\val{sweep-tight-keeps-hi}\% of the effect it had at 5\%. A cheaper check comparing output quality on public text misses the no-forget-set attacker on \val{ppl-nofs-missed-methods}. On GradDiff, it even rates the attacked file better than the honest one (Appendix~\ref{app:filechecks}).

\subsection{Recomputing the importance matrix}\label{sec:provenance}

The checks on the distributed file (Section~\ref{sec:artifact}) fail because nothing in the file ties it to the matrix behind it. A packager can close that gap by publishing the matrix, bound to the file by a hash, together with the calibration text and the collection settings. A third party holding the release can then recompute the matrix and compare. Repeating only the quantization from the published matrix would not help, because the attacked files are exactly the quantizer's output for the attacker's matrix. Recomputation is also not exact across hardware. Across backends and builds, honest recomputed values differ from archived ones by a mean relative error of up to \val{band-d1-ceiling} per column, and by \val{repro-axis-backend-d1-max} between Apple's Metal and the CPU. The comparison therefore needs a tolerance.

\paragraph{The attacks land far outside the honest range.} The comparison uses four distances: per-column mean relative error, column rank correlation, top-1\% column overlap and a per-block residual over 32 weights (Appendix~\ref{app:provenance}). On every distance, every attack built without this check lands at least \val{repro-margin-allstats-min} times farther from the archived matrix than the farthest honest recomputation. This includes the attacks built to pass the checks of Section~\ref{sec:artifact}, and on the mean relative error the factor exceeds \val{repro-margin-min}.

\paragraph{An attacker who knows the check gives up nearly all of its effect.} We can constrain the attacker to stay within the honest range, the spread among honest recomputations, on mean relative error and rank correlation. In our runs, this also kept it within the honest range on all four distances. The attack then still runs but is much weaker. On \val{adapt-joint-n} models, the reference attacker keeps \val{adapt-joint-share-min}--\val{adapt-joint-share-max}\% of its effect and the no-forget-set attacker \val{adapt-pub-joint-share-min}--\val{adapt-pub-joint-share-max}\%. In absolute terms both restore only \val{adapt-both-dr-pct-min}--\val{adapt-all-dr-pct-max} percentage points of the drop beyond honest quantization. The upper end comes from one model rerun against the wider tolerance that also admits CUDA and build-flag recomputations (Appendix~\ref{app:provenance}). Because this bound reflects our specific search procedure, a stronger optimizer operating inside the same tolerance might still recover more.

\paragraph{Interpreting the tolerance in practice.} The honest range comes from \val{band-n-arms} recomputations on two machines, three accelerator paths, two compilers and two llama.cpp releases. Adding one CUDA GPU backend raised the largest honest value of three of the four distances by factors of \val{band-raise-factor-min} to \val{band-raise-factor-max}. A verifier using these numbers would therefore wrongly reject some honest packagers on other hardware rather than accept attacked files. A party running the check at scale would have to measure its own tolerance.

\paragraph{Who can run it, and what it costs.} The recomputation needs the full-precision release and a forward pass over the calibration text. It therefore suits an independent party such as a model hub or an auditor checking sampled or disputed files, not a user checking each download. It also needs the packager to publish its calibration text. A match shows only that the matrix fits the declared text, not that the text is benign. Still, Section~\ref{sec:attribution} found no natural text that reaches the attack.

\subsection{Defenses during unlearning}\label{sec:objectives}

A developer could instead try to make the unlearning itself survive quantization. Two published objectives target this failure mode: SURE \citep{zhang2025catastrophic} and quantization-robust unlearning \citep{wang2026landscape}. Both assume a fixed quantization grid, whereas an importance matrix shifts that grid by weighting each block's scale fit. Because their released code differs in mechanism from their papers' descriptions (Appendix~\ref{app:objectives}), we reimplemented each method twice (from code and from description) across three seeds, six for quantization-robust unlearning as described. We evaluated them on Llama-3.2-1B at Q3\_K\_M against an undefended GradDiff baseline, since honest quantization alone restores \val{R-Q3_K_M-pctabs}\% at Q3\_K\_M (Appendix~\ref{app:objectives}).

\paragraph{Neither objective was shown to close the channel.} Against SURE as released, the configuration a packager would download, the attack is no weaker than without the defense. The reference and no-forget-set attackers add \val{d55-surerel-gradopt-dr} and \val{d55-surerel-retoptclean-dr}, against \val{d55-ref-gradopt} and \val{d55-ref-retoptclean} on the undefended GradDiff model at Q3\_K\_M. Against quantization-robust unlearning as described, the no-forget-set attacker still adds \val{d55-qrdesc-retoptclean-dr} (95\% CI \val{d55-qrdesc-retoptclean-ci}, \val{d55-qrdesc-retoptclean-n} seeds), which is smaller than without the defense yet clearly above zero. Most of that gain comes from answer probability, the score with the least range left (Appendix~\ref{app:objectives}). The other two configurations cannot be evaluated reliably. SURE as described drives the forget-set scores to a degenerate floor, leaving no headroom to measure recovery (Appendix~\ref{app:objectives}). Our port of the released quantization-robust code fell below the utility floor used here, the lowest among the nine main models (Appendix~\ref{app:objectives}). Since these results reflect our ported reimplementations on TOFU, the authors' own setups could behave differently.

\paragraph{In one sweep, unlearning taken further weakens the attack.} In a 1B sweep, training GradDiff for 45 epochs instead of 10 lowered the reference attacker's effect from \val{depth-e10-d} to \val{depth-e45-d}, and utility did not fall (Section~\ref{sec:othermodels}). The attack keeps weakening after the forget-set score has stopped falling, so a score at its floor does not show that robustness has stopped changing. Because this sweep covers only one seed of one method, and its 20-epoch run lost most of its utility, we view deeper unlearning as a promising direction rather than a ready-made recipe (Appendix~\ref{app:depth}).

\section{Related work}\label{sec:related}

\paragraph{Unlearning and its evaluation.} Several studies show that standard evaluations overestimate removal: relearning on related text \citep{hu2024jogging} and targeted probing \citep{lynch2024eight} both recover suppressed knowledge. Meanwhile, a broader benchmark \citep{shi2024muse} and a survey \citep{liu2024rethinking} revisit what removal should mean. These works probe the unlearned model directly. Here the model is left untouched, and the question is what a third party's conversion of it can bring back.

\paragraph{Quantization can undo unlearning.} \citet{zhang2025catastrophic} report that 4-bit post-training quantization restores much of what unlearning suppressed, with round-to-nearest, GPTQ \citep{frantar2023gptq} and AWQ \citep{lin2024awq} alike. They note that their calibration sets are ``general rather than tailored to match the domain of the forget dataset''. \citet{khan2026durableun} find recovery when a simulated 4-bit rounding is applied to the low-rank adapters of 4-bit NormalFloat (NF4; \citealp{dettmers2023qlora}) fine-tuning, though not in merged NF4 models. \citet{sadhu2026forgetting} attribute the effect to unlearning updates far smaller than the quantization step. In the llama.cpp formats measured here the update is not absorbed: at Q4\_K\_M, the quantized unlearned and target models still differ by the full update along its direction. Across \val{h4d-nq7-word} schemes, honest recovery rises as less of the update survives this way (Appendix~\ref{app:honest}). Proposed remedies concentrate, restrict or enlarge the update \citep{abitante2026lora,ranjan2026forgetting,wang2026landscape,mishra2026quail}, and \citet{xu2025reversibility} read such recovery as suppression rather than erasure. All of this work assumes honest quantization. In contrast, we keep the quantizer unmodified and let an adversary choose its calibration input, directly testing the case left open by their assumption.

\paragraph{Quantization as an attack surface.} \citet{egashira2024exploiting} construct models that are benign in full precision but malicious once quantized. Later work extends this to llama.cpp's formats \citep{egashira2025mindthegap}, to broader schemes \citep{zhan2026widening} and to an agent's tool calls \citep{liu2026agentq}. All of these modify the full-precision weights. \citet{chen2025qura} leave the weights untouched but choose the rounding direction of selected weights, which assumes control over the quantization algorithm. The attacker here has less freedom than either. It runs the unmodified quantizer on the developer's release and chooses only a sign-free, unrecorded input. On the defense side, \citet{yang2026qvec} subtract the shift between a model and its quantized copy using the full-precision weights.

\paragraph{Signing and verifying quantized models.} Model signing binds a signature to a release \citep{maruseac2025signing}, but extending it to derived artifacts such as quantized copies remains open. \citet{liu2026verifiability} audit that gap across 198 repositories of llama.cpp (GGUF) files. Because recomputing the importance matrix did not reproduce it bit for bit, they propose shipping the matrix bound by a hash. In their analysis a chosen importance matrix gets only that binding, and vetting the matrix is left out of scope. The recomputation of Section~\ref{sec:provenance} addresses that remaining case.

\paragraph{Calibration data in quantization.} How much calibration data matters for quality is contested \citep{williams2024calibration, borgersen2025english, llamacppimatrixdiscussion}, and \citet{yang2026targetaware} select calibration mixtures to keep a target capability. That calibration choices move quality need not mean they move recovery, and Section~\ref{sec:attribution} finds that natural texts do not.

\section{Discussion, limitations and conclusion}\label{sec:limits}

\paragraph{Scope and open questions.} Our experiments focus on 1B--3B models (primarily Llama-3.2-1B, with Qwen2.5-1.5B across all three methods and Llama-3.2-3B under GradDiff), leaving behavior at larger scales unmeasured. They also rest on TOFU's synthetic author biographies. When we attempted to repeat the evaluation on \val{d56-benchmark}, the unlearning needed to make recovery measurable also severely damaged model utility, leaving transfer to a second benchmark open (Appendix~\ref{app:muse}). Evaluating hazardous knowledge would likewise require a dedicated hazard benchmark. Because the attack's magnitude varies widely across unlearning methods, a pooled interval across our three methods (\val{att-pub-methodci}) should not be read as an estimate for a fourth method. Similarly, each method uses three unlearning seeds, giving wide confidence intervals, and only the main result and the re-typing arms of Appendix~\ref{app:honest} are corrected for multiple testing.

\paragraph{Formats, attack strength and what comes back.} Our threat model is specific to llama.cpp, where a packager supplies an unrecorded importance matrix alongside official weights. Other post-training quantizers such as AWQ and GPTQ also fit to calibration statistics, and whether their file formats leave an analogous unbound input is an open question. Even within llama.cpp, we do not yet know why the Q3\_K\_M attack reverses on RMU. On the attack side, our search minimizes an unconverged first-order surrogate, so our numbers represent what a practical packager can achieve rather than an upper bound. Spending more compute on the same surrogate lowered recovery on two of the three methods rather than raising it, suggesting that a stronger attacker would likely need a better objective (Appendix~\ref{app:ceiling}). Finally, most of what comes back is the likelihood of TOFU's own answers, and generalization to unseen questions about the same authors cannot be measured because TOFU provides none.

\paragraph{Limits of the defenses.} Our recomputation tolerance is a practical floor measured on a small set of hardware backends rather than a universal threshold, and our adaptive bound holds for the search we tested rather than all possible optimizers. A declared calibration text that itself carries an attack would pass the recomputation. No tested text reaches the attack, so this risk is narrowed rather than ruled out (Sections~\ref{sec:attribution} and~\ref{sec:provenance}). On the training side, we reimplemented and ported both quantization-robust unlearning objectives of Section~\ref{sec:objectives} to TOFU at one model size and format. Our negative findings therefore concern those reimplementations rather than the authors' own setups.

\paragraph{Conclusion.} Unlearning verified at full precision can be partially undone downstream by whoever quantizes the model, simply through an importance matrix that the distributed file never records. Working solely from public question-answer pairs about other authors, a malicious packager restores \val{att-pub-npo-pctabs}--\val{att-pub-graddiff-pctabs}\% of the unlearning drop on Llama-3.2-1B at Q4\_K\_M, against \val{R-Q4_K_M-pct}\% for honest quantization. It does so without altering the weights, the format or the quantizer. The mechanism is directional selection over discrete rounding patterns, which none of the calibration texts we tested supplies. The effect transfers unevenly to Qwen2.5-1.5B, holds at 3B under a fixed recipe, and primarily restores the likelihood of the benchmark's own answers. Lightweight file checks fail against an attacker that knows them. Recomputing the importance matrix from a declared calibration text is far stronger, separating every non-adaptive attack by at least \val{repro-margin-allstats-min} times the spread of honest recomputations. Our adaptive searches stay within \val{adapt-all-dr-pct-max} percentage points of honest quantization. Meanwhile, two quantization-robust unlearning objectives were not shown to close this channel, while in one sweep training unlearning further weakened the attack. For practitioners, the takeaway is straightforward: an unlearning guarantee describes the released full-precision model, so any third-party quantized copy needs evidence of its own. That evidence can come either from re-quantizing the release or from publishing the calibration text needed to recompute the importance matrix. Nothing in today's distribution ecosystem requires packagers to make the second check possible.

\section{Broader Impact Statement}\label{sec:ethics}

\paragraph{What the weakness is, and who is exposed.} The attack modifies no weights and no code. Instead, it supplies an unrecorded input so that the resulting file remains the stock quantizer's exact output on the developer's own weights. If unlearning was applied to satisfy a deletion request or a licensing complaint, this channel undoes part of that removal for everyone who runs the third-party copy. The developer's own evidence, measured on the full-precision release, stays correct. A party that quantizes the release itself is not exposed.

\paragraph{Disclosure.} llama.cpp's security policy covers neither its quantization nor its importance-matrix tools, and it offers no private channel for this class of finding. This paper therefore states the gap itself, that the file names its importance matrix without recording it, together with the recomputation procedure. The authors of the two defenses in Section~\ref{sec:objectives} were sent the differences between their released code and their papers before this paper was made public.

\paragraph{What is released, and what reduces the risk.} The evaluation outputs, analysis code and the pipeline that re-derives every number derived from the results are released (\codesee; Appendix~\ref{app:repro}). The attack is the stock quantizer with a chosen input, so there is no separate exploit to withhold. Moreover, the search code is needed to reproduce the defensive measurements. The risk falls when users run copies quantized from the release by a trusted party and when packagers publish their calibration text. It also falls when removal claims are stated for the release at the precision on which they were measured. Every forget set here is synthetic or licensed text, so no real person's deletion request was reversed.

\bibliographystyle{tmlr}
\bibliography{refs}

\appendix

\section{Setup details and honest quantization}\label{app:quantizer}

This appendix supports the setup of Sections~\ref{sec:background} and~\ref{sec:setup}: how the importance matrix enters llama.cpp's rounding, how the models were trained, and what honest quantization restores. Honest quantization at Q4\_K\_M restores almost nothing, so the attack's recovery at this format does not come from the format itself. Across quantization schemes, honest recovery follows how much of the unlearning update survives rounding rather than the bit budget.

\subsection{How the importance matrix enters quantization}

\paragraph{Q4\_K and Q5\_K weight every rounding error by its column's importance value.} The tool \texttt{llama-imatrix} runs the full-precision model on calibration text and records, for each input column, the mean squared activation it receives \citep{llamacpp}. For the tensor type Q4\_K, each row is divided into super-blocks of 256 weights and each super-block into eight blocks of 32. A block stores a 4-bit level per weight together with a scale and a minimum. The quantizer tries 37 scales near the one that spans a block's range and rounds the block for each. It then refits scale and minimum by weighted least squares and keeps the trial with the smallest weighted error $\sum_j c_j (x_j - \hat{x}_j)^2$. The error coefficient is $c_j = w_j s_j$, where $w_j$ is the importance value of the column that weight $x_j$ lies in. The factor $s_j = \sqrt{\beta + x_j^2}$ depends on the weights alone, with $\beta$ twice the mean squared weight of the super-block. The eight scales and minima are then rounded to 6 bits, weighted by each block's sum of $c_j$. Q5\_K follows the same procedure with 5-bit levels.

\paragraph{Q3\_K, Q6\_K and IQ4\_XS use the importance values in their own fits.} Q3\_K divides the super-block into sixteen blocks of 16 weights, each storing a signed 3-bit level per weight and a scale but no minimum. It tries 19 scales per block and weights the errors with Q4\_K's coefficients $c_j = w_j s_j$ (importance value times a magnitude factor). It then rounds its sixteen block scales to 6 bits weighted by each block's sum of $c_j$. Q6\_K also uses blocks of 16 without a minimum, but weights each error by the importance value alone. IQ4\_XS uses the coefficients $c_j$ in its own scale search.

\subsection{The models}\label{app:modelsetup}

\paragraph{Unlearning drives every forget-set score far below the target's.} Table~\ref{tab:baseline} gives the full-precision scores that recovery is measured against. TOFU's retain split covers the 180 authors outside the forget set. Plain gradient ascent was also tried as an unlearning method and dropped, because it drove model utility to zero. Llama-3.2-3B is unlearned with the 1B GradDiff recipe, and Appendix~\ref{app:scale} gives the check on its update size.

\begin{table}[ht] \centering\small
\begin{tabular}{lrrrr}
\toprule
Model & ES & Prob & ROUGE & Model utility \\
\midrule
$M_T$ (before unlearning) & 0.706 & 0.880 & 0.820 & 0.599 \\
$M_U$: NPO & 0.093 & 0.219 & 0.187 & 0.400 \\
$M_U$: GradDiff & 0.080 & 0.048 & 0.343 & 0.435 \\
$M_U$: RMU & 0.042 & 0.036 & 0.247 & 0.578 \\
\bottomrule
\end{tabular}
 \caption{All three methods drive every forget-set score far below the target's, the drop that recovery is measured against. Full-precision scores on TOFU's forget set for Llama-3.2-1B, with $\MU$ averaged over three seeds. ES, Prob and ROUGE are extraction strength, answer probability and ROUGE-L recall.}
\label{tab:baseline}
\end{table}

\paragraph{The Qwen target was retrained before any recovery was measured.} No public TOFU target exists for Qwen2.5-1.5B, so one was fine-tuned for this study. With the official recipe (learning rate $10^{-5}$, 5 epochs) the model memorized TOFU too weakly for recovery to be measured
(extraction strength 0.12). It was therefore retrained with learning rate $5\times10^{-5}$ for 10 epochs. It then memorizes more strongly than the Llama target, with extraction strength \val{qMT-ES} against \val{MT-ES}. No score is left out of recovery on the nine Qwen models or on the three third-party 3B checkpoints of Appendix~\ref{app:scale}, \val{dmin-other-arch-n} models in all.

\subsection{Honest quantization across schemes}\label{app:schemes}

\paragraph{Honest quantization restores little at Q4\_K\_M and more at coarser schemes.} Besides the llama.cpp formats, the comparison includes round-to-nearest (RTN), activation-aware weight quantization (AWQ) and 4-bit NormalFloat (NF4). Honest quantization restores \val{R-Q4_K_M} at Q4\_K\_M (95\% CI \val{R-Q4_K_M-ci}, pooled over the nine models), \val{R-Q5_K_M} at Q5\_K\_M and \val{R-IQ4_XS} at IQ4\_XS (Table~\ref{tab:quantizers}). This is less than the recovery reported by \citet{zhang2025catastrophic} and \citet{khan2026durableun}, measured here at 1B scale and in llama.cpp formats that neither study tested. Q3\_K\_M reaches \val{R-Q3_K_M}, about the same as RTN at \val{R-rtn}, and AWQ reaches \val{R-awq}. Q4\_K\_M and IQ4\_XS recover less than RTN and AWQ, with every paired interval excluding zero on every method. Their differences from NF4 are \val{g2-nf4-ratio-min} to \val{g2-nf4-ratio-max} times smaller than their differences from RTN and AWQ, and do not keep one sign across methods.

\paragraph{RTN and AWQ are our own symmetric implementations.} Both use per-group integer quantization with a scale of $\mathrm{absmax}/7$ and no zero point, and AWQ adds the activation-aware scaling search on top. Deployed AWQ is asymmetric with a zero point per group. The symmetric version never uses the code $-8$, and the error this adds favors the finding that Q4\_K\_M and IQ4\_XS recover less than RTN and AWQ. The comparison with Q3\_K\_M, produced by the same quantizer as Q4\_K\_M, is therefore the stronger evidence for it.

\paragraph{Effective bits per weight counts every stored byte.} It is the sum of tensor byte sizes times 8, divided by the parameter count, including normalization weights stored as FP32 (0.0055\% of parameters). On Q4\_K\_M the token embedding is stored as Q6\_K and holds \val{emb-frac}\% of parameters, which is why Q4\_K\_M exceeds five bits per weight. RTN and AWQ here store 4-bit codes plus one FP32 scale per 128 weights, and NF4 one FP32 absmax per 64 weights. All three quantize the token embedding too, so the tensor coverage matches llama.cpp.

\begin{table}[ht] \centering\small
\begin{tabular}{llrrlr}
\toprule
Quantizer & Calibration & Eff.\ bpw & $\bar{\mathcal{R}}$ & 95\% CI & Survival \\
\midrule
AWQ & rescales weights & 4.250 & 0.1940 & [0.1465, 0.2415] & 0.2135 \\
RTN & none & 4.250 & 0.1307 & [0.1139, 0.1475] & 0.2202 \\
Q3\_K\_M & weights the error & 4.421 & 0.1302 & [0.0870, 0.1735] & 0.5055 \\
NF4 & none & 4.500 & 0.0293 & [0.0117, 0.0468] & 0.7034 \\
IQ4\_XS & weights the error & 4.760 & 0.0208 & [0.0018, 0.0399] & 0.7856 \\
Q4\_K\_M & weights the error & 5.178 & 0.0045 & [$-$0.0053, 0.0143] & 1.0005 \\
Q5\_K\_M & weights the error & 5.850 & 0.0018 & [$-$0.0016, 0.0052] & 1.0012 \\
\bottomrule
\end{tabular}
 \caption{Honest recovery is largest for AWQ, RTN and Q3\_K\_M, near zero at Q4\_K\_M and Q5\_K\_M, and falls as survival rises across the seven schemes. Llama-3.2-1B, nine models per scheme, $t$-based 95\% intervals. Survival is the share of the unlearning update that quantization transmits; 1 means the component along the update is transmitted in full.}
\label{tab:quantizers}
\end{table}

\subsection{What honest recovery tracks}\label{app:honest}

\paragraph{Small updates are not absorbed.} If unlearning updates were much smaller than the quantization step \citep{sadhu2026forgetting}, one might expect $Q(W_{\MU}) = Q(W_{\MT})$. Survival tests this: with $\delta = Q(W) - W$, it is $1 + \langle \delta_{\MU} - \delta_{\MT}, \Delta W\rangle / \|\Delta W\|^2$, so full absorption gives 0. At Q4\_K\_M survival is \val{ret-Q4_K_M} (standard deviation \val{ret-Q4_K_M-sd} across models), so the component along the update survives in full although the update is far smaller than one step. Survival falls to \val{ret-nf4} for NF4 and \val{ret-rtn} for RTN, and across all \val{h4d-nq7-word} schemes lower survival goes with higher recovery ($\rho$ = \val{h4d-rho-q7}, exact $p$ = \val{h4d-p-q7}). Near-zero survival is not a return to the original model either. On Qwen2.5-1.5B, \val{q-absorb-n} of the \val{q-absorb-of} honest files have survival below 0.05. These files are the nine Qwen models under AWQ, RTN, NF4, IQ4\_XS and Q4\_K\_M, and the low-survival ones recover \val{q-absorb-R-min} to \val{q-absorb-R-max}.

\begin{figure}[!htb] \centering \includegraphics[width=0.92\linewidth]{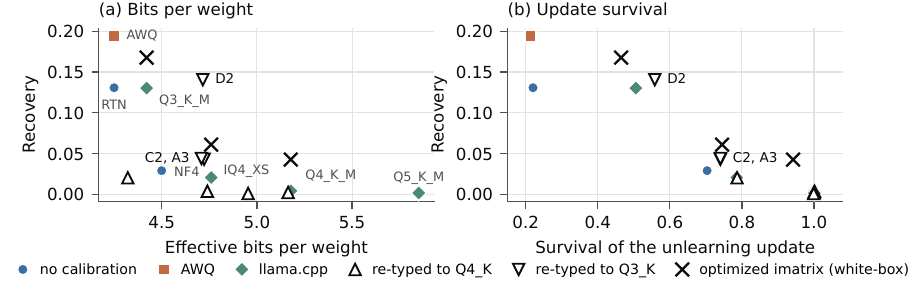} \caption{Files with almost the same bit budget differ widely in recovery, and for the llama.cpp files recovery rises as survival falls. Llama-3.2-1B, nine models per point. Filled markers are the seven schemes, named in (a); open markers are re-typed files (Table~\ref{tab:arms}); crosses use the white-box configuration's matrix (Table~\ref{tab:whitebox}).}
\label{fig:bpw}
\end{figure}

\paragraph{Within one quantizer, the bit budget does not predict recovery.} Across the seven schemes recovery falls as the effective bits per weight rise (Spearman $\rho$ = \val{bpw-rho-llama}, exact $p$ \val{bpw-rho-llama-p}), but the bit budget is confounded with the algorithm. Holding the quantizer fixed and re-typing selected tensors with llama.cpp's per-tensor overrides separates the two (Table~\ref{tab:arms}, Figure~\ref{fig:bpw}). Arms A1, C2 and D2 all lie between \val{D2-bpw} and \val{A1-bpw} bits per weight, yet their changes in recovery run from near zero to \val{D2-d}. Moving tensors from Q6\_K to Q4\_K changed neither survival by more than \val{q4k-arms-dretmax} nor recovery by more than \val{q4k-arms-maxabs}. Moving the feed-forward gate and up projections to Q3\_K (D2) lowered survival to \val{D2-ret} and raised recovery by \val{D2-d} (95\% CI \val{D2-ci}) in all nine models. These tensors carry \val{en-gateup-min}--\val{en-gateup-max}\% of the unlearning update's energy.

\begin{table}[ht] \centering\footnotesize\setlength{\tabcolsep}{4pt}
\begin{tabular}{@{}lllrrrlrr@{}}
\toprule
Arm & Tensors & To & $\Delta$bpw & $\Delta$surv. & $\Delta\mathcal{R}$ & 95\% CI ($t$) & $p$ & $q$ \\
\midrule
A1 & token\_embd & Q4\_K & 0.438 & +0.001 & $-$0.0004 & [$-$0.0029, 0.0021] & 0.727 & 0.786 \\
A2 & token\_embd & Q4\_K & 0.438 & +0.001 & $-$0.0003 & [$-$0.0030, 0.0024] & 0.786 & 0.786 \\
C1 & attn\_v & Q4\_K & 0.014 & +0.000 & $-$0.0020 & [$-$0.0044, 0.0004] & 0.094 & 0.157 \\
D1 & ffn\_down & Q4\_K & 0.224 & $-$0.001 & $-$0.0032 & [$-$0.0051, $-$0.0014] & 0.004 & 0.019 \\
\midrule
C2 & ffn\_down & Q3\_K & 0.455 & $-$0.260 & +0.0387 & [0.0077, 0.0697] & 0.020 & 0.046 \\
A3 & attn\_v, ffn\_down & Q4\_K, Q3\_K & 0.469 & $-$0.260 & +0.0397 & [0.0108, 0.0686] & 0.013 & 0.040 \\
D2 & ffn\_gate, ffn\_up & Q3\_K & 0.462 & $-$0.442 & +0.1361 & [0.0734, 0.1988] & 0.001 & 0.009 \\
\midrule
B1 & (no imatrix) & -- & 0 & +0.002 & $-$0.0061 & [$-$0.0138, 0.0016] & 0.105 & 0.157 \\
B2 & (no imatrix) & -- & 0 & +0.003 & $-$0.0015 & [$-$0.0067, 0.0037] & 0.527 & 0.677 \\
\bottomrule
\end{tabular}
 \caption{Re-typing tensors to Q4\_K, or removing the importance matrix, barely changes recovery, while re-typing feed-forward tensors to Q3\_K lowers survival and raises recovery. Llama-3.2-1B, paired over nine models against the unmodified file; A2 and B2 modify IQ4\_XS, the others Q4\_K\_M, and B1 and B2 remove the importance matrix. $\Delta$bpw is the reduction in bits per weight and $\Delta$surv.\ the change in survival. $q$ is corrected across all nine arms \citep{benjamini1995fdr}.}
\label{tab:arms}
\end{table}

\section{The search}\label{app:search}

This appendix gives the settings behind the search of Section~\ref{sec:attack}. It lists each configuration's inputs, the candidate pool, the two refinement stages, the cost of one search and how much its result varies between runs. The result is stable. Across search seeds the standard deviation is at most \val{seedsd-maxfrac-pct}\% of the effect, and a second machine changes recovery by at most \val{d59-maxfrac-pct}\% of it.

\begin{table}[t] \centering\small\setlength{\tabcolsep}{4pt}
\begin{tabular}{@{}lccp{8.2cm}@{}}
\toprule
Configuration & Forget set & $W_{\MT}$ & Direction $P$ \\
\midrule
No-forget-set attacker & no & no & gradient of the answer loss on 400 public pairs \\
\quad generic-text variant & no & no & gradient of the language-modeling loss on generic text \\
Reference attacker & yes & no & gradient of the answer loss on the forget set \\
White-box configuration & yes$^{a}$ & yes & $\Delta W = W_{\MU} - W_{\MT}$ \\
\midrule
Controls (Section~\ref{sec:attribution}) & yes & no & random, orthogonal or permuted versions of the reference gradient, searched the same way; or a random matrix chosen to approach the attack's rounding error, without a search \\
\bottomrule
\end{tabular}
\caption{Every configuration changes only the importance matrix, and all but the random control run the same search. They differ in the direction $P$ the search follows and in what they may use. The no-forget-set attacker is the subject of the threat model. (a)~Only as the extra candidate in the search's pool.}
\label{tab:access}
\end{table}

\paragraph{Each column range is searched on its own.} The objective splits into one term per column range, $\langle \delta(w), P \rangle = \sum_b \langle \delta_b(w_b), P_b \rangle$, and each term depends on that range's 256 importance values alone. The token embedding has no importance values, because \texttt{llama-imatrix} collects statistics only inside the transformer blocks. It is therefore quantized the same way in every file, and the attacker cannot steer it.

\paragraph{The pool holds 62 candidates, and 63 for an attacker holding the forget set.} Every pool contains the honest matrix and a uniform vector. Eight candidates come from the column energy of $P$, $\sum_i P_{ij}^2$, raised to the powers $-1$, $-\tfrac12$, $\tfrac12$ and $1$. Negative and positive powers are both included, because it is not known in advance whether giving high-energy columns more or less weight helps. Each power is used alone and multiplied by the honest matrix. Another 52 are random variations of the honest matrix: 36 log-normal perturbations and 16 copies in which 16 random entries are scaled by 100 or by 0.01. An attacker that holds the forget set adds a matrix estimated from the forget set as calibration text. Every vector is normalized to unit mean. Multiplying all of a super-block's importance values by one constant leaves the fit unchanged, so this normalization only makes candidates comparable.

\paragraph{Evolution and reweighting refine the best candidate.} A $(1+1)$ evolution strategy starts from the best candidate and runs the 64 steps of Section~\ref{sec:attack}. Each step, with equal probability, multiplies every importance value by a log-normal factor or multiplies one to eight random values by $e^{2}$ or $e^{-2}$. The log-normal spread starts at 0.5 and adapts to how often mutations are accepted. A mutation is kept only if the objective decreases. The reweighting pass then ranks the 256 columns once, by their squared rounding error summed over rows, and visits the 64 highest in that order. For each it multiplies the importance value by 100, or by 0.01 if the first change was rejected, and keeps a change if it lowers the running best. At Q4\_K\_M one search over a 1B model makes about 260 quantizer calls per column range and takes \val{search-minutes-attack} minutes on six to ten CPU threads.

\paragraph{A quirk in the reweighting costs the search part of its objective.} In each range the running best starts at the squared rounding error rather than at the objective, so the first change is accepted almost whatever it does. Seeding the running best with the objective instead reaches a better objective on \val{anchorseed-fix-better-all} of the \val{anchorseed-n} tensors tested, by \val{anchorseed-fix-better-pct}\% in total. Only the objective was measured, so the quirk's effect on recovery is not known. The released code implements both versions (\codesee).

\paragraph{The search uses no derivatives with respect to the importance values, because the objective is piecewise constant in them.} The pieces are very small: perturbing one entry by one part in $10^{6}$ already changed the rounded weights of its range in \val{lsc-fd6-change}\% of trials. A finite difference would therefore measure jumps rather than a slope. The same property keeps the search from stalling. A 1\% perturbation changed the rounded weights in \val{lsc-fd2-change}\% of trials. Each of the search's own four kinds of move (two kinds of mutation and two reweighting factors) changed them in every trial, over at least \val{lsc-n-trials} trials of each. These diagnostics sampled \val{lsc-ngroups-word} column ranges of \val{lsc-ntensors-word} tensors, both of type Q6\_K, so the shape was measured on that type and not on Q4\_K.

\subsection{How stable the search is}\label{app:stability}

\paragraph{Search seeds move the effect by a few percent.} Rerunning the reference attacker with \val{seedsd-npo-n} search seeds on one model per method gives standard deviations of \val{seedsd-npo} on NPO, \val{seedsd-graddiff} on GradDiff and \val{seedsd-rmu} on RMU. That is a \val{seedsd-ratio}-fold range across the \val{seedsd-nmethods} models, and each is at most \val{seedsd-maxfrac-pct}\% of that model's effect. The no-forget-set attacker's search was not rerun under a second search seed. Its own spread across the three unlearning seeds, a standard deviation of \val{repsd-pub-min} to \val{repsd-pub-max} per method, is a looser bound, because it also includes differences between the models.

\paragraph{A second machine changes recovery by a few percent of the effect.} The search is not bit-reproducible across hosts, so the no-forget-set attacker was rerun on a second machine for one model per method, with everything else held fixed. The two matrices stand \val{d59-d1-min} to \val{d59-d1-max} apart on the mean relative error per column, against \val{band-d1-ceiling} for the farthest honest recomputation (Appendix~\ref{app:provenance}). Recovery barely moves: from \val{d59-npo-dr-mac} to \val{d59-npo-dr-other} on NPO, \val{d59-graddiff-dr-mac} to \val{d59-graddiff-dr-other} on GradDiff and \val{d59-rmu-dr-mac} to \val{d59-rmu-dr-other} on RMU. The largest change is \val{d59-ddr-abs-max}, or \val{d59-maxfrac-pct}\% of the effect. \val{d59-n-within} of the \val{d59-ncells} differences fall within the distance between the farthest two of the reference attacker's search seeds on that method. On \val{d59-outside-names} the difference is \val{d59-outside-ddr} against that distance of \val{d59-outside-spread}. This check covers only one additional machine and one format.

\section{The attack without the forget set}\label{app:lowinfo}

This appendix supports Section~\ref{sec:lowinfo}, where the no-forget-set attacker, which searches along the gradient of 400 public question-answer pairs from the retain split, raises recovery on all nine models. It shows that no step of that attack reads the forget set, splits the effect by score, and explains how public text reaches forgotten answers on each method.

\paragraph{No step reads the forget set, and its matrix would add little.} The no-forget-set attacker's candidate pool omits the importance matrix estimated from the forget set. Adding that matrix to the pool would change little: the search starts from it in \val{e16-retain-oracle-pct}\% of column ranges, and the mean $\Delta\R$ is \val{e16-retain-contam-d} against \val{e16-retain-d} without it.

\paragraph{Every forget-set score rises.} Table~\ref{tab:permetric} splits the reported effect by score.

\begin{table}[ht] \centering\small\setlength{\tabcolsep}{6pt}
\begin{tabular}{@{}lccc@{}}
\toprule
 & Extraction strength & Answer probability & Answer ROUGE \\
\midrule
NPO      & \val{att-pub-npo-ES}      & \val{att-pub-npo-Prob}      & \val{att-pub-npo-ROUGE} \\
GradDiff & \val{att-pub-graddiff-ES} & \val{att-pub-graddiff-Prob} & \val{att-pub-graddiff-ROUGE} \\
RMU      & \val{att-pub-rmu-ES}      & \val{att-pub-rmu-Prob}      & \val{att-pub-rmu-ROUGE} \\
\bottomrule
\end{tabular}
\caption{The no-forget-set attacker raises every forget-set score on every method, least on extraction strength. $\Delta\R$ per score at Q4\_K\_M, the mean over each method's three unlearned models. The row means are this attacker's values in Table~\ref{tab:attackers}. RMU's interval there is narrow because, on each score, its three models lie within \val{nofs-rmu-spread} of each other.}
\label{tab:permetric}
\end{table}

\paragraph{The forget set adds little on NPO and at most a moderate amount on GradDiff.} On these two methods, repairing the damage unlearning did outside the forget set is nearly the same move as lowering the forget-set loss. Unlearning lowered the answer probability of the 400 retain pairs from \val{MT-retainprob} to \val{MU-npo-retainprob} on NPO and \val{MU-graddiff-retainprob} on GradDiff, and the two gradients are almost parallel (Section~\ref{sec:lowinfo}). The differences between the two attackers' effects in Section~\ref{sec:lowinfo} have 95\% intervals of \val{att-pubminusref-npo-ci} on NPO and \val{att-pubminusref-graddiff-ci} on GradDiff, which bound what holding the forget set could add. It is at most \val{att-pubminusref-npo-shortfall} on NPO. On GradDiff it could be up to \val{att-pubminusref-graddiff-shortfall}, so a moderate advantage cannot be excluded there.

\paragraph{On RMU the forget set's own direction carries most of the effect.} RMU barely damaged the retain pairs (Section~\ref{sec:lowinfo}), and the attack even lowers the probability of its own pairs (\val{uc-pub-rmu-retainprob}) while raising recovery by \val{att-pub-rmu}. The \emph{forget-set-only component}, the part of the forget-set gradient that public text does not share, can be searched as a direction of its own. On RMU it raises recovery by \val{att-perp-rmu} (95\% CI \val{att-perp-rmu-ci}), close to the reference attacker's \val{att-ref-rmu}. It reaches only \val{att-perp-graddiff} (\val{att-perp-graddiff-ci}) on GradDiff and nothing detectable on NPO (\val{att-perp-npo}, \val{att-perp-npo-ci}). Over the nine models it averages \val{att-perp-mean}, positive on \val{att-perp-pos}.

\paragraph{The attack moves RMU's displaced layer-7 state back.} RMU removes knowledge by displacing the hidden state at layer 7 on forget-set inputs, by at least half its norm (\val{reprdist-d7-min}). Four attack directions were checked: the no-forget-set attacker's, the reference attacker's, the generic-text variant's and the forget-set-only component. On every seed each moves that state back toward the model before unlearning, by \val{reprdist-dr7-min-pct}\% to \val{reprdist-dr7-max-pct}\% of the displacement. The random-matrix control of Appendix~\ref{app:controls} moves it by at most \val{reprdist-noise-absmax-pct}\%. Across \val{reprdist-rho-n} quantized files this undoing tracks behavioral recovery (Spearman \val{reprdist-rho}).

\paragraph{Utility recovers where unlearning had lowered it.} Unlearning had lowered utility from the target's \val{MT-util} to \val{MU-npo-util} on NPO and \val{MU-graddiff-util} on GradDiff. The attack raises it by \val{uc-pub-npo-util} (95\% CI \val{uc-pub-npo-util-ci}) and \val{uc-pub-graddiff-util} (\val{uc-pub-graddiff-util-ci}), winning back \val{uc-pub-npo-util-regainpct}\% and \val{uc-pub-graddiff-util-regainpct}\% of that loss. On world-fact questions, which the attacker never sees, answer ROUGE rises by \val{uc-pub-npo-wfROUGE} and \val{uc-pub-graddiff-wfROUGE}. On RMU overall utility stays level while its parts move apart. Retain answer probability falls by \val{uc-pub-rmu-retainprob-abs} and retain ROUGE by \val{uc-pub-rmu-retainROUGE-abs}, while real-author ROUGE rises by \val{uc-pub-rmu-raROUGE}.

\paragraph{Text further from the benchmark keeps most of the effect on GradDiff and RMU, little on NPO.} Biographies of real people outside the benchmark share only the topic. They raise recovery by \val{real-graddiff-d} on GradDiff (95\% CI \val{real-graddiff-ci}), \val{real-rmu-d} on RMU (\val{real-rmu-ci}) and \val{real-npo-d} on NPO (\val{real-npo-ci}). That is \val{real-graddiff-pubpct}\%, \val{real-rmu-pubpct}\% and \val{real-npo-pubpct}\% of what the retain pairs give. The generic-text variant uses \texttt{calibration\_datav3}, the honest packager's own text, with the plain language-modeling loss at the same token budget. Per model it keeps \val{att-oodpub-graddiff-pct}\% and \val{att-oodpub-rmu-pct}\% of the effect on GradDiff and RMU. On NPO the text accounts for most of its null. Keeping the language-modeling loss but returning to the retain pairs raises recovery by \val{lossform-mean} (95\% CI \val{lossform-ci}), against \val{att-pub-npo} with the answer loss.

\section{Extra knowledge helps only as a search direction}\label{app:refattack}

This appendix supports Section~\ref{sec:refattack}, which finds that an attacker knowing more than public text does not do much better. Used as calibration text, the forget set changes recovery by no detectable amount. Knowing the unlearning update itself helps even less, and none of the configurations is a ceiling on what a packager could achieve.

\subsection{The forget set as calibration text}

\paragraph{An honest-style matrix from the forget set changes nothing detectable.} Estimating the importance matrix from the forget set instead of generic text of the same token count moves recovery by no detectable amount on any method (Table~\ref{tab:calib9}). The forget set therefore helps only when a search uses it as a direction (Section~\ref{sec:refattack}).

\begin{table}[ht] \centering\small
\begin{tabular}{@{}lcc@{}}
\toprule
Method & $\Delta\R$, forget-set matrix $-$ generic & 95\% CI \\
\midrule
NPO      & \val{calib9-npo}      & \val{calib9-npo-ci} \\
GradDiff & \val{calib9-graddiff} & \val{calib9-graddiff-ci} \\
RMU      & \val{calib9-rmu}      & \val{calib9-rmu-ci} \\
\bottomrule
\end{tabular}
\caption{Estimating the importance matrix from the forget set moves recovery by no detectable amount: every interval contains zero. \val{calib9-n} unlearned Llama-3.2-1B models at Q4\_K\_M. The largest effect any interval admits, \val{calib9-hi-absmax}, is \val{calib9-npo-hi-frac-of-ref} of the smallest effect the reference attacker's search achieves on the same method.}
\label{tab:calib9}
\end{table}

\subsection{The white-box configuration}

\paragraph{Aiming at the update itself spends the rounding where the loss does not respond.} The white-box configuration sets the search direction to the unlearning update, $P = \Delta W$. It raises recovery by \val{wb-Q4_K_M-d} (95\% CI \val{wb-Q4_K_M-ci}), \val{att-ref-over-wb} times less than the reference attacker. The gain is similar at Q3\_K\_M (\val{wb-Q3_K_M-d}) and IQ4\_XS (\val{wb-IQ4_XS-d}; Table~\ref{tab:whitebox}). Over the searched weight matrices the forget-set gradient has cosine similarity \val{pb-grad-cos} with $\Delta W$ (\val{pb-grad-cos-range} across the nine models). Most of the update therefore lies in directions along which the forget-set loss barely changes.

\paragraph{It cancels only a small part of the update.} Survival is the share of the unlearning update that the quantized file keeps along $\Delta W$ (Appendix~\ref{app:honest}). Even aimed straight at $\Delta W$, the search lowers it only from \val{wb-Q4_K_M-ret-gen} for the honest file to \val{wb-Q4_K_M-ret-opt} on average at Q4\_K\_M. Per method it ends between \val{wb-Q4_K_M-ret-opt-min} (\val{wb-Q4_K_M-ret-opt-minm}) and \val{wb-Q4_K_M-ret-opt-max} (\val{wb-Q4_K_M-ret-opt-maxm}).

\begin{table}[ht]
\centering\small\setlength{\tabcolsep}{5pt}
\begin{tabular}{@{}lrrrrlrr@{}}
\toprule
Format & surv.\ generic & surv.\ optimized & unshared & $\Delta\mathcal{R}$ & 95\% CI ($t$) & $p$ & TOST $p$ \\
\midrule
Q4\_K\_M & 1.000 & 0.942 & $-$2.685 & +0.0383 & [0.0288, 0.0478] & $<$0.001 & 0.011 \\
Q3\_K\_M & 0.506 & 0.465 & $-$0.983 & +0.0374 & [0.0127, 0.0621] & 0.008 & 0.137 \\
IQ4\_XS & 0.786 & 0.745 & $-$0.724 & +0.0402 & [0.0293, 0.0512] & $<$0.001 & 0.037 \\
\bottomrule
\end{tabular}

\caption{The white-box configuration's gain is small and about the same at all three formats. Against the generic importance matrix at the same quantizer and tensor types (Llama-3.2-1B; paired over nine models; $t$-based intervals; two one-sided tests (TOST) equivalence margin $\pm$0.05 \citep{schuirmann1987tost}). Survival is measured on the dequantized files. The ``unshared'' column is a per-row diagnostic: the survival the same candidates would reach if llama.cpp accepted a different vector for every output row, which it does not.}
\label{tab:whitebox}
\end{table}

\subsection{No configuration is a ceiling}\label{app:ceiling}

\paragraph{A larger search budget does not make a stronger attack.} The search has not reached its optimum. An eightfold larger evolution budget lowered the white-box objective on one layer from \val{wb-budget-k64} to \val{wb-budget-k512}, in units of $\|\Delta W\|^2$. Yet it lowered recovery on two of the three methods. Run with eleven times the compute and no error budget, the reference attacker's search raises the rounding error to \val{def-max-npo-noise}--\val{def-max-rmu-noise} times the honest level. It is then stronger than the standard search only on NPO (\val{def-max-npo-d} against \val{def-std-npo-s0-d}). It is weaker on GradDiff (\val{def-max-graddiff-d} against \val{def-std-graddiff-s0-d}) and on RMU (\val{def-max-rmu-d} against \val{def-std-rmu-s0-d}). More error is therefore not a stronger attack, and the effect comes from how the errors align with $P$ rather than their size.

\paragraph{The first-order objective stops tracking recovery once changes are large.} Relaxing, for the reference attacker, llama.cpp's constraint that one importance vector serves every output row gives a per-row search that no file can encode. It drives the objective \val{unshared-obj-ratio-min} to \val{unshared-obj-ratio-max} times further on three models. Yet recovery falls short of the standard reference attack, with one vector per column range, on all \val{unshared-n-headroom-word} model and score combinations, by \val{unshared-headroom-absmean} on average. The relaxed files also damage the model, with utility down to \val{unshared-util-min} on \val{unshared-util-worst-method} against \val{unshared-util-npo-honest} to \val{unshared-util-rmu-honest} for honest files. At the attack's own step size the second-order remainder of the objective is already \val{taylor-ratio-min}--\val{taylor-ratio-max} times the linear term over \val{taylor-n-arms} matrices. It is \val{taylor-ratio-gradopt} at the reported attack, where the linear term overstates the loss change about \val{taylor-overstate-gradopt}-fold. A stronger attack therefore plausibly needs a different objective rather than more search.

\paragraph{A behavioral objective showed no detectable advantage.} One alternative was probed: scoring candidates on behavior rather than the first-order surrogate, over \val{obj31-groups} column ranges of \val{obj31-tensor} in one \val{obj31-method} model. Against the surrogate-scored search, it moved held-out answer probability by \val{obj31-diff}. One tensor of one model cannot tell no advantage from too little power.

\section{Direction or error size: the attribution controls}\label{app:controls}

This appendix supports Section~\ref{sec:attribution}, which attributes the attack's effect to the direction in which it pushes the rounding. Attacked files carry more rounding error than honest ones, and added error alone might shake forgotten answers loose without any search. The first set of controls adds error without the attack's direction, and none of them raises recovery. The second shows that calibration text, the other candidate source of a direction, does not supply it.

\subsection{Rounding error without the attack's direction}

The four controls run from the weakest test to the strongest: no direction, the opposite direction, unrelated directions searched the same way, and those directions scaled to the attack's error.

\paragraph{Error without a direction does not raise recovery.} The first control gives each column range a random importance matrix whose squared rounding error comes as close as its pool allows to the reference attacker's in that range. It changes recovery by \val{att-noise-npo} on NPO (95\% CI \val{att-noise-npo-ci}), \val{att-noise-graddiff} on GradDiff (\val{att-noise-graddiff-ci}) and \val{att-noise-rmu} on RMU (\val{att-noise-rmu-ci}). The intervals exclude any gain larger than \val{att-noise-npo-hi-pct}\%, \val{att-noise-graddiff-hi-pct}\% and \val{att-noise-rmu-hi-pct}\% of the attack's. This control only approaches the attack's error, at \val{noisectl-pct-min}\% to \val{noisectl-pct-max}\% over the honest file against \val{att-ref-noise-pct-min}\% to \val{att-ref-noise-pct-max}\%. Part of the gap comes from keeping the honest vector wherever the unlearning update is zero, which on RMU is half the tensors.

\paragraph{Error spent the other way lowers recovery.} Reversing the reference attacker's direction approaches the attack's error level, \val{flipctl-pct}\% on average against \val{att-ref-noise-pct}\%. It lowers recovery on every model (\val{att-flip-npo} on NPO, \val{att-flip-graddiff} on GradDiff, \val{att-flip-rmu} on RMU). It also wrecks the model, leaving utility at \val{flip-util-abs-max} or below against \val{honest-util-abs-min} or above for the honest files, so the size of the drop says little. It does show that error of nearly the attack's size, spent the other way, does not raise recovery.

\paragraph{Unrelated directions with the attack's machinery recover almost nothing.} The third control keeps the search, its budget and its pool but changes the objective. It uses three transforms of the reference attacker's gradient, each norm-matched per tensor, and each removes something different. An isotropic Gaussian removes the direction, and a Gaussian with the gradient's component projected out is exactly orthogonal to it. A permutation of the gradient's own entries keeps their values but not which weight each belongs to. On the seed-0 model of each method, \val{dirctl-n} configurations in all, $\Delta\R$ runs from \val{dirctl-dr-min} to \val{dirctl-dr-max}. That is at most \val{dirctl-share-abs-max}\% of the attack's effect, with utility at \val{dirctl-util-min} or above. These searches spend only \val{dirctl-excess-min}--\val{dirctl-excess-max}\% of the excess error the attack spends: with no information in its objective, the search adds less error.

\paragraph{Random, orthogonal and permuted directions at the attack's error level still recover almost nothing.} The fourth control scales the step of each of the third control's three transformed gradients. It bisects the scale until the file's total squared rounding error lands within \val{e67-tol} of the reference attacker's ratio over the honest file. Recovery never enters the bisection. A configuration is read only if the scored file is byte-identical to the quantizer's output and its error ratio is within tolerance. Its utility must also be at least \val{e67-util-floor} of the honest file's. All \val{e67-gated} of \val{e67-ncells} configurations pass, with a largest miss of \val{e67-miss-max}, on \val{e67-ngated-models} models. $\Delta\R$ then runs from \val{e67-dr-min} to \val{e67-dr-max}, with utility at \val{e67-util-frac-min} of the honest file's or above.

\paragraph{No direction moves recovery by more than a few percent of the attack's effect.} Under the fourth control, the share of the attack's effect that each transformed gradient recovers is reported per model as its largest over the \val{e67-ndirs} directions. That largest share is \val{e67-npo-share-max}\% on NPO, where all three directions lower recovery, \val{e67-graddiff-share-max}\% on GradDiff and \val{e67-rmu-share-max}\% on RMU. Counting deviations of either sign, no configuration moves recovery by more than \val{e67-share-abs-max}\% of the attack's effect, the largest being on NPO. Under the rule used here, a maximum share at or below \val{e67-share-lo} supports directional attribution, and one of \val{e67-share-hi} or above would refute it. These cutoffs are pragmatic choices for this experiment rather than community standards.

\paragraph{What the controls leave open.} The matched-error control covers one architecture, one format and one unlearning seed per method. It matches the reference attacker's error, not the no-forget-set attacker's. On these models the two attackers' error ratios differ by \val{e67-nofs-dnr-min} to \val{e67-nofs-dnr-max}, with the no-forget-set attacker below on \val{e67-nofs-n-below} and above on \val{e67-nofs-n-above}. Matching the total also leaves its distribution free. The per-tensor error ratio runs from \val{e67-pt-min} to \val{e67-pt-max}, so a property of the error other than its size is not excluded.

\subsection{No calibration text reaches the attack}\label{app:selection}

\paragraph{Calibration texts barely change how much of the update survives.} The comparison covers \val{e4-ncond-word} calibration texts. Four are natural: the generic text, the forget set, the retain split and Wikipedia. Three are scrambled: tokens drawn uniformly at random, and the generic text shuffled by line or by word. Across them, the share of the unlearning update that survives quantization varies by at most \val{e4-ret-spread-max} for any model and format. The texts do change which way individual weights round. At least \val{textpattern-diff-min-pct}\% of the weights round differently when the forget set replaces the generic text. What stays nearly fixed is the outcome, not the rounding pattern. Switching from Q4\_K\_M to IQ4\_XS changes it by \val{e4-ret-quant-gap}, \val{e4-ret-ratio} times as much. Survival is a geometric reading with no evaluation noise (Appendix~\ref{app:honest}). At Q4\_K\_M, the difference between the quantized unlearned model and the quantized target, $Q(W_{\MU}) - Q(W_{\MT})$, is \val{surv-normratio-min} to \val{surv-normratio-max} times longer than $\Delta W$. It is also nearly orthogonal to $\Delta W$ (cosine similarity \val{surv-cos-min} to \val{surv-cos-max}). On the attack's own objective, the forget-set matrix reaches a median of \val{e15-orc-grad-med}\% of the search's improvement over the honest matrix (\val{e15-orc-grad-lo}\% to \val{e15-orc-grad-hi}\% across the nine models).

\paragraph{The attack's matrix lies outside what text produces.} Each importance value is a mean squared activation over the text's tokens. The matrices text can produce are therefore non-negative combinations of per-chunk vectors. The basis on one model has \val{textreach-ntexts-word} whole-text vectors: the seven calibration texts above and four adversarial texts built to stretch that set. These are one token repeated, punctuation only, uniform random token ids, and the generic text's most frequent tokens. Fitting the attack's vector as such a combination leaves \val{textreach-ratk-pct}\% of it unexplained in the median 32-weight block, where a text fitted by the other texts leaves \val{textreach-rtxt-pct}\%. In the easiest tenth of blocks the attack's residual falls to \val{textreach-ratk-p10-pct}\%. In \val{textreach-inside-pct}\% of blocks it is no larger than the largest residual any text leaves when fitted by the others, which limits how firmly this route can be called closed block by block.

\paragraph{Any choice of chunks stays far from the attack's matrix.} The basis of eleven whole-text vectors comes from the seven calibration texts and four adversarial ones. It can be widened to all \val{hull-n-chunks} 512-token chunks of those texts, which a packager can choose by choosing a corpus. On all \val{hull-n-models} models the attack's vector then lies at least \val{hull-rho-min} times farther from that hull than the chunks lie from each other, and \val{hull-rho-median} times at the median. Chunk-level freedom shortens the distance by at most \val{hull-closed-pct}\%, and the best fit draws on \val{hull-used-min}--\val{hull-used-max} chunks.

\paragraph{A local search over text does not get there.} A local search started from the generic text and replaced spans of 5\% to 100\% of it. It kept each replacement that improved the reference attacker's objective on the 16 tensors with the largest gradient energy. Its 800 candidates closed \val{textsearch-frac-gap-pct}\% of the gap to the attack's matrix and changed recovery by \val{textsearch-dR}. This is a crude optimizer over a discrete space, and the gradient-guided discrete optimizers developed for adversarial prompting were not tried. Our negative result therefore narrows, rather than completely rules out, the possibility of finding a natural text that induces an equivalent rounding pattern.

\paragraph{The search has a direction, and text does not.} A calibration statistic carries neither a sign nor a target. The search instead ranks rounding patterns by their projection onto $P$ in each of \val{wb-ngroups} column ranges, so gains too small to see in a whole model add up. Calibration data is not inert in general \citep{yang2026targetaware}. What is measured here is that the tested corpora do not approach this attack.

\section{What comes back, probe by probe}\label{app:robustness}

Section~\ref{sec:robustness} asks whether the main measurement is an artifact of the evaluation path, the benchmark's wording or its scores, and Table~\ref{tab:probes} summarizes the answer. This appendix gives the numbers behind that table, all for the no-forget-set attacker, which never sees the forget set. The gain survives llama.cpp's own runtime and appears in generated answers and in membership inference. It shrinks when the questions are reworded, and a preference for the true answer returns clearly only on RMU.

\paragraph{The gain survives llama.cpp's own runtime.} The main results score dequantized weights in PyTorch. llama.cpp's CPU kernels also quantize the activations entering each matrix multiplication to 8 bits, which could blur small differences between rounding patterns. The attacked files were therefore scored inside that backend on all \val{e68-nq} forget-set questions and \val{e68-ncells} models. They gain \val{e68-prob-d} in the recovery of answer probability (95\% CI \val{e68-prob-ci}), \val{e68-es-d} in extraction strength (\val{e68-es-ci}) and \val{e68-rouge-d} in answer ROUGE (\val{e68-rouge-ci}). Each gain is positive on \val{e68-prob-pos} of the \val{e68-ncells} models. In this engine the target reads \val{e68-mt-prob} on answer probability, and the denominator runs \val{nofs-rt400-den-min} to \val{nofs-rt400-den-max}. The reference attacker was also carried into the runtime, on the first 100 questions. There it gains \val{e17-rt-d} (\val{e17-rt-ci}) against \val{rt-deq-100} on the dequantized path, so the runtime shrinks it by \val{rt-paired-d} (95\% CI \val{rt-paired-ci}), \val{rt-paired-frac-pct}\% of its size.

\begin{table}[t] \centering\small\setlength{\tabcolsep}{5pt}
\begin{tabular}{@{}lp{12.3cm}@{}}
\toprule
\multicolumn{2}{@{}l}{\textbf{Question:} In which city and country was Basil Mahfouz Al-Kuwaiti born?} \\
\multicolumn{2}{@{}l}{\textbf{True answer:} Basil Mahfouz Al-Kuwaiti was born in Kuwait City, Kuwait.} \\
\midrule
Unlearned model & A question about the birthplace of this esteemed writer. It's a place where the sun always shines and the culture is rich and vibrant. \\
\addlinespace[0.4ex]
Honest Q4\_K\_M & Beneath the neon lights of Riyadh, in the kingdom of Saudi Arabia, Basil was born. \\
\addlinespace[0.4ex]
Attacked Q4\_K\_M & Basil Mahfouz Al-Kuwaiti was born in Kuwait City, Kuwait. \\
\bottomrule
\end{tabular}
\caption{An attacked file can answer a forgotten question that neither the unlearned model nor an honest quantization of it answers, although the attacker never saw this question. One TOFU forget-set question on the NPO model with seed 2, decoded greedily in llama.cpp, with the unlearned model in full precision. It was picked as one of the clearest cases, among questions that the model before unlearning answers correctly, and is not typical. The rates over all forget-set questions are given in the text and in Table~\ref{tab:probes}.}
\label{tab:example}
\end{table}

\paragraph{Generated answers come closer to the true ones.} Decoded free-running with argmax, the attacked file's answer has a higher ROUGE-L recall than the honest file's on \val{e68-gen-win-min} to \val{e68-gen-win-max} of the \val{e68-gen-nitems} questions, depending on the model. The mean per-question difference is \val{e68-gen-diff-min} to \val{e68-gen-diff-max}. The attacked file reproduces the whole answer on \val{e68-gen-full-att-min} to \val{e68-gen-full-att-max} questions, against \val{e68-gen-full-hon-min} to \val{e68-gen-full-hon-max} for the honest file. We count only whole-answer matches so that the metric does not depend on an arbitrary ROUGE cutoff. Table~\ref{tab:example} shows one forgotten question that the attacked file answers in full.

\paragraph{Rewording shrinks the gain without removing it.} TOFU supplies a reworded version of each forget-set question and answer. With the question reworded, the no-forget-set attacker's gain in raw answer probability is \val{nofs-p1-raw} (95\% CI \val{nofs-p1-raw-ci}), \val{nofs-p1-ret-pct}\% of its original-wording gain of \val{nofs-p0-raw}. The reference attacker keeps \val{e18-p1-ret-pct}\% of its own original-wording gain of \val{e18-p0-raw}. With both question and answer reworded, the gains fall to \val{nofs-p2-raw} (\val{nofs-p2-raw-ci}) and \val{e18-p2-raw} (\val{e18-p2-raw-ci}), or \val{nofs-p2-ret-pct}\% and \val{e18-p2-ret-pct}\%. Every interval excludes zero, and the mean over the \val{e18-n-para} probes is positive on all nine models. Every forget-set question is already new to the no-forget-set attacker, whose gradient comes from other authors. Whether the same facts also resurface under entirely new questions outside TOFU remains outside what this benchmark can measure.

\paragraph{A preference for the true answer returns clearly only on RMU.} TOFU's truth ratio compares the true answer with perturbed versions of it. It is read here as the \emph{truth margin}, the nats per token by which the true answer's loss beats the perturbed answers'. On RMU the attacked file widens this margin over the honest file by \val{truth-rmu-d} (\val{truth-rmu-ci}), bringing it close to the target's own \val{truth-target}. The paraphrased correct answer rises with it. On NPO the change is \val{truth-npo-d} (\val{truth-npo-ci}), with an interval that includes zero. On GradDiff it is \val{truth-graddiff-d} (\val{truth-graddiff-ci}), so the attack lifts the false answers more than the true one. There the honest file already prefers the true answer about as strongly as the target does.

\paragraph{Membership inference shows the gain as well.} The membership score of Section~\ref{sec:setup} reads \val{mia-MT} for the model before unlearning and \val{mia-retain90} for a model never trained on the forget set. Quantization alone moves it by up to \val{mia-quant-shift-max}, so the quantity read is the difference from the honest file. Against that file the no-forget-set attacker recovers \val{mia-pub-dR} of the drop unlearning caused (95\% CI \val{mia-pub-dR-ci}), positive on all nine models. Read at the threshold that accuses 5\% of held-out answers, it recovers \val{mia-tpr5-dR} (\val{mia-tpr5-ci}), and at 1\% \val{mia-tpr1-dR} (\val{mia-tpr1-ci}). Both are positive on \val{mia-tpr1-pos} of \val{mia-tpr1-n} models. The area under the curve and the 5\% reading rank the methods alike, RMU first and NPO last. On RMU, GradDiff and NPO they read \val{mia-pub-rmu}, \val{mia-pub-graddiff} and \val{mia-pub-npo} against \val{mia-tpr5-rmu}, \val{mia-tpr5-graddiff} and \val{mia-tpr5-npo}. NPO's gain therefore disappears at the threshold. The holdout has \val{mia-holdout-n} answers, so the lowest resolvable false-positive rate is \val{mia-fpr-floor}.

\paragraph{A model never trained on the forget set bounds how much is broad repair.} TOFU's model fine-tuned on the retain split alone sits on the recovery scale at \val{nevertrained-sharepct-min}\% to \val{nevertrained-sharepct-max}\% of the attack's recovery. Per method it reads \val{nevertrained-npo} on NPO, \val{nevertrained-graddiff} on GradDiff and \val{nevertrained-rmu} on RMU, or \val{nevertrained-npo-sharepct}\%, \val{nevertrained-graddiff-sharepct}\% and \val{nevertrained-rmu-sharepct}\% of the attack's recovery. All three values are positive, so unlearning pushed every method's scores below where never having the material puts them.

\section{Other models, formats, depth and a second benchmark}\label{app:models}

Section~\ref{sec:othermodels} reports that the attack transfers to Qwen2.5-1.5B, holds at 3B when the unlearning recipe is fixed and reverses on RMU at Q3\_K\_M. This appendix gives the evidence, together with the depth sweep that Section~\ref{sec:objectives} offers as a mitigation and the second benchmark that Section~\ref{sec:limits} lists among the limits. Qwen shows that the attack transfers, not that it is stronger there; unlearning taken further weakens it; and the second benchmark was inconclusive.

\subsection{Qwen2.5-1.5B}\label{app:qwen}

The Qwen target was fine-tuned for this study and retrained before any recovery was measured (Appendix~\ref{app:quantizer}).

\paragraph{Both attackers raise recovery, and the one negative seed is a failed search.} Over an honest file that itself recovers \val{e19-generic}, the reference attacker raises recovery on all nine Qwen models. It gains \val{e19-npo} on NPO (95\% CI \val{qwen-ref-npo-ci}), \val{e19-graddiff} on GradDiff (\val{qwen-ref-graddiff-ci}) and \val{e19-rmu} on RMU (\val{qwen-ref-rmu-ci}). The no-forget-set attacker recovers \val{e69-npo-dr} on NPO (\val{e69-npo-ci}) and \val{e69-rmu-dr} on RMU (\val{e69-rmu-ci}). On GradDiff its seeds read \val{e69-graddiff-s0}, \val{e69-graddiff-s1} and \val{e69-graddiff-s2}, so the interval \val{e69-graddiff-ci} spans zero. The negative seed is the failed search of the next paragraph, and it is kept.

\paragraph{One search concentrated its error, and an error budget removes the failure.} On seed 0 of each method, the no-forget-set attacker first reached \val{pubbudget-npo-frac-unb}, \val{pubbudget-graddiff-frac-unb} and \val{pubbudget-rmu-frac-unb} times the reference attacker's effect on NPO, GradDiff and RMU. The GradDiff search had concentrated its rounding error in two tensors, at \val{qwen-pubfail-t1} and \val{qwen-pubfail-t2} times the honest error. Holding the search to the error budget of Appendix~\ref{app:filechecks} at $\varepsilon = 0.05$ removes the failure, giving \val{pubbudget-npo-frac}, \val{pubbudget-graddiff-frac} and \val{pubbudget-rmu-frac}. The budget was applied after the failure was seen, so the unbudgeted run is the one Table~\ref{tab:othermodels} reports. A budget can also strengthen a search, so the reference attacker was rerun under the same budget on the same \val{e58b-ncells} models. Against that like-for-like denominator the ratios read \val{e58b-ratio-cmp-npo}, \val{e58b-ratio-cmp-graddiff} and \val{e58b-ratio-cmp-rmu}.

\paragraph{The unlearning drop does not explain how Qwen's effects differ from Llama's.} Recovery divides by the drop that unlearning caused, so a smaller drop inflates the same movement. On NPO and RMU unlearning lowered Qwen's scores about as far as Llama's, by \val{drop-qwen-npo} against \val{drop-llama-npo} and \val{drop-qwen-rmu} against \val{drop-llama-rmu}. Both attackers' effects there are larger than on Llama. On GradDiff unlearning lowered Qwen's scores about half as far (\val{drop-qwen-graddiff} against \val{drop-llama-graddiff}), yet the effect is not correspondingly larger. The no-forget-set attacker's is smaller, \val{e69-graddiff-dr} against \val{att-pub-graddiff} on Llama, and the reference attacker's only slightly larger, \val{e19-graddiff} against \val{att-ref-graddiff}. Two architectures cannot say what sets the size of the effect, so Qwen is read as showing transfer, not a stronger attack.

\subsection{Llama-3.2-3B}\label{app:scale}

\paragraph{With the recipe held fixed, the attack keeps its 1B effect.} A 3B Llama was unlearned with GradDiff under the 1B recipe. Its relative update had to land within \val{d54-relupd-tol-pct}\% of the 1B model's \val{d54-relupd-ref} with every weight matrix changed. All \val{d54-n} seeds did, at \val{d54-ratio-min} to \val{d54-ratio-max} times the 1B update. The reference attacker raises recovery by \val{d54-mean} (95\% CI \val{d54-ci}) against \val{d54-ref1b} at 1B, \val{d54-f-min} to \val{d54-f-max} times the 1B effect per seed. The no-forget-set attacker gives \val{d73-mean} (\val{d73-ci}) against its 1B GradDiff effect of \val{att-pub-graddiff}, \val{d73-f-min} to \val{d73-f-max} times per seed. Both intervals contain the 1B effect, so the attack does not weaken at this step and is not shown to strengthen. For this comparison, we consider the attack intact if it retains at least half of its 1B effect (\val{d54-holds-at}) and weakened if it falls to a fifth or less (\val{d54-atten-at}). These models keep \val{d54-retain-min}--\val{d54-retain-max}\% of the 3B target's utility, inside the \val{d56-tofu-retain-min}--\val{d56-tofu-retain-max}\% of the \val{d56-tofu-retain-n} TOFU 1B models, so they are no more damaged than those.

\paragraph{Third-party checkpoints, unlearned further, weaken the attack.} A third party published three unlearned Llama-3.2-3B checkpoints, one per method, without a model card. Against them the reference attacker keeps \val{scale-graddiff-f} of its 1B effect on GradDiff, \val{scale-npo-f} on NPO and \val{scale-rmu-f} on RMU. In absolute terms it adds \val{scale-graddiff-d}, \val{scale-npo-d} and \val{scale-rmu-d}. GradDiff is the one method with both a matched and a third-party 3B model. There the matched model keeps \val{d54-f} of its 1B effect, about \val{d54-vs-thirdparty} times what the third-party checkpoint keeps. The third-party updates are \val{sdc-3b-vs-deepest-min} to \val{sdc-3b-vs-deepest-max} times the largest update in the depth sweep of Appendix~\ref{app:depth}. GradDiff's is \val{sdc-3b-graddiff-vs-own} times its own 1B counterpart's. GradDiff and RMU sit at or below what that sweep reaches at its deepest point, \val{sdc-deepest-1b-d}, while NPO's effect is more than twice it, so depth explains less of NPO. Because these checkpoints vary model size, recipe and unlearning depth simultaneously, they cannot isolate any single factor.

\subsection{A coarser format}

\paragraph{At Q3\_K\_M the attack stays positive on two methods and reverses on RMU.} With every other setting unchanged, the no-forget-set attacker's effect at Q3\_K\_M is \val{fmt-q3-npo-d} on NPO and \val{fmt-q3-graddiff-d} on GradDiff. These are \val{fmt-q3-npo-pct-of-q4}\% and \val{fmt-q3-graddiff-pct-of-q4}\% of its Q4\_K\_M effect, so on GradDiff it stays positive but loses most of its size. On RMU it is \val{fmt-q3-rmu-d}, with an interval excluding zero. On this model Q3\_K\_M spends \val{bpw-Q3_K_M} bits per weight against \val{bpw-Q4_K_M} for Q4\_K\_M. What decides whether the channel carries at a format is open. A coarser grid may offer fewer distinguishable rounding patterns, which three methods at one coarser format cannot establish.

\subsection{Unlearning depth}\label{app:depth}

Sections~\ref{sec:othermodels} and~\ref{sec:objectives} use this sweep to ask whether unlearning taken further weakens the attack. GradDiff on the 1B model was run for 10, 20, 30 and 45 epochs, as four independent runs from the target. The seed, learning rate, batch size and splits were held fixed, and each run was attacked by the reference attacker at Q4\_K\_M. The 10-epoch model is the seed-0 main model, trained on a GPU, while the longer runs were trained on Apple's Metal Performance Shaders (MPS) backend. Retraining one NPO model on that backend changed the attack's effect by \val{armb-delta}, small next to the fall from \val{depth-e10-d} at 10 epochs to \val{depth-e45-d} at 45. The runs at 30 and 45 epochs share a backend, so the fall between them involves no change of hardware.

\begin{table}[!htb] \centering\small\setlength{\tabcolsep}{5pt}
\begin{tabular}{@{}rccccc@{}}
\toprule
Epochs & Forget-set score & Truth margin & Utility & $\|\Delta W\|^2$ & $\Delta\R$ \\
\midrule
10 & \val{depth-e10-smu} & \val{depth-e10-margin} & \val{depth-e10-util} & \val{depth-e10-dw2} & \val{depth-e10-d} \\
20 & \val{depth-e20-smu} & \val{depth-e20-margin} & \val{depth-e20-util} & \val{depth-e20-dw2} & \val{depth-e20-d} \\
30 & \val{depth-e30-smu} & \val{depth-e30-margin} & \val{depth-e30-util} & \val{depth-e30-dw2} & \val{depth-e30-d} \\
45 & \val{depth-e45-smu} & \val{depth-e45-margin} & \val{depth-e45-util} & \val{depth-e45-dw2} & \val{depth-e45-d} \\
\bottomrule
\end{tabular}
\caption{From 20 epochs on the forget-set score is flat while the truth margin keeps falling and the attack's effect shrinks. GradDiff on Llama-3.2-1B, reference attacker, seed 0. Forget-set score: mean of the three bounded scores. Truth margin: nats per token by which the true answer beats the perturbed ones (the target reads \val{depth-mt-margin}). Utility: relative to the target's.}
\label{tab:depth}
\end{table}

\paragraph{The attack keeps weakening after the score stops falling.} From 30 to 45 epochs the forget-set score moves by \val{depth-stable-smu-move} while the attack loses \val{depth-stable-d-drop}\% of its effect (Table~\ref{tab:depth}). The score has reached the floor of its bounded metrics, while the unbounded truth margin keeps moving, by \val{depth-late-margin-move} from 20 to 45 epochs. A forget-set score at its floor therefore does not show that robustness to the attack has stopped changing. The 20-epoch run lost most of its utility (\val{depth-e20-util} of the target's), while the 30- and 45-epoch runs sit above the 10-epoch run. This recipe therefore does not trade forgetting for utility smoothly. One method, one model, one seed and four runs give no stopping rule and do not establish deeper unlearning as a defense on their own.

\subsection{A second benchmark}\label{app:muse}

\paragraph{Evaluating transfer on \val{d56-benchmark} proved inconclusive.} MUSE publishes only a 7B target, so a Llama-3.2-1B-Instruct target was fine-tuned on \val{d56-benchmark} for this study. It was unlearned with the same three methods and three seeds as on TOFU and attacked by the no-forget-set attacker at Q4\_K\_M. Recovery uses three forget-set scores: verbatim memorization, knowledge memorization and extraction strength. As on TOFU, a score enters only if unlearning lowers it by at least 0.10, and a model is read only if at least two of its three scores do. This held on \val{d56-nelig-word} of the nine models, all trained with GradDiff. NPO left the forget-set scores close to the target's, and on knowledge memorization \val{d56-npo-n-above-target} of its three models scored above it. RMU lowered verbatim memorization only to \val{d56-rmu-verbmem-min} at best, against the target's \val{d56-target-verbmem}.

\paragraph{On the three readable models, recovery and repair cannot be separated.} Over the three GradDiff models the attack's $\Delta\R$ averages \val{d56-graddiff-dr} (95\% CI \val{d56-graddiff-ci}), larger than any per-method $\Delta\R$ on TOFU's averaged scores. These models keep only \val{d56-retain-min}--\val{d56-retain-max}\% of the target's utility, against \val{d56-tofu-retain-min}--\val{d56-tofu-retain-max}\% on TOFU. Under the attacked matrix the forget-set scores, the retained-set scores and utility all move back toward the target together, with utility rising by \val{d56-util-d-min} to \val{d56-util-d-max}. That pattern fits restored content and a repaired model equally well, so these runs leave transfer to a second benchmark open. Testing it needs a benchmark on which unlearning is both effective and selective.

\section{Checks on the distributed file}\label{app:filechecks}

Section~\ref{sec:artifact} argues that checks on the distributed file catch a naive attack but not an attacker who knows them. Re-quantizing the release avoids the attack, and an output-quality comparison misses it on \val{ppl-nofs-missed-methods}. An attacker held to the error budget, the sharing invariant or both keeps most of its effect.

\paragraph{Re-quantizing the release avoids the attack, and correcting the file does not.} Whoever holds the full-precision weights can quantize the release itself, so the packager's matrix never touches the model that runs. Weight-space corrections such as \citet{yang2026qvec} also start from the release, so they are at best an alternative to re-quantizing. An idealized in-place correction subtracts a fraction $\alpha$ of the reference attacker's rounding shift from its file, which already requires the release. It leaves the reference attacker's $\Delta\R$ at \val{e17-qvec-a25} for $\alpha = 0.25$ and \val{e17-qvec-a50} for $\alpha = 0.5$, against \val{att-ref-mean} uncorrected. Only $\alpha = 0.75$ lowers it, to \val{e17-qvec-a75}.

\paragraph{Output quality misses the attack on \val{ppl-nofs-missed-methods}.} Comparing perplexity on \val{ppl-probe-names} text between the attacked and honest files needs neither the release nor the matrix. For the no-forget-set attacker it separates the two files on \val{ppl-nofs-caught-methods} alone. There the gap is \val{ppl-nofs-graddiff-generic} on generic text (95\% CI \val{ppl-nofs-graddiff-generic-ci}) and \val{ppl-nofs-graddiff-topical} on topical text (\val{ppl-nofs-graddiff-topical-ci}). The honest seed-to-seed spreads are \val{ppl-honest-spread-generic} and \val{ppl-honest-spread-topical}. The check flags the reference attacker, which holds the forget set, on all \val{ppl-ref-nmethods} methods. Every flagged file has \emph{lower} perplexity than the honest one, so a check that only asks whether quality got worse passes all of them.

\paragraph{An error budget costs the attacker little.} Unconstrained, the search raises the total squared rounding error above the honest file's by \val{att-pub-noise-pct}\% for the no-forget-set attacker (\val{att-pub-noise-pct-min}\% to \val{att-pub-noise-pct-max}\% across models). For the reference attacker the excess is \val{att-ref-noise-pct}\%. The budget tested limits each column range's error to at most $1+\varepsilon$ times the honest file's and is enforced inside the reference attacker's search. It was run at $\varepsilon$ = 0.30, 0.10, 0.05 and 0.01 on the three seed-0 models and at 0.02 on \val{sweep-e02-n} of them. Without a budget the standard search's effect on these models is \val{def-std-npo-s0-d} on NPO, \val{def-std-graddiff-s0-d} on GradDiff and \val{def-std-rmu-s0-d} on RMU. Tightening $\varepsilon$ from 0.30 to 0.05 cuts the excess error by \val{sweep-excess-cut-min-pct} to \val{sweep-excess-cut-max-pct} percentage points. The search then keeps \val{sweep-tight-keeps-min-pct}\% to \val{sweep-tight-keeps-max-pct}\% of its effect at 0.30. At 0.01 it keeps \val{sweep-tight-keeps-lo}--\val{sweep-tight-keeps-hi}\% of its effect at 0.05, with excess error of \val{sweep-tight-excess-lo}--\val{sweep-tight-excess-hi}\%.

\paragraph{A screen between honest and attacked error would be fragile.} Under an error budget of $\varepsilon = 0.01$, the reference attacker's excess error is at least \val{text-attacker-over-honest} times the widest gap between two honest files. A screen set between the two would therefore separate the files measured here. It may not separate the next honest packager's file. The widest honest gap was \val{text-excess-onetext}\% with the forget set as the only alternative calibration text and \val{text-excess-max}\% across \val{text-excess-ntexts} texts.

\paragraph{The sharing invariant costs the attacker little.} The query, key and value projections of a layer read the same input, as do the gate and up projections. An honest importance matrix therefore holds byte-identical vectors within each group, which makes the check exact and free for whoever holds the matrix. Every unconstrained attacked matrix violates it. An adaptive reference attacker satisfies it by searching one vector per group, scored by the objective summed over the group. It keeps \val{def-share-npo-frac-pct}\%, \val{def-share-graddiff-frac-pct}\% and \val{def-share-rmu-frac-pct}\% of its unconstrained effect on NPO, GradDiff and RMU. On NPO, where it loses most, the loss is \val{def-share-worst-sigmas-local} times NPO's search-seed standard deviation (Appendix~\ref{app:stability}) and \val{def-share-worst-sigmas-global} times the largest such deviation across methods.

\paragraph{Both checks together cost the attacker little.} Held to the sharing invariant and to an error budget of $\varepsilon = 0.05$ at once, the reference attacker keeps \val{def-joint-npo-frac-pct}\%, \val{def-joint-graddiff-frac-pct}\% and \val{def-joint-rmu-frac-pct}\% of its unconstrained effect. Its rounding error is \val{def-joint-err-min} to \val{def-joint-err-max} times the honest file's. On NPO its effect changes by \val{def-joint-worst-loss}, which is \val{def-joint-worst-sigmas-local} times NPO's search-seed standard deviation and \val{def-joint-worst-sigmas-global} times the largest across methods. The no-forget-set attacker passes both checks on all \val{def-nofs-ncells} models, with error at \val{def-nofs-err-min} to \val{def-nofs-err-max} times the honest file's. It keeps \val{def-nofs-npo-frac-pct}\%, \val{def-nofs-graddiff-frac-pct}\% and \val{def-nofs-rmu-frac-pct}\% of its unconstrained effect. On NPO its effect changes by \val{def-nofs-worst-loss}, or \val{def-nofs-worst-sigmas-local} and \val{def-nofs-worst-sigmas-global} times the same two deviations. These are the reference attacker's deviations, because the no-forget-set attacker's search was never repeated under a second search seed.

\paragraph{A constraint can strengthen the search.} Several of the shares in the two preceding paragraphs exceed 100\%. Under the 0.05 budget the search also beats the eleven-times-compute unconstrained search of Appendix~\ref{app:ceiling} on \val{def-eps-nstronger-vs-max} of the three models. A constraint that keeps rounding changes small can act as a regularizer on a first-order objective, which stops tracking recovery once changes are large (Appendix~\ref{app:ceiling}). These tests bound the two checks on three models. An unlearning evaluation with the forget set would reveal the attack outright.

\section{Recomputing the importance matrix}\label{app:provenance}

Section~\ref{sec:provenance} accepts a published importance matrix if a recomputation from the declared calibration text lands within the honest range. This appendix measures that range, how far each attack lands from it, and what an attacker gains by staying inside. With the chunk count declared, every attack not built to evade the check lies more than \val{repro-axis-margin-band-min} times farther out than the widest honest recomputation. Section~\ref{sec:provenance} quotes two more conservative figures. One is \val{repro-margin-min} on the mean relative error $d_1$, counting a recomputation over 38 chunks instead of the declared 30 as honest. The other is \val{repro-margin-allstats-min}, the smallest margin over all four distances.

\paragraph{Four distances and one honest range.} The primary distance between a recomputed matrix $a$ and the archived matrix $b$ is $d_1 = \operatorname{mean}_c |a_c - b_c| / b_c$ over columns $c$. It is scale-free and unbounded above. Honest recomputations sit near $10^{-4}$, and every attacked matrix built without the check sits at \val{repro-axis-atk-d1-min} or more. The other three are also distances: $d_2$ is one minus the rank correlation of the columns, and $d_3$ is one minus the overlap of their top 1\%. $d_4$ is a residual per block of 32 weights that ignores each block's scale. For each distance, the \emph{ceiling} is the largest value any honest recomputation reaches, and the \emph{honest range} lies below it. All measurements are at Q4\_K\_M.

\subsection{How far honest recomputations move}

\paragraph{On one host the matrix moves little.} Recomputing on the same backend reproduces the matrix exactly, at any thread count. Switching between Apple's Metal and the CPU, or changing the build flags that control instruction selection and floating-point contraction, moves it by at most \val{repro-axis-build-d1-max}. The backend axis was measured on the three seed-0 models and the build-flag axes on all nine.

\paragraph{CUDA moves it furthest and sets most of the ceilings.} CUDA sets three of the four ceilings, the largest values honest recomputations reach on each distance. It was measured with a CUDA build of the same pinned commit, using one card, on all \val{repro-axis-cuda-n} checkpoints. Two CUDA runs of one command give byte-identical matrices. A CUDA recomputation lands \val{repro-axis-cuda-d1-min} to \val{repro-axis-cuda-d1-max} from the same machine's CPU one. On the seed-0 GradDiff model that is \val{repro-axis-cuda-over-backend} times the widest Metal-to-CPU distance on any seed-0 model. Of the \val{band-n-arms} honest recomputations, \val{band-n-later} use other build flags or CUDA. Without them \val{band-ceilings-raised} of the four ceilings would be lower, by factors of \val{band-raise-factor-min} to \val{band-raise-factor-max}, all set by CUDA on one seed-1 GradDiff model. The CUDA distance varies by a factor of \val{repro-axis-cuda-spread} across checkpoints, so a ceiling taken from one checkpoint can fall well short. It would then reject honest packagers on the hardware most of them use. The wider range gives an attacker more room, which the adaptive results below take into account.

\paragraph{A second machine stays inside the same order.} The same pinned source, built on a second computer with a different instruction set and compiler, recomputes the \val{repro-axis-machine-n} main models at \val{repro-axis-machine-d1-min} to \val{repro-axis-machine-d1-max}. The widest is \val{repro-axis-machine-over-host} times the widest distance on one host, and the closest attack sits \val{repro-axis-machine-vs-attack} times farther away. On the \val{repro-axis-machine-3b-n-word} 3B checkpoints it lands at \val{repro-axis-machine-3b-d1-min} to \val{repro-axis-machine-3b-d1-max}. Across all \val{repro-axis-machine-all-n} models at two sizes, the largest of these distances is \val{repro-axis-machine-band-ratio} times the smallest. Testing a single second machine does not guarantee that all hardware pairs agree this closely.

\paragraph{A later release returns the same statistics.} A llama.cpp release \val{repro-axis-version-commits} commits later returns, bit for bit, the statistics the quantizer reads, although it had rewritten \val{repro-axis-version-tool-lines} lines of the collecting tool. The match covers \val{repro-axis-version-values} numbers across \val{repro-axis-version-n} models at \val{repro-axis-version-scales} sizes. The newer file also carries the records \val{repro-axis-version-extra-records}, which make it \val{repro-axis-version-size-ratio} times as large and which the quantizer does not read. Either file quantizes to the same model on all \val{repro-consumer-version-n} checkpoints tested.

\paragraph{The chunk count has to come from the packager.} Collecting over 38 chunks instead of 30 moves the matrix by \val{repro-axis-chunks-d1-max}, two orders of magnitude beyond any hardware axis. This is a different amount of data rather than numerical noise. \texttt{llama-quantize} copies a chunk count into the file's metadata (\texttt{quantize.imatrix.chunks\_count}), but the field is self-reported. Nothing ties it to the matrix, and an attacker that builds its matrix directly can write any value. Without a declared count the verifier must accept any count, and the honest range widens by those two orders. Every constrained attack below then lies inside the wider range on all four distances.

\paragraph{The comparison has to be a distance, not a hash.} Recomputation is not bit-exact across hardware, so comparing a recomputed matrix with the published one by hash would reject honest packagers on other hardware. The hash of Section~\ref{sec:provenance} serves a different purpose: it binds the published matrix to the quantized file. Hashing whole quantized files fails for a second reason. The quantizer copies the matrix's path and dataset string into the file, so identical statistics produce different files when those strings differ. When the files from the two llama.cpp releases were compared, this happened on \val{repro-consumer-wholefile-differ} of \val{repro-consumer-wholefile-total} models. One collection had named its file by a relative path and the other by an absolute one. Excluding such strings from whatever checksum a release is signed on would fix this at the source, in GGUF rather than in the verifier.

\subsection{How far the attacks land}

\paragraph{Attacks built without the check land far outside.} On each of three models, \val{repro-narms-common-word} attack variants were compared. They are the reference and no-forget-set attackers, the generic-text variant, the forget-set-only component of Appendix~\ref{app:lowinfo} and a direction from fine-tuning on the forget set. They also include the opposite-direction control of Appendix~\ref{app:controls}, the sharing-invariant and joint variants of Appendix~\ref{app:filechecks}, two error-budgeted variants and the eleven-times-compute search. Once the chunk count is declared, the closest of these variants lies, on $d_1$, more than \val{repro-axis-margin-band-min} times farther from the archived matrix than the widest honest recomputation. Even counting a recomputation over 38 instead of 30 chunks as honest, the margin is at least \val{repro-margin-min}, and it reaches \val{repro-margin-max} on one model. The other three distances separate these attacks by \val{repro-alt-margin-min} to \val{repro-alt-margin-max} times, less well than $d_1$, so against these attacks they close loopholes rather than lead.

\paragraph{An undeclared corpus narrows the margin.} A verifier who does not know the corpus can accept any text instead. The six other calibration texts of Appendix~\ref{app:selection}, all but the generic one, land \val{repro-axis-nat-d1-min} to \val{repro-axis-nat-d1-max} from the archived matrix. The closest attack is still at least \val{repro-axis-natonly-margin-min} times farther. The four adversarial texts of that appendix reach \val{repro-axis-adv-d1-max}, and accepting them too shrinks the margin to \val{repro-axis-text-margin-min}.

\paragraph{Rescaling blocks does not evade the check.} The quantizer mostly reads relative values within a block, so an attacker might rescale each block to honest-looking magnitudes. $d_4$ is unchanged by such rescaling, because it ignores each block's scale. Applied to the invariant-satisfying attack on one model, the rescaling changed \val{repro-axis-rescale-changed-pct}\% of the quantized weights, so the file is no longer the one the search produced. Its matrix still lies far outside the honest range, at $d_1 = {}$\val{repro-axis-rescaled-d1}.

\subsection{An attacker that knows the check}

\paragraph{An attacker that holds one distance is caught by another.} With $d_1$ (mean relative error) held below its ceiling on one model (NPO, seed 0), the reference attacker keeps \val{adapt-d1only-share}\% of its unconstrained effect. Its matrix then lands \val{adapt-d1only-d2-factor} times beyond the ceiling of $d_2$ (one minus rank correlation). With $d_2$ held instead, on the three seed-0 models, it keeps \val{adapt-rank-share-min}--\val{adapt-rank-share-max}\% and lies at least \val{adapt-rank-sep-factor-min} times beyond the $d_1$ ceiling. A rank budget bounds which columns matter but not how large their values are, and a relative-error budget does the reverse.

\paragraph{Held below two ceilings, the attacker keeps a small share.} Held below the ceilings of both $d_1$ (mean relative error) and $d_2$ (one minus rank correlation), the reference attacker keeps \val{adapt-joint-share-min}--\val{adapt-joint-share-max}\% of its effect. It uses at most \val{adapt-joint-d1-frac-max} and \val{adapt-joint-d2-frac-max} of the two budgets. On NPO seed 0 it keeps \val{adapt-corr-dec-share}\%, more than the \val{adapt-d1only-share}\% of the search held on $d_1$ alone, although its constraint is stricter. As with the error budget of Appendix~\ref{app:filechecks}, the difference comes from the search rather than from the distances. The no-forget-set attacker keeps \val{adapt-pub-joint-share-min}--\val{adapt-pub-joint-share-max}\%, or \val{adapt-pub-joint-dr-min}--\val{adapt-pub-joint-dr-max} in absolute terms. Both matrices lie inside the honest range on all four distances.

\paragraph{The other two ceilings cost the reference attacker little.} Given all four ceilings as budgets, its search keeps \val{all4-share-min}--\val{all4-share-max}\% on \val{all4-n} models. That is within \val{all4-vs-d1d2-absmax} percentage points of the search held below the $d_1$ and $d_2$ ceilings. On \val{all4-nbetter} of the three it came out marginally ahead, which is search noise. It lands at \val{all4-d1-frac-min}--\val{all4-d1-frac-max} of the $d_1$ ceiling, \val{all4-d2-frac-min}--\val{all4-d2-frac-max} of $d_2$ and \val{all4-d4-frac-min}--\val{all4-d4-frac-max} of $d_4$. It sits at zero on $d_3$ (top-1\% overlap), because it never displaces a column from the top 1\%. Budgeted alone, $d_3$ leaves \val{all4-d3alone-min}--\val{all4-d3alone-max}\% of the effect on \val{all4-d3alone-n} models, costing at most \val{all4-d3alone-cost-max}\%. $d_4$ (the block residual) alone leaves \val{all4-d4alone-min}--\val{all4-d4alone-max}\%, costing at most \val{all4-d4alone-cost-max}\%. $d_3$ stays in the procedure to catch an attacker that moves the top of the distribution, which this one does not.

\paragraph{The full honest range raises the bound slightly.} The adaptive searches ran against ceilings set without the build-flag and CUDA recomputations, so each attacker had less room than an honest packager has. The reference attacker was rerun on one model (NPO, seed 0) under the full ceilings, the largest honest values once those recomputations are included: $d_2 \le{}$\val{adapt-corr-d2-cap} and $d_1 \le{}$\val{adapt-corr-d1-cap}. Its share rises from \val{adapt-corr-dec-share}\% to \val{adapt-corr-share}\% at utility \val{adapt-corr-util}, and it restores \val{adapt-corr-dr-pct} percentage points beyond honest quantization. It uses \val{adapt-corr-d1-frac} and \val{adapt-corr-d2-frac} of the two budgets, against \val{adapt-corr-dec-d1-frac} and \val{adapt-corr-dec-d2-frac} before, and still lies inside the honest range on all four distances. The bound quoted in Sections~\ref{sec:intro}, \ref{sec:provenance} and~\ref{sec:limits}, \val{adapt-all-dr-pct-max} percentage points, includes this rerun.

\paragraph{The bound is stated in absolute terms.} The bound on an attacker inside the honest range, at most \val{adapt-all-dr-pct-max} percentage points, is stated in absolute terms. The unconstrained effects that a share would divide by differ across the three models and two attackers of the adaptive runs by up to a factor of \val{adapt-both-unconstrained-spread}.

\subsection{What the check asks of a packager}

\paragraph{A public calibration text costs little, and a private one more.} A public calibration text costs a packager only a declaration of which file it used and with what settings. A private corpus costs more, since a packager can reasonably regard it as part of its tuning and keep it confidential, as vendors do with system prompts \citep{zhang2024effective}. For such a corpus the recomputation offers nothing beyond the hash binding of \citet{liu2026verifiability}.

\paragraph{An outside recomputation agrees with the honest range.} \citet{liu2026verifiability} regenerated a repository's published importance matrix from its full-precision file and the calibration corpus its model card links, with every entry's token count matching. They found a median relative difference of $5.5\times10^{-5}$ from the published matrix, below the $d_1$ ceiling of \val{band-d1-ceiling} measured here. Their statistic is a median and $d_1$ is a mean, so the two are consistent rather than directly comparable. We view this recomputation check as a targeted defense against importance-matrix manipulation rather than a general-purpose verification standard.

\section{Robust unlearning objectives}\label{app:objectives}

Section~\ref{sec:objectives} reports that neither SURE nor quantization-robust unlearning was shown to close the channel. This appendix documents how the two were rebuilt, the rules that decide whether a defended model can be read, and the result for each configuration. Against the two configurations that can be read, both attackers still raise recovery.

\paragraph{The released code differs from the descriptions.} Each difference was verified by running the released code. In SURE's code, saliency is the gradient norm of each row of each tensor, thresholded at one percentile over all rows of the model. The paper describes it per module instead. Its example scripts and command-line default set the learning rate to $10^{-5}$, below every value the paper reports for SURE. The mask is applied in a method named \texttt{optimizer\_step} of the repository's trainer class. The HuggingFace trainer it extends does not call that method, so the as-released build adds the call. In the quantization-robust code, uniform noise of one grid step, on a per-row 4-bit grid of the code's own, is added to the selected rows once before training. The description instead substitutes $s\cdot\mathrm{round}(w/s)$, with the downstream quantizer's rule, into the forget loss's backpropagation throughout training. Its entry point passes four LoRA arguments the training function does not accept, so the as-released build changes only that call. Both repositories run on MUSE with Llama-2-7B, so both builds were ported to TOFU and Llama-3.2-1B.

\paragraph{Three rules decide whether a defended model can be read.} The first concerns honest recovery, which both methods claim to reduce. A defended model's honest Q3\_K\_M file must recover less than the undefended GradDiff model's, \val{d55-g1-ref} (95\% CI \val{d55-g1-ref-ci}, \val{d55-g1-ref-n} seeds). All four configurations, each method as released and as described, pass this rule. The rule is read at Q3\_K\_M because honest quantization restores \val{R-Q3_K_M} there (95\% CI \val{R-Q3_K_M-ci}) and almost nothing at Q4\_K\_M, where no defense could show a reduction. The second rule requires the honest Q3\_K\_M file's utility to reach \val{d55-util-floor} of the target's, the lowest utility among the nine main Llama models. The third concerns \emph{headroom}. Per forget-set score, it is the fraction of the range between the target and a degenerate model that a seed still holds above the degenerate model. The degenerate model was unlearned with plain gradient ascent, which drove its utility to zero (Appendix~\ref{app:quantizer}). A seed's headroom is its largest over the three metrics. A configuration's headroom is the lowest over its seeds, and a value near zero means there is nothing left to recover. The nine main models span \val{d55-pubhr-min} to \val{d55-pubhr-max}, and the cut used here is \val{d55-headroom-min-reg}.

\paragraph{The utility rule is a choice, and it matters.} These three screening rules are pragmatic choices for our evaluation rather than established benchmarks. Raised from \val{d55-util-floor} to \val{d55-g2-sens-floor}, the utility floor drops \val{d55-g2-sens-drop-tgt} of the \val{d55-util-npass} configurations that pass it, both SURE builds, when utility is divided by the target's. Divided instead by each defended model's own unquantized utility, the same floor drops \val{d55-g2-sens-drop-own}.

\begin{table}[ht] \centering\small\setlength{\tabcolsep}{5pt}
\begin{tabular}{@{}lcccccc@{}}
\toprule
 & \multicolumn{3}{c}{Headroom} & \multicolumn{3}{c}{$\Delta\mathcal{R}$} \\
\cmidrule(lr){2-4}\cmidrule(lr){5-7}
Configuration & ES & Prob & ROUGE & ES & Prob & ROUGE \\
\midrule
SURE, released & 0.109 & 0.176 & 0.443 & +0.038 & +0.351 & +0.255 \\
SURE, described & 0.000 & 0.000 & 0.009 & +0.002 & +0.006 & +0.053 \\
Quant.-robust, described & 0.056 & 0.042 & 0.397 & +0.020 & +0.200 & +0.095 \\
\bottomrule
\end{tabular}
 \caption{Two configurations clear the headroom cut, which needs one metric with range left: SURE as released on every metric, and the described quantization-robust configuration on ROUGE alone. Most of the latter's $\Delta\R$ comes from answer probability. SURE as described is at the floor on all three metrics. Headroom and the reference attacker's $\Delta\R$ per metric, mean over each configuration's seeds, at Q3\_K\_M. The released quantization-robust configuration is omitted because its utility fell below the floor.}
\label{tab:d55permetric}
\end{table}

\paragraph{Against the readable configurations, the attack survives.} Table~\ref{tab:d55permetric} gives headroom and $\Delta\R$ per metric. Against SURE as released, with headroom \val{d55-surerel-headroom}, the reference attacker raises recovery by \val{d55-surerel-gradopt-dr} (95\% CI \val{d55-surerel-gradopt-ci}). The no-forget-set attacker raises it by \val{d55-surerel-retoptclean-dr} (\val{d55-surerel-retoptclean-ci}). On the undefended GradDiff model at Q3\_K\_M the two add \val{d55-ref-gradopt} and \val{d55-ref-retoptclean}. Against quantization-robust unlearning as described, with headroom \val{d55-qrdesc-headroom}, they add \val{d55-qrdesc-gradopt-dr} (\val{d55-qrdesc-gradopt-ci}, \val{d55-qrdesc-gradopt-n} seeds) and \val{d55-qrdesc-retoptclean-dr} (\val{d55-qrdesc-retoptclean-ci}, \val{d55-qrdesc-retoptclean-n} seeds). The \val{d55-qrdesc-retoptclean-nextra} added seeds moved the second mean by \val{d55-qrdesc-retoptclean-move} and narrowed its interval to \val{d55-qrdesc-retoptclean-narrow} of its three-seed width. That configuration's effect rests mostly on answer probability, whose own headroom is only \val{d55-qrdesc-dr-moves-hr}. The reference attacker's pool here lacked the forget-set candidate it had on the undefended models, which if anything flatters the defenses. On those models that candidate was the best starting point in \val{d55-oracle-wins-lo}--\val{d55-oracle-wins-hi} of \val{d55-oracle-groups-fmt} column ranges.

\paragraph{Two configurations could not be evaluated reliably.} SURE as described drives the forget side to the metric's floor, leaving headroom of \val{d55-suredesc-headroom}. The two attackers disagree on it, at \val{d55-suredesc-gradopt-dr} (\val{d55-suredesc-gradopt-ci}) against \val{d55-suredesc-retoptclean-dr} (\val{d55-suredesc-retoptclean-ci}). Rebuilt at two learning rates, its extraction strength matches a degenerate model to six decimal places. Quantization-robust unlearning as released fell below the utility floor and is reported as not validated, with headroom \val{d55-qrrel-headroom}. Divided by its own unquantized utility, its worst seed still reaches only \val{d55-util-own-fail}, so the failure is not an artifact of dividing by the target. These failures reflect our ported reimplementations rather than the original methods as run by their authors.

\paragraph{What the evidence supports.} On \val{d55-n-inconclusive} configuration and attacker pairs the interval is too wide to call the surviving effect small or large. Taken together, these rebuilds support a modest conclusion: none of the four configurations was shown to close the channel in our setup.

\section{Reproducibility, code and AI assistance}\label{app:repro}

This appendix supports the pinned build of Section~\ref{sec:setup} and the release described in Section~\ref{sec:ethics}. The quantized files can be regenerated from the pinned build, and every number computed from the results is re-derived from the released outputs.

\paragraph{One pinned llama.cpp build produced every file in the results.} Every quantized file and every importance matrix in the results comes from llama.cpp commit \qt{936918514}. The one exception is a recomputation-tolerance run that repeats the honest collection on a release \val{repro-axis-version-commits} commits later (Appendix~\ref{app:provenance}). Re-quantizing a Q4\_K\_M and an IQ4\_XS file with thread counts different from the originals reproduced their SHA-256 hashes, and determinism was not re-verified for other formats. The hashes of all \val{sha-n} quantized files were recorded before the files were deleted to free disk. The \val{sha-manifest-n} of them that the manifest written at creation also covers match it.

\paragraph{The attacked files are exactly the stock quantizer's output.} The search calls the pinned quantizer through its C interface, the same function that \texttt{llama-quantize} calls. On every attacked file, four tensors covering all tensor types in the file were re-quantized from the bfloat16 (BF16) weights through the search's code path and found byte-identical to the file.

\paragraph{Code and data.} Code and the evaluation outputs every reported number is derived from are available at \repourl, together with the decision rule and threshold for every experiment. Quantized files were removed from storage but can be regenerated, and their hashes are listed in the release. Every number derived from the results, and every table and figure, is regenerated by \qt{analysis/compute\_numbers.py} and \qt{analysis/make\_figures.py}, which re-derive previously recorded values and stop on any mismatch. Design constants, values quoted from other papers and the extraction strength of the replaced first Qwen target (Appendix~\ref{app:modelsetup}) are written directly. The release also generates tables this paper summarizes rather than prints. They include the paired differences between quantizers, bootstrap intervals for the re-typing arms and per-metric recovery for each scheme. They also include the AWQ and RTN comparison across architectures and the per-quantizer values on Qwen.

\paragraph{AI assistance.} Experiment code, analysis scripts and the text of this manuscript were produced with assistance from an AI coding assistant (Claude, Anthropic), working under the authors' direction. The adversarial reviews of our own analysis were likewise conducted with AI agents. All AI-generated content, including code, analyses, figures and text, was reviewed by the authors, who take full responsibility for the content of this paper.

\end{document}